\documentclass[12pt]{article}
\pdfoutput=1

\usepackage[top=80pt,bottom=85pt,left=85pt,right=85pt]{geometry}
\usepackage{setspace}
\usepackage{amssymb}
\usepackage{mathtools}
\usepackage{amsthm}
\allowdisplaybreaks
\numberwithin{equation}{section}

\usepackage{cite}
\usepackage{xcolor}
\usepackage{graphicx}
\graphicspath{{figures/}}
\usepackage{booktabs}
\usepackage{makecell}
\usepackage{caption}
\usepackage{tikz-cd}
\usepackage[normalem]{ulem} 
\usetikzlibrary{arrows.meta,shapes.misc}
\tikzset{
  sol/.style     = {circle, draw=black!55, fill=black!12,
                    minimum size=5.5pt, inner sep=0pt},
  Sedge/.style   = {blue!70!black, thick, <->, >={Stealth[length=4pt]},
                    shorten <=2pt, shorten >=2pt},
  Tedge/.style   = {red!75!black,  thick, <->, >={Stealth[length=4pt]},
                    shorten <=2pt, shorten >=2pt},
  Sloop/.style   = {blue!70!black, thick, ->, >={Stealth[length=4pt]},
                    shorten <=1pt, shorten >=1pt},
  Tloop/.style   = {red!75!black,  thick, ->, >={Stealth[length=4pt]},
                    shorten <=1pt, shorten >=1pt},
  Tdir/.style    = {red!75!black,  thick, ->, >={Stealth[length=4pt]},
                    shorten <=2pt, shorten >=2pt},
  sollbl/.style  = {font=\small,      inner sep=2pt},
  edgelbl/.style = {font=\scriptsize, inner sep=1.5pt},
}

\usepackage[pageanchor=false]{hyperref}
\definecolor{link}{rgb}{.8,.15,.1}
\hypersetup{colorlinks=true,linkcolor=link,citecolor=link,urlcolor=link,linktocpage}

\newtheorem{proposition}{Proposition}[section]
\newtheorem{assumption}{Assumption}

\renewcommand{\hat}{\widehat}

\newcommand{\cc}{\mathbb{C}}
\newcommand{\zz}{\mathbb{Z}}
\newcommand{\alg}{\mathfrak{g}}
\newcommand{\su}[1]{{\mathfrak{su}({#1})}}
\DeclareMathOperator{\rk}{rk}
\DeclareMathOperator{\U}{U}
\DeclareMathOperator{\SU}{SU}
\DeclareMathOperator{\SO}{SO}
\DeclareMathOperator{\USp}{USp}

\newcommand{\red}[1]{}
\renewcommand{\red}[1]{{\color{red} {#1}}}
\newcommand{\blue}[1]{}
\renewcommand{\blue}[1]{{\color{blue} {#1}}}

\makeatletter
\DeclareRobustCommand{\otherlabel}[2]{%
  \phantomsection\protected@edef\@currentlabel{#2}\label{#1}#2}
\makeatother
\begin{document}

\begin{titlepage}
	\begin{center}
		\vskip .3in \noindent
		{\Large \textbf{Black hole entropy from the Bethe--Cardy map}}
		\bigskip

		\bigskip
		Ali Eghrari, Marco Fazzi, and Kuba Krawczyk

		\bigskip
		{\small
			School of Mathematical and Physical Sciences, University of Sheffield, Sheffield S3 7RH, UK \\
		}

		\smallskip
		{\small \tt \href{mailto:aeghrari1@sheffield.ac.uk}{aeghrari1@sheffield.ac.uk}  \hspace{.5cm} \href{mailto:m.fazzi@sheffield.ac.uk}{m.fazzi@sheffield.ac.uk}  \hspace{.5cm} \href{mailto:kkrawczyk1@sheffield.ac.uk}{kkrawczyk1@sheffield.ac.uk}}

		\bigskip
		\bigskip
		{\bf Abstract }
		\vskip .1in
	\end{center}

\noindent We derive the entropy of supersymmetric AdS$_5$ black holes dual to general holographic $\mathcal{N}=1$ quiver theories, at leading order in $N$, from the Bethe Ansatz formula for the superconformal index. This extends the results for quivers with $\mathfrak{su}(N)$ nodes of equal rank, where the ``basic'' solution of the Bethe Ansatz equations is known. First, we recast the Bethe Ansatz equations as a finite-difference version of the saddle-point equations of the Cardy-like limit $|\omega|\to 0$ of the index. This defines a map, which we dub ``Bethe--Cardy'', from the solutions of the former to the saddles of the latter, and every nondegenerate saddle is reached. The black hole is accounted for by the solutions in the fiber over the dominant saddle. The same map also reveals exotic saddles, largely overlooked so far. Second, for any $\mathcal{N}=1$ gauge theory we prove that the natural generalization of the basic solution, $\omega\rho_\mathcal{W}/h^\vee$ (with $\rho_\mathcal{W}$ the Weyl vector and $h^\vee$ the dual Coxeter number, node by node in a quiver), solves the equations up to terms nonperturbative in $|\omega|$, and that an exact solution lies next to it; for the $\mathfrak{su}(N)$ quivers above the two coincide. For any holographic quiver, toric or not, with classical gauge algebras of equal ranks or not, the contribution of this exact solution at large $N$ is the entropy function of the dual black hole, at finite values of the chemical potentials. At finite $N$, it reproduces the Cardy-like limit of the index, including its finite term, up to nonperturbative corrections. We illustrate this on $\mathcal{N}=4$ super Yang--Mills with $\mathfrak{so}(N)$ and $\mathfrak{usp}(2N)$ gauge algebras, dual to the orientifold $\mathbb{RP}^5=S^5/\mathbb{Z}_2$, and on Laufer's $\mathfrak{su}(N)\mskip 1mu \oplus\mskip 1mu \mathfrak{su}(2N)$ quiver, dual to a nontoric Sasaki--Einstein manifold, where it predicts the entropy of a black hole with baryonic charge, yet to be constructed in supergravity.

	\vfill
\end{titlepage}

\tableofcontents

\newpage

\section{Introduction and results}
\label{sec:intro}

Accounting for the entropy of a black hole by counting its microstates is one of the most
striking results of string theory. It was first achieved for supersymmetric black holes in
flat space \cite{Strominger:1996sh}: for large charges, the Bekenstein--Hawking entropy
\cite{Bekenstein:1973ur,Hawking:1975vcx}, a quarter of the area of the horizon, is the
logarithm of the number of bound states of D-branes that carry those charges.

For black holes in anti-de Sitter space (AdS), the ones relevant to holography, the microstates
are states of the dual CFT, and the natural function to count them was identified soon
after the supersymmetric black holes of AdS$_5$ were found
\cite{Gutowski:2004ez,Gutowski:2004yv,Chong:2005da,Chong:2005hr,Kunduri:2006ek}: it is the
superconformal index \cite{Kinney:2005ej,Romelsberger:2005eg,Dolan:2008qi}, to which only
protected states contribute, bosons and fermions with opposite signs. The count nevertheless remained a puzzle for more than a
decade, because at large $N$ the index did not seem to grow fast enough
\cite{Kinney:2005ej}. The growth is there, but it only shows once the chemical potentials
are taken complex. After the analogous count had succeeded in AdS$_4$
\cite{Benini:2015eyy,Benini:2016rke}, it was then shown that the large-$N$ limit of the index
 reproduces the entropy \cite{Cabo-Bizet:2018ehj,Choi:2018hmj,Benini:2018ywd}. Both
sides of this match are under exact control, and this makes it one of the sharpest tests of
holography we have.

However, it is a test that has been run on very few theories. Whenever the large-$N$ limit is
taken at fixed chemical potentials, the gauge theory is a quiver with $\mathfrak{su}(N)$
nodes of equal rank: $\mathcal{N}=4$ super Yang--Mills (SYM), the conifold theory, toric
quivers. Holography alone does not single out this class. The orientifolds of AdS$_5\times S^5$,
dual to SYM with orthogonal and symplectic gauge algebras, are as old as the correspondence
itself \cite{Witten:1998xy,Aharony:1999ti}, and a Sasaki--Einstein five-manifold ($\mathrm{SE}_5$) need not be toric. All of these
vacua contain black holes. What singles out the class is purely a technical circumstance, which we
now describe, and which this paper removes.

The entropy can be extracted from the index in several ways.\footnote{Besides the two
discussed in the text, we know of at least three others. A direct saddle-point analysis of the matrix
model shows that the index is dominated by complex saddles labeled by pairs of coprime integers, one of which is the black hole \cite{Cabo-Bizet:2019eaf,Cabo-Bizet:2020ewf}; for
$\mathcal{N}=1$ quiver theories this is done at large $N$ in \cite{Cabo-Bizet:2020nkr}. The
$\mathrm{SL}(3,\mathbb{Z})$ modular properties of the elliptic gamma function give the index
near rational values of the angular chemical potentials, of which the Cardy-like limit introduced below is the
simplest case \cite{Goldstein:2020yvj,Jejjala:2021hlt}. And the giant-graviton expansion
\cite{Imamura:2021ytr,Gaiotto:2021xce,Murthy:2022ien,Lee:2022vig,Arai:2019aou,Arai:2019wgv,Arai:2019xmp,Arai:2020uwd,GonzalezLezcano:2026wje,Deddo:2025lfm}
reorganizes the index at finite $N$ as a series of corrections to its large-$N$ limit, from
which the entropy of large black holes has been obtained \cite{Beccaria:2023hip}; it has
been applied to the orientifold theories in \cite{Fujiwara:2023bdc}. We do not use these
approaches.} Two of them concern us, and they have been pushed to very different
lengths. The first takes the large-$N$ limit at fixed chemical potentials. It relies on the Bethe
Ansatz formula \cite{Closset:2017bse,Benini:2018mlo}, which writes the index as a finite sum
over the solutions of an auxiliary system, the Bethe Ansatz equations (BAEs), and it needs one
solution known as a function of $N$, assumed to dominate the sum. Such a solution, the
``basic'' one \cite{Hosseini:2016cyf} (i.e.,~$\{1,N,0\}$ in the notation of \cite{Hong:2018viz}), is available for $\mathcal{N}=4$ SYM with
gauge algebra $\mathfrak{su}(N)$ \cite{Benini:2018ywd,Benini:2021ano,GonzalezLezcano:2021nzk} and, copied at each node, for toric
quivers \cite{Lanir:2019abx,GonzalezLezcano:2019nca,Benini:2020gjh}. These results are phrased
for holographic quivers in general (with $a=c$ at large $N$), but what they use is
specific: gauge nodes $\mathfrak{su}(N)$, all of the same rank, and bifundamental or adjoint matter. (Beyond this class the BAEs have been
solved for all other semisimple algebras only at small rank \cite{Fazzi:2026fao,Eghrari:2026hhq}, where there is no large-$N$ limit to take: the Bethe route to the entropy has not been taken.) In gravity, the entropy obtained in this way has been matched to the black
holes of AdS$_5\times S^5$ with three charges, first at equal angular momenta
\cite{Benini:2018ywd} and then in general \cite{Benini:2020gjh}; to the universal black hole
(see below), for toric quivers
\cite{GonzalezLezcano:2019nca,Lanir:2019abx,Benini:2020gjh}; and to a black hole with
baryonic charge in AdS$_5\times T^{1,1}$, for the conifold \cite{Benini:2020gjh}. Within the same class, the
other solutions of the BAEs (i.e.,~$\{m,n,r\}$ in the notation of \cite{Hong:2018viz}) have been matched to further saddles of the gravitational path
integral \cite{Aharony:2021zkr}, a matching that becomes much more involved when the two
angular chemical potentials differ: there some terms of the Bethe Ansatz formula are larger
than the one of the black hole, and must cancel \cite{Aharony:2024ntg}; and the
contribution of the basic solution is known beyond the leading order in $N$
\cite{GonzalezLezcano:2020yeb}, for $\su{N}$ SYM to all orders \cite{Mamroud:2022msu}.\footnote{The BAEs can also have continuous
families of solutions, first found for $\su{N}$ SYM with $N\geq3$
\cite{ArabiArdehali:2019orz,GonzalezLezcano:2021nzk,Benini:2021ano}, to which the Bethe
Ansatz formula does not apply as it stands. Their contribution to the index does not vanish,
and how to compute it in general is not known: see \cite{Cabo-Bizet:2024kfe} for a calculation in $\mathfrak{u}(3)$ and $\su{3}$ SYM, \cite[{Ref.~[64] cited in footnote~4}]{Aharony:2024ntg}, as well as the general proposal in \cite[Sec.~8]{Fazzi:2026fao}. By now such families are known in many other theories
\cite{Eghrari:2026hhq,DeMarco:2026wud}, Laufer's
included (appendix~\ref{sec:laufer}). Whether they play a role at large $N$ is not known;
our assumption (section~\ref{sec:basic}) implies that they do not at leading order.}

The second is the so-called Cardy-like limit of the index, in which the angular chemical
potential is sent to zero (a sort of high-temperature limit, which probes black holes with
large charges) \cite{Choi:2018hmj}, and which at leading order only depends on the central
charges of the CFT \cite{Cabo-Bizet:2018ehj,Kim:2019yrz,Cabo-Bizet:2019osg}. From the Cardy perspective, the entropy is
recovered by evaluating the index around the complex saddle that dominates it. The saddles of
the index should be dual to saddles of the gravitational path integral, the dominant one to
the black hole.\footnote{The black hole need not be the whole story. When the charges are very asymmetric,
the entropy of $\mathcal{N}=4$ SYM has been conjectured to be carried by a
black hole in equilibrium with a gas of gravitons, a ``grey galaxy''
\cite{Kim:2023sig,Bajaj:2024utv}, or with large dual giant gravitons, a ``dual dressed
black hole'' \cite{Choi:2024xnv}, which would then dominate the microcanonical index
\cite{Choi:2025lck} (see also \cite{Krishna:2026rma}). For comparable charges, as for the
universal black hole, the index should agree with the black hole alone. Among the BPS
operators, these composites have a counterpart: black hole cohomologies, fortuitous in the
sense of \cite{Chang:2024zqi}, dressed by gravitons or fused with dual giants
\cite{Choi:2023vdm,deMelloKoch:2024pcs}. Beyond $\mathcal{N}=4$ SYM the dressing can also be
baryonic: on $T^{1,1}$ and the $Y^{p,q}$, D3-branes wrapped on a non-contractible
three-cycle sit stably around the Gutowski--Reall black hole \cite{Gutowski:2004ez},
surrounding it with a baryonic condensate \cite{Amariti:2026grey}. What these configurations
correspond to in the index at fixed chemical potentials, and among the solutions of the BAEs,
is not known.} This limit is taken at fixed $N$ and asks much less of the theory. Its
leading term was obtained first for $\mathcal{N}=4$ SYM and $\mathcal{N}=2$ necklace
quivers \cite{Choi:2018hmj,Honda:2019cio,ArabiArdehali:2019tdm}, and for $\mathcal{N}=1$
quivers with $\mathfrak{su}(N)$ nodes, toric and not \cite{Kim:2019yrz,Cabo-Bizet:2019osg,Amariti:2019mgp}. The subleading ones, down to
a finite term, followed for $\su{N}$ SYM and toric quivers \cite{GonzalezLezcano:2020yeb},
for SYM with $BC\!D$ gauge algebra \cite{Amariti:2020jyx}, and then for any gauge algebra of
classical type and any matter content, toric or not, holographic or not
\cite{Amariti:2021ubd}. What the limit gives is an expansion of the logarithm of the index in the angular chemical potential $\omega$, with $\varepsilon\coloneqq|\omega|$: terms of order
$\varepsilon^{-2}$ and $\varepsilon^{-1}$, fixed by the anomalies, and a finite term of order
$\varepsilon^{0}$, which contains $\log\Gamma_Z$. Here $\Gamma_Z$ is the order of the subgroup
of the center of the simply connected gauge group that acts trivially on the matter: the full
center for SYM, and a number that does not depend on the global form one chooses
(section~\ref{sub:GammaZ}). An effective field theory in three dimensions explains this
structure \cite{Cassani:2021fyv,ArabiArdehali:2021nsx}, and the expansion has been argued to
stop at order $\varepsilon^1$, up to nonperturbative corrections.\footnote{A term is nonperturbative in $\varepsilon$ if it vanishes faster than any power of $\varepsilon$ as $\varepsilon\to0$ at fixed phase, like $e^{-k/\varepsilon}$. Such terms are invisible in any expansion in $\varepsilon$, but at finite $\varepsilon$ they need not be small.}

In this paper we take the Bethe route outside the class above. Two holographic theories
guide us, and serve as examples throughout. The first is SYM with orientifolds, dual to the
AdS$_5$ vacua of \cite{Witten:1998xy,Aharony:1999ti,Bergman:2022otk}.\footnote{Here $N$ should be
replaced by the rank of the gauge algebra, $\alg$, which will be in the $BC\!D$ classical
series. Only the algebra matters: theories with the same algebra and different gauge group
have the same local operators \cite{Aharony:2013hda}, hence the same index, and differ in the
bulk by the boundary conditions of two-form fields \cite{Bergman:2022otk}.} The second is
Laufer's quiver \cite{aspinwall-morrison}, which is dual to an AdS$_5\times\mathrm{SE}_5$ vacuum of Type IIB
\cite{Amariti:2019pky,Fazzi:2019gvt}; it is not toric, and its gauge algebra is $\mathfrak{su}(N)\oplus \mathfrak{su}(2N)$. In both, if
you look for the solution of the BAEs that carries the black hole, you are in trouble: there
is no easy way to guess it. For SYM, all solutions are known at small rank
\cite{Fazzi:2026fao,Eghrari:2026hhq}; most of them are irrational (i.e.,~their coordinates on the torus,
in the basis $\{1,\omega\}$, are not rational numbers), and they do not fall into families
that can be followed from one rank to the next. For Laufer's theory, the obvious guess which worked for all toric theories (a copy
of the basic solution at each node) does not solve the equations \cite[Sec.~7]{Amariti:2021ubd}. There
the black hole is moreover not seen for the usual choice of chemical potentials, the canonical
``sheet'' of the index, but on a second one, the black hole sheet, where the fermion number $(-1)^F$ in the trace formula for the index is traded for $e^{\pi iR}$ (with $R$ the R-charge) \cite{Cabo-Bizet:2018ehj,Cassani:2021fyv}. In all the examples studied so far
($\mathcal{N}=4$ SYM, toric quivers) the two sheets are related by a shift of the flavor
chemical potentials, and one may forget about the distinction. Laufer's theory, which is
otherwise a perfectly well-defined holographic $\mathcal{N}=1$ theory, has ``not enough''
flavor symmetry for this, and its Bethe Ansatz equations on the black hole sheet are genuinely
new (appendix~\ref{sub:sheets}).

What tells us where to look is the relation between the two routes. The BAEs are
finite-difference equations, of step $\omega$, for the same effective action whose derivative
gives the saddle-point equations of the Cardy-like limit. As the angular chemical potential $\omega$
is sent to zero, a solution of the BAEs therefore ``flows'' to a saddle
(figure~\ref{fig:limits}). We call this the Bethe--Cardy map
(section~\ref{sec:cardybethe}), and we show that it reaches every saddle that is
nondegenerate, i.e., at which the Hessian of the leading action (the term of order
$\varepsilon^{-2}$ of the effective action) is invertible, whether or not it lies on a wall, a locus where the argument of a chiral multiplet is an integer. The map has been
used implicitly, for specific theories and specific solutions; to our knowledge it has not
been constructed in general. It turns the guess into a well-posed problem: the black hole is
carried by the solutions in the fiber of the map over the dominant saddle, which for the
black holes we are after is the origin. The map also brings out what we call \emph{exotic saddles}: ordinary saddles at points that depend on the chemical potentials, saddles of the leading action restricted to a wall, and degenerate saddles. They play no role for the black hole, but they can
dominate the index elsewhere (section~\ref{sub:walls}).

Over the origin we find the same answer in all cases (section~\ref{sec:basic}): the holonomy
$u_\text{basic}\coloneqq \omega\rho_\mathcal{W}/h^\vee$, with $\rho_\mathcal{W}$ the Weyl vector and $h^\vee$ the dual
Coxeter number of the gauge algebra, node by node in a quiver. For $\mathfrak{su}(N)$ nodes of equal rank this \emph{is} the basic
solution, and it is exact. In general it is not a solution. We show, however, that on
the black hole sheet it fails to be one by an amount that is nonperturbative in the angular chemical potential. This holds for \emph{any} $\mathcal{N}=1$ gauge theory, and we compute the
amount exactly. A true solution then lies next to it, and it is the one that flows to the
origin. The solution that carries the black hole is thus irrational, and we do not have it in
closed form, but it is far from random: its leading data are those of the basic solution of
$\mathfrak{su}(N)$, and everything else is nonperturbative in $\varepsilon$.\footnote{The irrational solutions known at low rank suggest an analogy with fortuity
\cite{Chang:2024zqi} (see also \cite{Belin:2025hsg,Chryssanthacopoulos:2026mni}). They are
sporadic, like the fortuitous BPS states, which exist at isolated ranks and are conjectured
to account for the black hole entropy, while the solutions of \cite{Hong:2018viz} come in families indexed by $N$, like the monotone states, which exist at every rank.
The analogy fails, however, on two counts: the solution that carries the black hole,
although irrational, exists at every rank, and a solution of the BAEs is not a state.} Evaluating the contribution of $u_\text{basic}$
to the Bethe Ansatz formula at large $N$, as in \cite{Benini:2018ywd}, we recover the entropy
function, with the trial central charge of the theory. This holds for gauge algebras of
classical type of equal ranks or not, with adjoint, fundamental, bifundamental, and two-index symmetric or antisymmetric matter,\footnote{Representations with more indices are not
an option at large $N$: their Dynkin index grows at least like $N^2$, against $N$ for the
adjoint, and asymptotic freedom excludes them. Fundamental matter is allowed. A number of
flavors that does not grow with $N$, as for flavor branes, only contributes to the subleading
orders, by the same estimates; a number that grows with $N$ makes $a\neq c$ at leading
order, and is outside the scope of this paper, which focuses solely on holographic theories. Finally, the matter need not be vector-like.
Chirality only enters through sums that are cubic in the weights, and these cancel between
the multiplets because the gauge anomaly does. Our two examples happen to be vector-like;
the chiral toric quivers of equal rank are covered as well, and there the basic solution is
exact.} and the ``displacement'' from the true solution, which is nonperturbative in $\varepsilon$ and decreases with $N$, only affects subleading orders. We stress that this is not
a statement about the Cardy-like limit. Like every solution of the BAEs, the true solution
is defined at any $\omega$, and that is where its contribution is evaluated, with no
expansion: the entropy function comes out as a function of $\omega$, not as the leading term
of a series. 


It remains to say what this is compared with. In both examples a black hole is guaranteed to
exist, though for different reasons. Any AdS$_5\times\mathrm{SE}_5$ vacuum can be consistently
truncated to minimal gauged supergravity \cite{Buchel:2006gb,Gauntlett:2007ma}, which contains
the ``universal'' supersymmetric black hole \cite{Gutowski:2004ez,Chong:2005hr}. This covers
Laufer's theory, even though the metric on its $\mathrm{SE}_5$ is not known \cite{Fazzi:2019gvt}. For the
orientifold, $\mathbb{RP}^5=S^5/\zz_2$ is Sasaki--Einstein only locally, but the truncation of
Type IIB on $S^5$ descends to the quotient, and with it the black holes with three charges
(section~\ref{sub:SYMentropy}). What gravity does not provide is a black hole of Laufer's
theory charged under its baryonic symmetry: there our result is a prediction, which awaits
its derivation in supergravity (section~\ref{sub:lauferentropy}).

\begin{table}[t]
\centering
\small
\begin{tabular}{lcc}
\toprule
 &  \makecell[c]{$\mathcal{N}=4\ \alg$ SYM \\($\alg$ of type $BC\!D$)} & \makecell[c]{Laufer's theory\\($\alg=\mathfrak{su}(N)\oplus \mathfrak{su}(2N)$)}\\
\midrule\\
dual vacuum & AdS$_5\times\mathbb{RP}^5$ (orientifold) & AdS$_5\times\mathrm{SE}_5$ (nontoric)\\[5pt]
$a=c$ at large $N$ & $\dim\alg/4$ & $567/512\ N^2$\\[5pt]
sheets $\eta=0$ and $\eta=\pm1$ & related by a flavor rotation & not related\\[5pt]
Cardy-like limit & \cite{Amariti:2020jyx} & \cite{Amariti:2021ubd}\\[5pt]
black hole in gravity & quotient of the $S^5$ truncation & exists by \cite{Buchel:2006gb,Gauntlett:2007ma}\\[5pt]
solution over the origin & next to $\omega\rho_\mathcal{W}/h^\vee$ & next to $\omega\rho_\mathcal{W}/h^\vee$ at each node\\[5pt]
\makecell[l]{distance from\\ true solution} & \makecell[c]{$\sim\varepsilon\,e^{-k/\varepsilon}/N$\\ ($k$ independent of $N$)} & \makecell[c]{$\sim\varepsilon\,e^{-k/\varepsilon}/N$\\ ($k$ proportional to $N$)}\\[5pt]
\bottomrule
\end{tabular}
\caption{The two examples studied in this paper. In both, the Cardy-like limit gives the
entropy \eqref{eq:SBHuniv}, and the Bethe Ansatz reaches it through the basic solution of
section~\ref{sec:basic}, which is not exact but lies next to a true solution in the fiber of
the Bethe--Cardy map over the origin.}
\label{tab:theories}
\end{table}

\subsection{Two routes to the entropy}
\label{sec:SEBHent}

The entropy we are after is that of the supersymmetric black holes of AdS$_5$, and it is
known. We first recall it, together with the function of the chemical potentials of which it
is the Legendre transform; that function is the target of the field theory computation. Of
the ways in which it can be reached from the index, we consider two, the Cardy-like limit at small $\varepsilon$ and
fixed $N$ and the Bethe Ansatz formula at large $N$, which differ in what they ask of the
theory and in how much of the target they give. The Bethe--Cardy map of section~\ref{sec:cardybethe} relates the two, and
we anticipate here the little we need of it (for the notation, see appendix~\ref{sec:trace}).

\subsubsection{The universal black hole and its entropy}
\label{sub:knownBH}

For any $\mathrm{SE}_5$, Type IIB string theory on AdS$_5\times\mathrm{SE}_5$ admits a consistent
truncation to minimal gauged supergravity in five dimensions
\cite{Buchel:2006gb,Gauntlett:2007ma}. The supersymmetric black holes of that theory
\cite{Gutowski:2004ez,Chong:2005hr} are therefore present in every such background. They
carry two angular momenta $J_1,J_2$ and the charge $R$ of the superconformal R-symmetry, and
their entropy $\mathcal{S}$ knows about the dual $\mathcal{N}=1$ CFT only through its central charge, $a=c$
at large $N$:
\begin{equation}\label{eq:SBHuniv}
    \mathcal{S}=\pi\sqrt{3R^2-8a\,(J_1+J_2)}\ ,
\end{equation}
the three charges being related by
\begin{equation}\label{eq:univconstraint}
    R^3+16a\,J_1J_2=(3R+4a)\big(3R^2-8a\,(J_1+J_2)\big)\ .
\end{equation}

In the field theory, the entropy is the Legendre transform of the logarithm $\log\mathcal{I}$ of the index, at large
$N$ and on the black hole sheet
\cite{Cabo-Bizet:2018ehj,Choi:2018hmj,Benini:2018ywd,Kim:2019yrz,Cabo-Bizet:2019osg}. By the
definition \eqref{eq:SCIeta} of the index,
\begin{equation}\label{eq:Legendreuniv}
    \mathcal{S}=\big(\log\mathcal{I}-2\pi i\,\omega\,(J_1+J_2)-\pi i\,(2\omega-\eta)\,R\,
    \big)\Big|_{\omega=\omega_*}\ ,
\end{equation}
with $\eta = \pm1$ and $\omega_*$ the critical point of the right-hand side, an instance of the
$\mathcal{I}$-extremization principle of \cite{Hosseini:2017mds}. The function to be
transformed is known. At large $N$ the index depends on the chemical potentials of the
matter only through the trial R-charges
\begin{equation}\label{eq:trialR}
    \hat\Delta_I\coloneqq\frac{2\Delta_I}{2\omega-\eta}=r_I+\frac{2\,\xi_I}{2\omega-\eta}\ ,
\end{equation}
and on these only through the trial central charge
\cite{Benini:2020gjh,Amariti:2021ubd}:\footnote{Throughout, $A\simeq B$ means that $A$ and
$B$ agree at leading order in a small parameter, specified each time: here $1/N$, elsewhere
$\varepsilon$ or a quantity nonperturbative in $\varepsilon$. $A\sim B$ means that $A$ and
$B$ are of the same order of magnitude, i.e., equal up to a factor of order one. We use
$\approx$ only between numbers, and $\cong$ for isomorphic Lie algebras.}
\begin{equation}\label{eq:logIuniv}
    \log\mathcal{I}\simeq -\frac{4\pi i\,a(\hat\Delta)}{27}\,\frac{(2\omega-\eta)^3}{\omega^2}\ .
\end{equation}
For a black hole with no flavor charge the extremum is also over the flavor chemical
potentials. This is $a$-maximization \cite{Intriligator:2003jj}: it is attained at the
superconformal R-charges, where the flavor chemical potentials vanish and the trial central
charge is $a$. The transform \eqref{eq:Legendreuniv} then gives \eqref{eq:SBHuniv}.

For $\mathcal{N}=4$ SYM, where $4a=\dim\alg$, the flavor charges can be kept. The universal
black hole is the member $Q_1=Q_2=Q_3=R/2$ of a family with three independent R-charges
\cite{Gutowski:2004ez,Kunduri:2006ek,Kim:2006he}, of entropy
\begin{equation}\label{eq:SBHthree}
    \mathcal{S}=2\pi\sqrt{Q_1Q_2+Q_2Q_3+Q_3Q_1-\tfrac{\dim\alg}{2}(J_1+J_2)}\ ,
\end{equation}
and the index is
\begin{equation}\label{eq:logIthree}
    \log\mathcal{I}\simeq -\pi i\dim\alg\,\frac{\Delta_1\Delta_2\Delta_3}{\omega^2}\ ,\quad\text{with}\quad 
    \Delta_1+\Delta_2+\Delta_3=2\omega-\eta\ .
\end{equation}
Each $\Delta_a$ is conjugate to the charge $Q_a$,\footnote{That is, the last summand on the right-hand side of
\eqref{eq:Legendreuniv} is replaced by $2\pi i\sum_a\Delta_aQ_a$, to which it reduces at
equal charges.} and the transform in $\omega$ and in the $\Delta_a$, at fixed sum, gives
\eqref{eq:SBHthree}: this is the case for which the extremization principle was first
formulated.

\subsubsection{The two routes}
\label{sub:tworoutes}

\begin{figure}[t]
\centering
\begin{tikzcd}[column sep=10em,row sep=3.4em]
    \left\{\text{solutions $\hat u$ of the BAEs}\right\}
        \arrow[r,"\text{Bethe--Cardy map}","\varepsilon\to0"']
        \arrow[d,"\text{sum, \eqref{eq:index-finite}}"']
    & \left\{\text{saddles $\hat u^{\,(0)}$ of \eqref{eq:cardy}}\right\}
        \arrow[d,"\text{sum, \eqref{eq:cardysum}}"]\\
    \begin{array}{c}
        \mathcal{I}(\Delta_I,\omega)\\[2pt]
        \text{finite $N$, finite $\omega$}
    \end{array}
        \arrow[r,"\varepsilon\to0"]
        \arrow[d,dashed,"N\to\infty"']
    & \begin{array}{c}
        \text{Cardy-like limit \eqref{eq:ABCDcardy}}\\[2pt]
        \text{finite $N$, small $\omega$}
      \end{array}
        \arrow[d,"N\to\infty{,}\ a=c"]\\
    \begin{array}{c}
        \text{\eqref{eq:logIuniv}}\\[2pt]
        \text{large $N$, exact in $\omega$}
    \end{array}
        \arrow[r,"\varepsilon\to0"]
    & \begin{array}{c}
        \text{\eqref{eq:logILaurent}}\\[2pt]
        \text{large $N$, Laurent part in $\omega$}
      \end{array}
\end{tikzcd}
\caption{Top square: the Bethe--Cardy map sends a solution of the BAEs to a saddle of the
Cardy-like limit, with the same leading growth of its contribution to the index, and it
reaches every nondegenerate saddle (section~\ref{sub:cardymap}); solutions that end on a
wall (section~\ref{sub:walls}) are not shown. Bottom square: the two orders of limits. The right column (Cardy
route) holds for any gauge algebra of classical type, and gives the Laurent part in
$\omega$. The left column (Bethe route) is exact in $\omega$, but it needs a solution of the
BAEs under control at every $N$. For
$\mathfrak{su}(N)$ quivers of equal rank the solution is the basic one, known in closed
form; for $BC\!D$ SYM and Laufer's theory it is the true solution next to it
(section~\ref{sec:basic}). The bottom arrow is the check that the two routes agree.}
\label{fig:limits}
\end{figure}
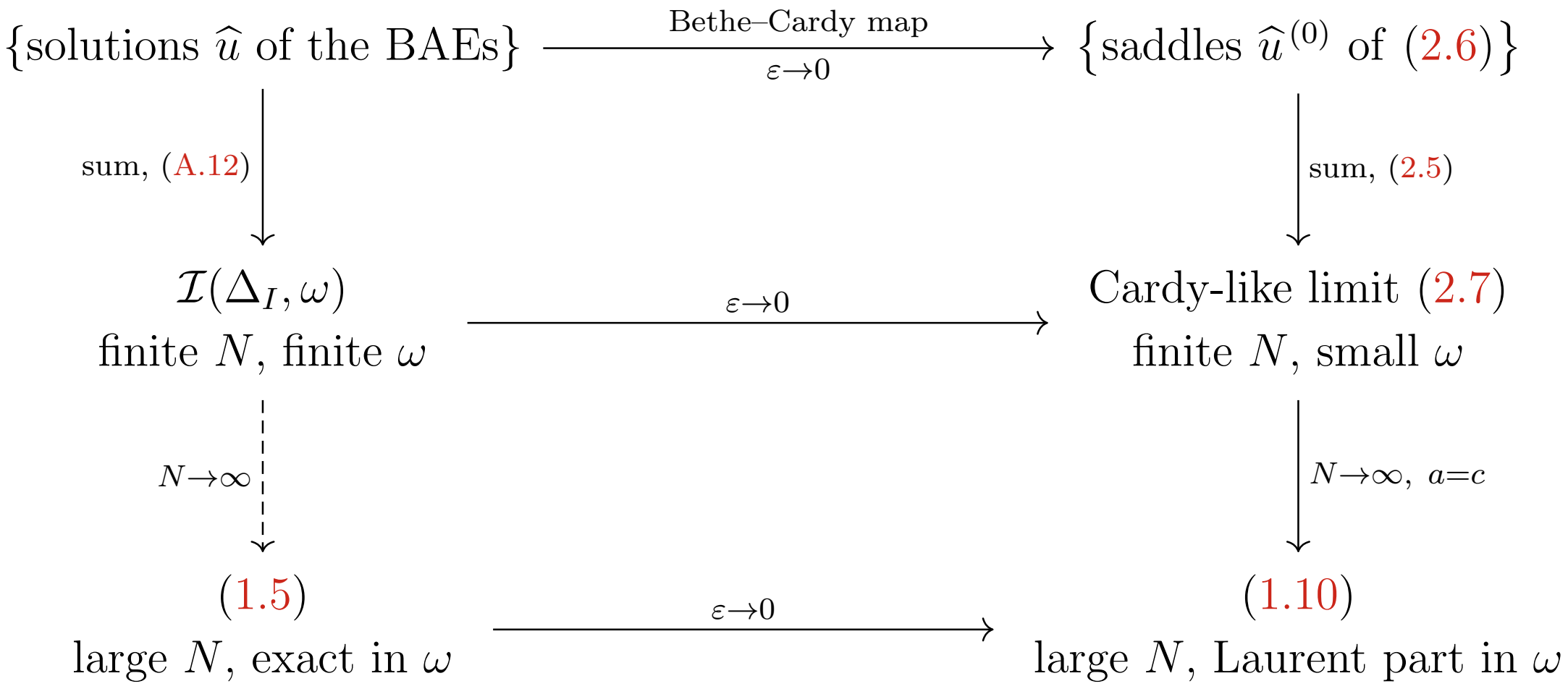
Formula \eqref{eq:logIuniv} can be reached in two ways (figure~\ref{fig:limits}). 

The first solves the BAEs at finite $\omega$ and lets $N\to\infty$. It needs a solution
under control at every $N$. So far this has meant a solution known in closed form, and the
one used is the ``basic'' solution of \cite{Hosseini:2016cyf}: for
$\mathcal{N}=4$ SYM with $\alg=\su{N}$, the holonomies
\begin{equation}\label{eq:basic}
    \hat u_k=\bar u+\frac{k}{N}\,\omega\ ,\quad k=0,\ldots,N-1\ ,
\end{equation}
with $\bar u$ fixed by tracelessness, rational and independent of the $\Delta_I$. This is
how \eqref{eq:logIuniv} was first obtained \cite{Benini:2018ywd}, and then for a variety of
toric quivers, with a copy of \eqref{eq:basic} at each node
\cite{Lanir:2019abx,GonzalezLezcano:2020yeb,Benini:2020gjh}; it is expected to hold for any
holographic $\su{N}$ quiver \cite{Benini:2020gjh}. (The other rational solutions of
\cite{Hong:2018viz} contribute at large $N$ as well, and compete with the basic one in
different regions of the chemical potentials \cite{Aharony:2021zkr}.\footnote{In gravity,
these contributions are matched by complex orbifolds of the black hole, and further
nonperturbative corrections by Euclidean D3-branes wrapping three-cycles, of the giant and
dual giant graviton type \cite{Aharony:2021zkr}.})

The second route takes the Cardy-like limit at fixed $N$, \eqref{eq:ABCDcardy}, and
then lets $N\to\infty$. Since $a=c$ at large $N$, the term in $c-a$ drops out and
$3c-2a=a$, while
\begin{equation}
    \eta-6\omega+12\eta\omega^2=-(2\omega-\eta)^3+8\omega^3\ ,
\end{equation}
so that the leading term is \eqref{eq:logIuniv} up to $\mathcal{O}(\varepsilon)$. This route
works for any $\mathcal{N}=1$ CFT with a gauge algebra of classical type
\cite{Amariti:2021ubd,Cassani:2021fyv,ArabiArdehali:2021nsx}. It bypasses the BAEs, and with
them the hard part of the first route: a solution under control at every $N$.

The two routes meet through the Bethe--Cardy map \eqref{eq:cardymap}. As $\varepsilon\to0$ a
solution of the BAEs lands on a saddle, and contributes to the index with the leading growth
of that saddle; conversely, every nondegenerate saddle is reached
(section~\ref{sub:cardymap}). The solutions that carry the black hole are those in the fiber
over the dominant saddle, which in the Cardy-like limit is known, or assumed, to be the
origin, as in \cite{Honda:2019cio}. For the theories of this paper no such solution is known in closed form, but we do find
one indirectly: at every $N$ we prove that it exists and that it lies next to
$\omega\rho_\mathcal{W}/h^\vee$ (section~\ref{sec:basic}).

The two routes also differ in what they need from the theory (section~\ref{sub:sheets}).
The Cardy-like limit only needs the $\hat\Delta_I$ to define an anomaly-free R-symmetry,
which they always do. The Bethe Ansatz derivation above does not need the two sheets to be
related by a flavor rotation either: that of \cite{Benini:2020gjh} keeps the integer
$n_W=-\eta$ free. What it needs in practice is $\mathfrak{su}(N)$ nodes of equal rank, so that
\eqref{eq:basic} solves the BAEs, and this is the requirement we remove.

The two routes do not end at the same point, and figure~\ref{fig:limits} keeps the two
endpoints distinct. The Bethe route, down the left column of the figure, gives
\eqref{eq:logIuniv}, exact in $\omega$. The Cardy route, down the right column, gives only
its Laurent part, i.e., its terms of order $\omega^{-2}$, $\omega^{-1}$ and $\omega^0$,
\begin{equation}\label{eq:logILaurent}
    \log\mathcal{I}=\frac{4\pi i\,a(\hat\Delta)}{27}\,
    \frac{\eta-6\omega+12\eta\omega^2}{\omega^2}+\mathcal{O}(\varepsilon)\ ,
\end{equation}
which fixes three of the four terms of $-(2\omega-\eta)^3$ in \eqref{eq:logIuniv}; the
fourth, $-8\omega^3$, contributes at order $\varepsilon$. The difference matters for the
entropy only away from the regime of large charges: dropping the term of order $\varepsilon$
shifts the charges by an amount of order $a$.

Our result is the endpoint of the Bethe route: the contribution of the true solution is
\eqref{eq:logIuniv}, at finite $\omega$. As in the class of theories of
\cite{Benini:2020gjh}, that this contribution is the index rests on the dominance of the
solution, which is assumed. The assumption can be tested in the right column, where the
index is known independently of the BAEs: as $\varepsilon\to0$, the contribution of the true
solution must reduce to \eqref{eq:ABCDcardy} at finite $N$, and to \eqref{eq:logILaurent} at
large $N$.

\subsection{Staying over the origin: the basic solution}
\label{sec:basic}

The Bethe--Cardy map turns the search for the relevant solution of the BAEs from a guess into
a well-posed problem: the black hole is carried by the fiber over the dominant saddle, here
the origin. For $\su{N}$ that fiber is the basic solution \eqref{eq:basic}. Written
invariantly, the same expression makes sense for any gauge algebra,
\begin{equation}\label{eq:basicsol}
    u_\text{basic}\coloneqq\frac{\omega\,\rho_\mathcal{W}}{h^\vee}\ ,\quad\text{i.e.}\quad
    \langle\alpha,u_\text{basic}\rangle
    =\omega\,\frac{\langle\alpha,\rho_\mathcal{W}\rangle}{h^\vee}
    \quad\text{for every root }\alpha\ ,
\end{equation}
with $\rho_\mathcal{W}$ the Weyl vector and $h^\vee$ the dual Coxeter number. Between two
weights, $\langle\cdot,\cdot\rangle$ is the invariant form in which long roots have length
squared two, which identifies the Cartan subalgebra with its dual. For a quiver, the
definition applies node by node (table~\ref{tab:basicsol}). We keep calling it the basic solution, although in
general it does not solve the BAEs. Our results about it are three. We state them here, in
the conventions of appendix~\ref{sec:trace}, and derive them in appendix~\ref{app:basic}.

\begin{table}[ht]
\centering
\renewcommand{\arraystretch}{1.3}
\begin{tabular}{lccc}
\toprule
$\alg$ & $\rho_\mathcal{W}$ & $h^\vee$ & $u_\text{basic}^i$\\
\midrule
$A_{N-1}$ & $\big(\tfrac{N-1}{2},\tfrac{N-3}{2},\ldots,-\tfrac{N-1}{2}\big)$ & $N$ & $\tfrac{N+1-2i}{2N}\, \omega$\\
$B_N$ & $\big(N-\tfrac12,\ldots,\tfrac32,\tfrac12\big)$ & $2N-1$ & $\tfrac{2N+1-2i}{2(2N-1)}\,\omega$\\
$C_N$ & $(N,\ldots,2,1)$ & $N+1$ & $\tfrac{N+1-i}{2(N+1)}\,\omega$\\
$D_N$ & $(N-1,\ldots,1,0)$ & $2N-2$ & $\tfrac{N-i}{2N-2}\,\omega$\\
\bottomrule
\end{tabular}
\caption{The basic solution \eqref{eq:basicsol} in the orthogonal basis of
appendix~\ref{app:cardysaddlesSYM}, $i=1,\ldots,N$. For $C_N$ the long roots $\pm2e_i$ have
length squared four in this basis, whence the extra factor of two.}
\label{tab:basicsol}
\end{table}

\paragraph{\otherlabel{res:i}{\emph{i)}}  It solves the BAEs up to nonperturbative terms.}
Take any gauge theory on the black hole sheet, $\eta=\pm1$, with chemical potentials in the
black hole region \eqref{eq:BHregion}; this is the case whenever the R-charges lie between
zero and two and the flavor chemical potentials are small enough. Write each matter chemical
potential as $\Delta_I=a_I+b_I\,\omega$ with $a_I$ and $b_I$ real, and let $\{a_I\}$ be the
fractional part of $a_I$. Then the Bethe operators $Q_i$ at $u_\text{basic}$ are given by a
convergent series, \eqref{eq:logQseed}, all of whose terms are nonperturbative in $\varepsilon$:
\begin{equation}\label{eq:resultresidual}
    \log Q_i(u_\text{basic})=\mathcal{O}\big(e^{-k/\varepsilon}\big)\ ,\quad
    k\geq k_0\coloneqq2\pi\operatorname{Im}\varpi\,\min_I\,\min\big(\{a_I\},\,1-\{a_I\}\big)\ ,
\end{equation}
up to integer multiples of $2\pi i$, where $\omega\eqqcolon \varepsilon\,\varpi$ with
$\varepsilon\coloneqq |\omega|$. The series is exact: it is not an asymptotic expansion, and it holds
at any $\varepsilon$. Its coefficients are finite sums over roots of unity, which depend
only on the gauge algebra and on the matter representations, and the rate $k$,
\eqref{eq:kappadef}, is decided by which of them do not vanish. For $\su{N}$ nodes of equal
rank they all vanish, and the basic solution is exact, as known. For the $BC\!D$ series the
rate does not depend on the rank; for Laufer's theory it is proportional to $N$.

\paragraph{\otherlabel{res:ii}{\emph{ii)}}  A true solution lies next to it.}
The Jacobian $H$ of the BAEs at $u_\text{basic}$ is, up to nonperturbative terms, a constant invertible matrix of order $h^\vee/\varepsilon$. Hence there is a true solution
\begin{equation}\label{eq:resultdelta}
    \hat u=u_\text{basic}+\delta\ ,\qquad |\delta|\sim\frac{\varepsilon}{h^\vee}\,e^{-k/\varepsilon}\sim\frac{\varepsilon}{N}\,e^{-k/\varepsilon}\ ,
\end{equation}
with $\delta$ given at leading order by \eqref{eq:deltaseed}. Proposition~\ref{prop:existence}
proves this for $\varepsilon$ below a threshold that does not depend on the rank, and at any
$\varepsilon$ for large $N$, provided the inverse of the Jacobian at $u_\text{basic}$ is bounded
uniformly in $N$, which we check numerically. It is the solution over the origin: its
expansion \eqref{eq:uexp} has $u^{(0)}=0$ and $u^{(1)}=\rho_\mathcal{W}/h^\vee$. There are two regimes. At fixed $N$ the
displacement $\delta$ vanishes exponentially as $\varepsilon\to0$. At fixed $\varepsilon$ it decreases
as $N$ grows (at least linearly since $h^\vee \sim N$): like $1/N$ for the $BC\!D$ series, and exponentially in $N$ for Laufer's
theory.

\paragraph{\otherlabel{res:iii}{\emph{iii)}}  Its contribution at large $N$ is the entropy function.}
\phantomsection\label{todo:fundiii}Let now the gauge algebra of the theory be a sum of classical algebras with ranks proportional to $N$, and
the matter be in adjoint, bifundamental, or two-index symmetric and antisymmetric
representations, together with a number of fundamental flavors that does not grow with $N$,
which only contributes at subleading order. The contribution of $\hat u$ to the Bethe Ansatz formula
\eqref{eq:index-finite},
\begin{equation}
    \mathcal{I}_{\hat u}\coloneqq\kappa_\alg\,\big|\mathcal{S}_\text{gauge}(\hat u)\big|\,
    \frac{\mathcal{Z}(\hat u)}{H(\hat u)}\ ,
\end{equation}
is then
\begin{equation}\label{eq:resultlargeN}
    \log\mathcal{I}_{\hat u}
    =-\frac{4\pi i\,a(\hat\Delta)}{27}\,\frac{(2\omega-\eta)^3}{\omega^2}
    +\mathcal{O}(N\log N)\ ,
\end{equation}
which is \eqref{eq:logIuniv}. The displacement $\delta$ enters the error term only, at most
as $N\log N\,e^{-k/\varepsilon}$. This is a statement at fixed $\varepsilon$: no Cardy-like limit is taken at this stage. The reason is simple. On the basic solution the weights of the matter are distributed
with a triangular density, and the nonperturbative terms of the elliptic gamma function average to zero against it; while the displacement is smaller than the spacing between
neighboring holonomies by a factor $e^{-k/\varepsilon}$, uniformly in $N$.

One thing is assumed in \eqref{eq:resultlargeN}: that $\hat u$, together with its images
under $\mathcal{S}_\text{gauge}$, dominates the Bethe Ansatz formula. On the Cardy side
this is the statement that the origin is the dominant saddle in the region of chemical
potentials relevant to the black hole, as in \cite{Honda:2019cio}: existence of the black
hole in gravity does not imply it. We test this assumption at low rank, where the index can be computed
independently (via numerical evaluation of the localization formula), and find, \phantomsection\label{todo:assumptiontest}for SYM and for Laufer's theory at $N=2$, that $\hat u$ alone gives the index wherever the latter
grows (section~\ref{sec:results}). The existence of $\hat u$, on the other hand, is not
assumed at small $\varepsilon$: we \emph{prove} it, with the displacement \eqref{eq:resultdelta}, for
$\varepsilon$ below a threshold that does not depend on $N$, and at any $\varepsilon$ for large
$N$ given the bound on the Jacobian mentioned above (proposition~\ref{prop:existence}).
Numerically we find the solution at every $N$ and every $\varepsilon$ that we have tried. 

Throughout, the two angular chemical potentials are equal, $p=q$, and the central charges
$a$ and $c$ agree at large $N$, as is expected for holographic theories. Under these
assumptions, the picture is completely general: for every holographic quiver whose nodes
are classical algebras, of any rank, the solution of the BAEs that carries the black hole
lies next to $u_\text{basic}$, and flows to the saddle at the origin under the
Bethe--Cardy map. (Results~\ref{res:i} and~\ref{res:ii} need no large $N$, and hold for exceptional algebras
as well.)

Finally, at finite $N$, the right-hand side of \eqref{eq:resultlargeN} can be sharpened.
In terms of the trial central charges $a$ and $c$,
\begin{equation}\label{eq:resultfiniteN}
    \log\mathcal{I}_{\hat u}
    =-\frac{2\pi i\,(2\omega-\eta)}{27\,\omega^2}
    \Big[(2\omega-\eta)^2\,(5a-3c)-9\,(1+2\omega^2)\,(a-c)\Big]+\log\Gamma_Z+\ldots\ ,
\end{equation}
where the ellipsis is nonperturbative in $\varepsilon$, and $\Gamma_Z$ is the order of the
center that acts trivially on the matter, \eqref{eq:GammaZ}. The Laurent part of this
expression in $\omega$ is the Cardy-like formula \eqref{eq:ABCDcardy}, term by term, including
the one in $c-a$ and the finite term $\log\Gamma_Z$. We prove the part of
\eqref{eq:resultfiniteN} that comes from the matter (appendix~\ref{sub:analytics3}); the rest
is a numerical observation in our two examples (section~\ref{sec:results}).

Table~\ref{tab:claims} collects these statements, with the regime in which each of them
holds and the place where it is derived.
\begin{table}[ht!]
\centering
\small
\renewcommand{\arraystretch}{1.25}
\newcommand{\tb}{\hangindent=1em\hangafter=1\makebox[1em][l]{\textbullet}}
\begin{tabular}{@{}>{\raggedright\arraybackslash}p{0.42\textwidth}cc>{\raggedright\arraybackslash}p{0.19\textwidth}l@{}}
\toprule
 & $\varepsilon$ & $N$ & status & where \\
\midrule
\multicolumn{5}{@{}l}{\emph{The basic solution $u_\text{basic}$}} \\
\tb solves the BAEs up to a convergent series of nonperturbative terms
\eqref{eq:resultresidual}
 & any & any & proved & app.~\ref{sub:seedproof} \\
\addlinespace
\multicolumn{5}{@{}l}{\emph{The solution over the origin, $\hat u=u_\text{basic}+\delta$}} \\
\tb lies next to $u_\text{basic}$ with the displacement \eqref{eq:resultdelta}
 & any & any & proved for small $\varepsilon$, and for large $N$ given a bound on the Jacobian; numerical otherwise
 & \makecell[tl]{prop.~\ref{prop:existence},\\ sec.~\ref{sub:SYMnumerics},~\ref{sub:laufernumerics}} \\
\tb goes to the origin under the Bethe--Cardy map
 & $\to0$ & any & proved & sec.~\ref{sec:cardybethe} \\
\addlinespace
\multicolumn{5}{@{}l}{\emph{Its contribution to the Bethe Ansatz formula}} \\
\tb is the entropy function \eqref{eq:resultlargeN}
 & any & large & derived & app.~\ref{sub:analytics3} \\
\tb is \eqref{eq:resultfiniteN} up to nonperturbative terms
 & small & any & proved for the matter, numerical for the rest
 & app.~\ref{sub:analytics3} \\
\addlinespace
\multicolumn{5}{@{}l}{\emph{The index}} \\
\tb is given by that contribution, where it grows
 & small & large & assumed, tested at low rank
 & sec.~\ref{sub:SYMnumerics},~\ref{sub:laufernumerics} \\
\tb agrees with it in the Laurent part \eqref{eq:logILaurent}
 & $\to0$ & large & known from the Cardy-like limit & sec.~\ref{sub:tworoutes} \\
\bottomrule
\end{tabular}
\caption{What we show, in which regime, and where. The column of $\varepsilon$ says where a
statement holds. Nothing is expanded in $\varepsilon$, except in the two rows marked
``$\to0$'', which concern the Cardy-like limit. Where our proof only covers small
$\varepsilon$, meaning below a threshold set by $e^{-k_0/\varepsilon}$, the status says so.
The statement on the entropy function relies on the solution lying next to
$u_\text{basic}$.}
\label{tab:claims}
\end{table}

\subsection{Summary of results}
\label{sub:summary}

Since the paper is long, we summarize its results here in words.

\paragraph{The black hole.} For any $\mathcal{N}=1$ holographic quiver (with $a=c$ at large $N$), toric or
not, with classical gauge algebras of equal ranks or not, and matter fields with at most two
indices, we identify the solution of the BAEs that carries the black hole entropy. It lies next to the basic solution, $\omega$ times the Weyl vector divided by the dual
Coxeter number on each node, at a distance that is nonperturbative in $\varepsilon$ and decreases with the rank. We prove that it exists for $\varepsilon$ below a threshold that does
not depend on the rank, and at any $\varepsilon$ for large $N$, given a bound on the inverse of
one explicit matrix, which we check numerically but also interpret as those degenerate $\omega$ where multiple solutions collapse into one. Its contribution to the Bethe Ansatz formula
at large $N$ is the entropy function of the dual black hole, at finite values of the chemical
potentials: no Cardy-like limit is taken, and the limit only serves as a guide. That this
contribution is the index rests on one assumption, the dominance of the solution, which we
test at low rank, where the index can be computed independently (via numerical evaluation of the localization formula).\footnote{\label{foot:trapez}By localization, the index is the
integral \eqref{eq:int_formula} over the holonomies, which we evaluate numerically with the
trapezoidal rule.} At finite $N$ the same
contribution reproduces the Cardy-like formula of \cite{Amariti:2021ubd} term by term,
including the term in $c-a$ and the finite term $\log\Gamma_Z$, which comes from the images
of the solution under the center. We prove this for the part that comes from the matter, and
observe it numerically for the rest.

\paragraph{Two examples.} For $\mathcal{N}=4$ SYM with orthogonal and symplectic gauge
algebras we recover the entropy of the black holes in the orientifold
AdS$_5\times\mathbb{RP}^5$, and we test our results numerically up to $N=200$. For Laufer's
quiver, dual to a nontoric $\mathrm{SE}_5$, the black hole is found on a second
sheet of the index, where the BAEs are new, and we test our results up to $N=100$. There the
entropy function depends on the baryonic chemical potential, which predicts the entropy of a
black hole with baryonic charge, yet to be constructed in supergravity. On the canonical
sheet, the BAEs of Laufer's theory have no isolated solution at all, only a continuous
family.

\paragraph{The Bethe--Cardy map.} The BAEs are finite-difference equations for the action
whose saddle points give the Cardy-like limit. As $\varepsilon\to0$ a solution flows to a
saddle, with the same leading growth of its contribution to the index, and the solutions over
a given saddle are labeled by the branch of a logarithm. Call a wall a locus of holonomies
where the argument of a chiral multiplet is an integer. Every nondegenerate saddle is reached,
whether it lies on a wall or off it. Besides the familiar saddles at rational points, the map
brings out saddles of three other kinds, which we call exotic. Some are ordinary saddles, off
the walls, but at points that depend on the chemical potentials. Others lie on a wall: they are
saddles of the leading action restricted to it, and the solutions that end on them contribute
through residues of the integrand. The last are degenerate, and the Jacobian of the solutions
over them is nonperturbative in $\varepsilon$. All three kinds already occur at low rank in the $B$ and $C$ series: saddles on a wall and
degenerate saddles for $B_2\cong C_2$ SYM, and $\Delta$-dependent ordinary saddles for $B_3$.
At ranks three and four of these series solutions on a wall are the majority. Exotic saddles
play no role for the black hole, but they can dominate the index elsewhere.

\subsection{Outline}
This paper is organized as follows. In section~\ref{sec:cardybethe} we construct the
Bethe--Cardy map, and describe the solutions that do not flow to an ordinary saddle. In
section~\ref{sec:results} we apply the results of section~\ref{sec:basic} to $\mathcal{N}=4$
SYM with $BC\!D$ gauge algebra and to Laufer's theory. The results are analytic; the numerics
presented there are only needed to test the assumptions behind them. Section~\ref{sec:conc} collects what is left
open. The conventions for the index, its sheets and the Bethe Ansatz formula are in
appendix~\ref{sec:trace}, the derivations of the results of section~\ref{sec:basic} in
appendix~\ref{app:basic}, the comparison between the contributions of solutions and of saddles
in appendix~\ref{app:contributions}, the Cardy saddles of SYM in
appendix~\ref{app:cardysaddlesSYM}, and Laufer's theory, on both sheets, in
appendix~\ref{sec:laufer}. On the canonical sheet Laufer's theory is special: its BAEs have \emph{no} isolated
solution, only a continuous family, and one of a particularly simple kind, a product of
tori. (We are not aware of similar examples in the literature, in type $A$ or beyond.) It
is therefore a natural case on which to test the proposals for how such families contribute
(e.g., \cite{Cabo-Bizet:2024kfe}, \cite[{Ref.~[64] cited in footnote~4}]{Aharony:2024ntg}, and \cite[Sec.~8]{Fazzi:2026fao}). We hope to come back to it.

A reader interested only in the black hole can read section~\ref{sec:basic},
section~\ref{sub:GammaZ}, section~\ref{sec:results} and appendix~\ref{app:basic}. The rest of
section~\ref{sec:cardybethe}, and appendices~\ref{app:contributions}
and~\ref{app:cardysaddlesSYM}, concern the relation between the Bethe Ansatz and the
Cardy-like limit, which guides the search for the solution but is not needed to follow its
derivation.

\section{The Bethe--Cardy map}
\label{sec:cardybethe}

The relation between the Bethe Ansatz and the Cardy-like limit of the index has been
discussed extensively
\cite{Choi:2018hmj,Honda:2019cio,ArabiArdehali:2019tdm,Cabo-Bizet:2019osg,Kim:2019yrz,ArabiArdehali:2019orz,Amariti:2024bsr,ArabiArdehali:2026kvt}
mostly for specific theories and, within those, for specific solutions or saddles. Here
we take a more systematic view. The Cardy-like limit is an
infinitesimal version of the Bethe Ansatz: the BAEs are finite-difference equations, whose
leading terms, as the step $\omega$ becomes small, are the saddle-point equations of the
Cardy-like limit. The resulting map from solutions to saddles is what tells us, in
section~\ref{sec:basic}, where to look for the solution that carries the black hole, and
this is the use we make of it. On the way we find that not every solution flows to a saddle
of the familiar kind (section~\ref{sub:walls}). How the contributions of a solution and of
its image compare beyond the leading order plays no role in our results, and is discussed
in appendix~\ref{app:contributions}. Throughout this section the solutions of the BAEs are
isolated; continuous families are discussed in section~\ref{sec:conc}.

\subsection{Conventions in brief}
\label{sub:conventions}

Our conventions are those of \cite{Benini:2018mlo,Fazzi:2026fao,Eghrari:2026hhq}, and are spelled
out in appendix~\ref{sec:trace}. Here is what this section needs.

We consider the index at equal angular fugacities, $p=q\eqqcolon e^{2\pi i\omega}$. As a function of the fugacities, it lives on
several sheets, labeled by an integer $\eta$: $\eta=0$ is the usual index, the canonical sheet, and for $\eta=\pm1$, the black hole sheet, $(-1)^F$ is replaced by $e^{\mp\pi iR}$
(appendix~\ref{sub:sheets}). A chiral multiplet with R-charge $r_I$ and flavor chemical
potential $\xi_I$ enters through the combination \eqref{eq:DeltaI},
\begin{equation*}
    \Delta_I \coloneqq r_I\Big(\omega-\frac\eta2\Big)+\xi_I\ .
\end{equation*}
The gauge algebra is $\alg$. A global form $G$ of the gauge group fixes a cocharacter
lattice $L$, and we write the holonomy as $u=\sum_iu^iv_i$ in a basis $\{v_i\}$ of $L$. The
index is the integral over the holonomies \eqref{eq:int_formula} of
\begin{equation*}
    \mathcal{Z}(u;\Delta_I,\omega) \coloneqq  \frac{\prod_I\prod_{\rho\in\mathcal{R}_I}
    \tilde\Gamma\big(\langle\rho,u\rangle+\Delta_I;\omega\big)}
    {\prod_{\alpha\in\Phi}\tilde\Gamma\big(\langle\alpha,u\rangle;\omega\big)}\ ,
\end{equation*}
times a constant $\kappa_\alg$, with $\tilde\Gamma$ the elliptic gamma function, $\rho$ the
weights of the matter representations $\mathcal{R}_I$, and $\alpha$ the roots.

The Bethe operators \eqref{eq:BAops} are the ratios
\begin{equation*}
    Q_i(u;\Delta_I,\omega)\coloneqq 
    \frac{\mathcal{Z}(u-\omega v_i;\Delta_I,\omega)}{\mathcal{Z}(u;\Delta_I,\omega)}\ ,
    \quad i=1,\ldots,\rk\alg\ ,
\end{equation*}
and the BAEs are
\begin{equation}\label{eq:BAEs}
    Q_i=1\ ,\quad i=1,\ldots,\rk\alg\ .
\end{equation}
When their solutions are isolated, the Bethe Ansatz formula
\eqref{eq:index-finite} writes the index as the finite sum
\begin{equation*}
    \mathcal{I}(\Delta_I,\omega)=\kappa_\alg
    \sum_{\hat u}\big|\mathcal{S}_\text{gauge}(\hat u)\big|\,
    \frac{\mathcal{Z}(\hat u;\Delta_I,\omega)}{H(\hat u;\Delta_I,\omega)}\ ,\qquad
    H\coloneqq \det_{ij}\left(\frac{1}{2\pi i}\frac{\partial\log Q_i}{\partial u^j}\right)\ ,
\end{equation*}
over the physical solutions $\hat u$, those at which $\mathcal{Z}$ does not vanish, taken up to the group
$\mathcal{S}_\text{gauge}$ of \eqref{eq:Sgauge}: the Weyl group, and the shifts of $u$ by
the center elements that act trivially on the matter, along the two periods $1$ and $\omega$.
The factor $|\mathcal{S}_\text{gauge}(\hat u)|$ is then the size of the orbit of $\hat u$.

Throughout the paper we write $\omega\eqqcolon \varepsilon\,\varpi$, with
$\varepsilon\coloneqq |\omega|$ and the phase $\varpi$ fixed, so that the Cardy-like
limit is $\varepsilon\to0$ along a ray in the upper half-plane. We keep $\omega$ inside
formulas, and use $\varepsilon$ for limits and orders.

\subsection{The Cardy-like limit}
\label{sub:cardysaddle}

By localization, the index \eqref{eq:SCI_def} is also the supersymmetric partition
function on $S^1\times S^3$.\footnote{Up to a factor $e^{-\beta E_\text{c}}$, with
$E_\text{c}$ the supersymmetric Casimir energy \cite{Assel:2014paa}, which plays no role
here.} To read off the geometry we keep for a moment the two angular momenta $J_1$, $J_2$
of section~\ref{sub:knownBH} distinct, with chemical potentials $\sigma$ and $\tau$: in
\eqref{eq:SCI_def}, $p\eqqcolon e^{2\pi i\sigma}$ is the fugacity of $J_1+\tfrac R2$ and
$q\eqqcolon e^{2\pi i\tau}$ that of $J_2+\tfrac R2$. For purely imaginary $\sigma$ and $\tau$,
\begin{equation}\label{eq:geom}
    2\pi i\sigma=-\frac{\beta b}{r_3}\ ,\quad 2\pi i\tau=-\frac{\beta}{r_3\,b}\ ,
\end{equation}
with $\beta$ the circumference of $S^1$, $r_3$ the radius of $S^3$, and $b$ a squashing
parameter, while real parts of $\sigma,\tau$ twist $S^3$ over $S^1$ \cite{Cassani:2021fyv}.
Small $|\sigma|,|\tau|$ at fixed $b$ is thus the small-circle, or ``high-temperature'', limit
$\beta/r_3\to0$. At $p=q$, the case of this paper, only $J_1+J_2$ is seen, the sphere is
round, $b=1$, and $\omega=i\beta/(2\pi r_3)$ up to the twist.

The outcome of the Cardy-like limit depends on where the $\Delta_I$ end up
modulo $1$, and hence on the flavor chemical potentials, which are conjugate to the flavor
charges. Since the black holes we are after carry R-charge but no flavor charge,\footnote{For
$\mathcal{N}=4$ SYM with any $\alg$, the flavor charges are the differences of the three
Cartan charges $Q_a$ of $\mathfrak{so}(6)_R$, and the universal black hole has
$Q_1=Q_2=Q_3$. Laufer's theory has a single flavor symmetry, a baryonic $\U(1)_B$
under which the bifundamentals $A$ and $B$ have charges $\pm1$; it does not mix with the R-symmetry
\cite{Amariti:2021ubd}, and the universal black hole carries no charge under it.} we keep
the flavor chemical potentials small, $\xi_I=\mathcal{O}(\varepsilon)$ (for the reason
given in section~\ref{sub:knownBH}). Then \eqref{eq:DeltaI} gives
\begin{equation}\label{eq:Deltalimit}
    \Delta_I\ \longrightarrow\ -\frac{\eta\,r_I}{2}\ .
\end{equation}
At $\eta=0$ all $\Delta_I$ vanish, and $\log\mathcal{I}$ has no term of order
$\varepsilon^{-2}$: its leading behavior, controlled by $\operatorname{Tr}R$, is the one of
\cite{DiPietro:2014bca}.\footnote{In this paper, ``Cardy-like limit'' and ``Cardy
equations'' always refer to $\eta=\pm1$. The ``Cardy limit'' introduced in
\cite{DiPietro:2014bca} and developed in
\cite{ArabiArdehali:2015ybk,ArabiArdehali:2016vpb,DiPietro:2016ond} corresponds to $\eta=0$ in the present notation; for more recent
developments see, e.g., \cite{Cassani:2021fyv,ArabiArdehali:2021nsx,Ohmori:2021sqg}.} At
$\eta=\pm1$, $\log\mathcal{I}$ grows as $\varepsilon^{-2}$, with a coefficient fixed by the
central charges that reproduces the entropy of the dual black hole
\cite{Choi:2018hmj,Honda:2019cio,ArabiArdehali:2019tdm,Kim:2019yrz,Cabo-Bizet:2019osg,Amariti:2021ubd,Cassani:2021fyv}.
When the two sheets are related by a flavor rotation (appendix~\ref{sub:sheets}), as is the case for SYM, but not for Laufer's theory, the black hole is also reached at $\eta=0$, at finite $\xi_I$.

\subsubsection{Saddle points}
\label{subsub:saddles}

We write the index \eqref{eq:int_formula} as a matrix model
\begin{subequations}\label{eq:matrixmodel}
\begin{equation}
    \mathcal{I}(\Delta_I,\omega)=
    \int_{[0,1]^{\rk\alg}}e^{S(u;\Delta_I,\omega)}
    \prod_{i=1}^{\rk\alg}du^i
\end{equation}
with effective action
\begin{equation}
    S(u;\Delta_I,\omega)\coloneqq
    \log\left(\kappa_\alg\,\mathcal{Z}(u;\Delta_I,\omega)\right)\ .
\end{equation}
\end{subequations}
At $\eta=\pm1$, as argued, $S$ scales as $\varepsilon^{-2}$ as $\varepsilon \to 0$, and the integral is amenable to steepest descent:
\begin{equation}\label{eq:cardysum}
    \mathcal{I}(\Delta_I,\omega)\ \simeq\
    \sum_{\hat u\,\in\,\text{saddles}}
    \mathcal{I}_{\text{Cardy}}(\hat u)\ ,
\end{equation}
where $\simeq$ means that each saddle contributes at leading order in $\varepsilon$. The sum runs over the solutions of the
saddle-point equations
\begin{equation}\label{eq:cardy}
    \partial_iS(u;\Delta_I,\omega)\coloneqq
    \frac{\partial S(u;\Delta_I,\omega)}{\partial u^i}=0\ , \quad i=1,\ldots,\rk \alg \ ,
\end{equation}
and $\mathcal{I}_{\mathrm{Cardy}}(\hat u)$ is the Gaussian contribution of the saddle
$\hat u$ (appendix~\ref{app:contributions}). The sum runs over the saddles through which the
contour of integration can be deformed, and on its way the contour may cross poles of the
integrand, whose residues add to it. In the region of chemical potentials relevant to the
black hole, the dominant saddle is the origin \cite{Choi:2018hmj,Honda:2019cio,ArabiArdehali:2019tdm}.

\subsubsection{The Cardy-like limit of the index for \texorpdfstring{$\mathcal{N}=1$}{N=1} theories}
\label{subsub:cardyformula}

For any classical gauge algebra $\alg$, at $\eta=\pm1$, and for chemical potentials such that
the dominant saddles are the origin and its images under the center,\footnote{For a quiver, the origin is the point at which the holonomies of all nodes
vanish, and its images under the center are those under $Z_\text{mat}(\widetilde G)$,
which shifts the holonomies of all nodes at once.} the right-hand side of \eqref{eq:cardysum} adds up
to \cite[Eq.~(3.1)]{Amariti:2021ubd}:\footnote{The same formula was later derived in
\cite{Cassani:2021fyv}, also at $p\neq q$, and in \cite{ArabiArdehali:2021nsx}, also near
other roots of unity.}
\begin{align}\label{eq:ABCDcardy}
    \log\mathcal{I}_{\text{Cardy}}(\hat u_\text{dominant})=&\
    \frac{4\pi i\,(\eta-6\omega+12\eta\omega^2)}{27\,\omega^2}\,(3c-2a)
    +\frac{8\pi i\,(2-5\eta\omega)}{6\,\omega}\,(c-a)\ + \nonumber \\
    &+\log\Gamma_Z+\mathcal{O}(\varepsilon)\ .
\end{align}
Here $a$ and $c$ are the
trial central charges, evaluated with R-charges $\hat\Delta_I\coloneqq2\Delta_I/(2\omega-\eta)$, with $\Delta_I$ defined in
\eqref{eq:DeltaI}, so that $\hat\Delta_I=r_I+2\xi_I/(2\omega-\eta)$, which reduces to the
superconformal R-charges at $\xi_I=0$; $\Gamma_Z$ is the order of
$Z_\text{mat}(G)$ for the simply connected global form $G$ (section~\ref{sub:GammaZ}). At $\xi_I=0$, $a$ and $c$ are the central charges of the
$\mathcal{N}=1$ CFT. When they agree at large $N$, as for holographic $\mathcal{N}=1$ CFTs, the terms of order $N^2$ of
this formula are the Laurent part \eqref{eq:logILaurent} of the entropy function of the
universal black hole (section~\ref{sub:tworoutes}). This holds for every gauge algebra of
classical type, not only for $\su{N}$ quivers: the gauge algebra enters through $a$, $c$ and
$\Gamma_Z$ alone.

The term of order $\varepsilon$ is also known: it is
$-2\pi i\,\omega\cdot\tfrac{4}{27}(a+3c)$, i.e., the supersymmetric Casimir energy \cite{Assel:2014paa}, conjectured
in \cite{Cassani:2021fyv} and obtained in \cite{ArabiArdehali:2021nsx}. With
it, \eqref{eq:ABCDcardy} becomes \eqref{eq:resultfiniteN}, a cubic polynomial in $\omega$
divided by $\omega^2$, and what remains is expected to be nonperturbative in $\varepsilon$.

The formula requires the $\hat\Delta_I$ to define an anomaly-free R-symmetry preserved by
the superpotential \cite[Eq.~(3.9)]{Amariti:2021ubd}, \cite{Cassani:2021fyv}:
\begin{equation}\label{eq:Dhatanomaly}
    \sum_{I\in M}\hat\Delta_I=2\ ,\quad
    \sum_I\mathcal{T}_a(\mathcal{R}_I)\,\hat\Delta_I=n_a\ .
\end{equation}
These are the conditions on $R'$ of appendix~\ref{sub:sheets}, now with no integrality
required: near $\xi_I=0$ they are solved by $\hat\Delta_I=r_I$ for any theory with
R-charges $r_I\in(0,2)$, Laufer's included. The black hole sheet reduces to the canonical
one only if they also have a solution in even integers. This is why the Cardy-like
formula applies to Laufer's theory, while its BAEs on the black hole sheet are new
(appendix~\ref{sec:laufer}).

\subsection{Expansion of the saddle-point equations}
\label{sub:cardyexp}

We assume three properties of $S$ and of its saddles. They follow from the structure of
$\mathcal{Z}$ as a product of elliptic gamma functions, as long as the saddle does not lie
on one of the walls of section~\ref{sub:walls}.\footnote{Where a root vanishes, as at the
origin, the vector multiplets add to $S_{-1}$ a term that is not differentiable, and the
Cardy equations of order $\omega^{-1}$ are modified (appendix~\ref{app:cardysaddlesSYM}). This
affects neither the leading order, which defines the map below, nor the BAEs, in which the
vector multiplets enter only through a sign.}
\begin{enumerate}
    \item[\emph{i)}] The complexified holonomy $u=(u^1,\ldots,u^{\rk\alg})$ admits an expansion in
    $\omega$,
    \begin{equation}\label{eq:uexp}
        u(\omega)=u^{(0)}+\omega\,u^{(1)}
        +\omega^2u^{(2)}+\mathcal{O}(\varepsilon^3)\ .
    \end{equation}
    This is more general than the Ansatz common in the literature, in which each
    component of $u$ is a real combination of the two periods $1$ and $\omega$ (see e.g.,
    \cite{Cabo-Bizet:2019osg,ArabiArdehali:2019orz,Amariti:2020jyx}), and which
    truncates \eqref{eq:uexp} at first order, with $u^{(0)}$ and $u^{(1)}$ real. This allows us in particular to consider $\Delta_I$-dependent saddles, see appendix \ref{sub:higherranks}.
    \item[\emph{ii)}] At fixed phase $\varpi$, $S(u;\omega)$, short for $S(u;\Delta_I,\omega)$, is a
    Laurent series in $\omega$ starting at order $\omega^{-2}$,
    \begin{equation}\label{eq:Sexp}
        S(u;\omega)=\frac{S_{-2}(u)}{\omega^2}
        +\frac{S_{-1}(u)}{\omega}+S_0(u)
        +\omega\,S_1(u)+\mathcal{O}(\varepsilon^2)\ .
    \end{equation}
    \item[\emph{iii)}] The dependence of $S$ on $u$ at leading order is
    polynomial (via Bernoulli polynomials).
\end{enumerate}
We suppress the dependence on $\Delta_I$ throughout, and work to the accuracy
of \eqref{eq:Sexp}, disregarding the logarithmic and nonperturbative corrections in $\varepsilon$ known to be present
\cite{Cabo-Bizet:2019osg,GonzalezLezcano:2020yeb,Amariti:2021ubd,Amariti:2020jyx}; these do not affect the
comparison below, which is order by order in $\varepsilon$.

Substituting \eqref{eq:uexp} and \eqref{eq:Sexp} into \eqref{eq:cardy} and
expanding about $u^{(0)}$, we collect terms by degree in $\omega$.\footnote{The leading order of this comparison appears in
\cite[App.~B]{ArabiArdehali:2026kvt}, in a different language. There the BAEs are written
through the twisted superpotential on $T^2$, and for solutions away from the walls, on a
fixed branch of the logarithm, they are shown to reduce to \eqref{eq:cardyLO} as
$\varepsilon\to0$ with $\omega$ purely imaginary; our $S_{-2}$ is, up to normalization,
the function $Q$ there. That reference further identifies the critical points of $Q$ with
the zeros of the perturbative D-term potential of the gauge theory on
$\mathbb{R}^3\times S^1$. We thank A.~Arabi Ardehali for bringing it to our attention.}  At
order $\omega^{-2}$,
\begin{equation}\label{eq:cardyLO}
    \partial_iS_{-2}(u^{(0)})=0\ ,
\end{equation}
which fixes $u^{(0)}$ and defines the leading Hessian
\begin{equation}\label{eq:hessian}
    \mathcal{H}^{(0)}_{ij}\coloneqq\partial_i\partial_jS_{-2}(u^{(0)})\ .
\end{equation}
At order $\omega^{-1}$,
\begin{equation}\label{eq:deg-1}
    \sum_{j=1}^{\rk\alg}\mathcal{H}^{(0)}_{ij}\,u^{(1)}_j
    +\partial_iS_{-1}(u^{(0)})=0\ ,
\end{equation}
so that, when $\mathcal{H}^{(0)}$ is invertible,
\begin{equation}\label{eq:CardyOrd1}
    u^{(1)}_i=-\sum_{j=1}^{\rk\alg}(\mathcal{H}^{(0)})^{-1}_{ij}\,
    \partial_jS_{-1}(u^{(0)})\ .
\end{equation}
The higher orders fix $u^{(2)},u^{(3)},\ldots$ in the same way, each through a linear
equation with the same matrix $\mathcal{H}^{(0)}$.

\subsection{The BAEs as finite-difference equations}
\label{sub:finitediff}

To compare the two methods we recall a defining property of the Bethe operators
\eqref{eq:BAops}: they implement a shift of
the holonomy vector $u$ by $\omega$ along the $i$-th direction \cite[Eq.~(2.24)]{Benini:2018mlo},
\begin{equation}\label{eq:Qshift}
    Q_i(u;\Delta_I,\omega)\,\mathcal{Z}(u;\Delta_I,\omega)
    =\mathcal{Z}(u-\omega\,v_i;\Delta_I,\omega)\ ,
\end{equation}
where $v_i$ is the $i$-th element of the primitive basis of
appendix~\ref{sec:trace}. Taking logarithms and suppressing the parameters,
\begin{equation}\label{eq:logQ}
    \log Q_i(u)=S(u-\omega v_i)-S(u)\eqqcolon-\nabla_iS\ ,
\end{equation}
so that the BAEs, $Q_i=1$, become the finite-difference equations
\begin{equation}\label{eq:BAEdiff}
    \nabla_iS=2\pi i\,w_i\ ,\quad w_i\in\mathbb{Z}\ ,
\end{equation}
the integers $w_i$ recording the branch of the logarithm. Comparing
\eqref{eq:BAEdiff} with \eqref{eq:cardy} already makes the relation between the
two methods plain: the Cardy equation is the derivative, and the BAE the finite
difference of step $\omega$, of the \emph{same} effective action.

\subsubsection{Expansion of the finite-difference equations}
\label{subsub:bethexp}

Away from the walls, $S$ is smooth along the step, and the shift can be written as a translation,
$S(u-\omega v_i)=e^{-\omega\partial_i}S(u)$. Dividing by $\omega$ for
comparison with \eqref{eq:cardy},
\begin{equation}\label{eq:diffexp}
    \frac{1}{\omega}\nabla_iS
    =\sum_{m\geq1}\frac{(-1)^{m+1}\omega^{m-1}}{m!}\,
    \partial_i^{\,m}S(u)\ .
\end{equation}
Inserting \eqref{eq:Sexp}, the leading order reproduces \eqref{eq:cardyLO}
exactly, with the same Hessian \eqref{eq:hessian}. At order $\omega^{-1}$, however,
\begin{equation}\label{eq:bethedeg-1}
    \sum_{j=1}^{\rk\alg}\mathcal{H}^{(0)}_{ij}u^{(1)}_j+\partial_iS_{-1}(u^{(0)})
    -\tfrac12\,\partial_i^2S_{-2}(u^{(0)})=2\pi i\,w_i\ ,
\end{equation}
so that
\begin{equation}\label{eq:BAEOrd1}
    u^{(1)}_i=\sum_{j=1}^{\rk\alg}(\mathcal{H}^{(0)})^{-1}_{ij}
    \Big(2\pi i\,w_j-\partial_jS_{-1}(u^{(0)})
    +\tfrac12\,\partial_j^2S_{-2}(u^{(0)})\Big)\ .
\end{equation}
Comparison with the Cardy result \eqref{eq:CardyOrd1} shows that the first
subleading corrections already differ, by the branch integers $w_j$ and by the
term $\tfrac12\partial_j^2S_{-2}$, the latter being the leading finite-difference
correction to the derivative. The higher orders differ in the same way.

\subsection{The Bethe--Cardy map}
\label{sub:cardymap}

The two expansions can now be compared order by order. At leading order they agree: \eqref{eq:cardyLO} is the same
equation in both cases. Hence the leading term $u^{(0)}$ of a solution of the BAEs that
obeys the assumptions of section~\ref{sub:cardyexp} is
\emph{automatically} a solution of the leading Cardy equation. We call
\begin{equation}\label{eq:cardymap}
    \hat{u}_{\mathrm{BAE}}\ \longmapsto\ \hat{u}^{\,(0)}_{\mathrm{Cardy}}
    \coloneqq \hat{u}^{\,(0)}_{\mathrm{BAE}}
\end{equation}
the \emph{Bethe--Cardy map}. This correspondence has been used implicitly in the literature for
some time (e.g., \cite{ArabiArdehali:2019orz,Cabo-Bizet:2019osg,GonzalezLezcano:2020yeb}), and its leading order
was also derived in
\cite[App.~B]{ArabiArdehali:2026kvt}.\footnote{The derivation in \cite[App.~B]{ArabiArdehali:2026kvt} is carried out
for real holonomies and flavor chemical potentials, on a fixed branch of the
logarithm and away from walls. The authors note that this does not by itself
establish a one-to-one correspondence between Bethe vacua and stationary
points. On the contrary, we perform our derivation at complex
chemical potentials, and we find that the resulting map is in general not
injective, with fibers labeled by the branch integers, that it reaches every
nondegenerate saddle, and that some solutions end on walls or over degenerate
saddles (section~\ref{sub:walls}).}

The map is not injective, and \eqref{eq:BAEOrd1} shows why: for a given
$u^{(0)}$, the Cardy equation \eqref{eq:CardyOrd1} determines $u^{(1)}$
uniquely, whereas the BAE determines it only up to the choice of branch
integers $w_i$. Distinct solutions of the BAEs differing in the
$w_i$ therefore share a Cardy image, and the fibers of \eqref{eq:cardymap} are
labeled by these integers.

In the other direction, the map reaches every saddle of the familiar kind. Take a saddle
$u^{(0)}$ that does not lie on a wall, and at which $\mathcal{H}^{(0)}$ is invertible. Between
two walls the logarithms of the Bethe operators are affine functions of $u$, up to nonperturbative terms (appendix~\ref{sub:seedproof}). Without these terms the BAEs are
linear equations, which for each choice of the branch integers have a single solution near
$u^{(0)}$, with the expansion \eqref{eq:uexp} and $u^{(1)}$ given by \eqref{eq:BAEOrd1}.
Since the Jacobian of the BAEs there is invertible, of order $1/\varepsilon$, a true
solution lies at a distance nonperturbative in $\varepsilon$ from it, by the implicit function theorem
or, quantitatively, by the Newton--Kantorovich theorem of appendix~\ref{sub:seedproof}.
Hence:
    \emph{every nondegenerate Cardy saddle off the walls lies in the image of the Bethe--Cardy map.}
The solution over the origin of section~\ref{sec:basic} is the simplest example: the
basic solution is the point $u^{(0)}+\omega\,u^{(1)}$ over the origin for one choice of the
branch integers, with $u^{(1)}=\rho_\mathcal{W}/h^\vee$, and for $\su{N}$ nodes of equal
rank the nonperturbative terms vanish. Degenerate saddles, and saddles on a wall, are
the subject of section~\ref{sub:walls}.

A solution and its image contribute to the index with the same leading growth. Substituting
\eqref{eq:uexp} into \eqref{eq:Sexp}, the leading condition \eqref{eq:cardyLO} removes
$u^{(1)}$ from the terms of order $\omega^{-2}$ and $\omega^{-1}$, so that both
contributions behave as
\begin{equation}\label{eq:samegrowth}
    \exp\bigg[\frac{S_{-2}(u^{(0)})}{\omega^2}+\frac{S_{-1}(u^{(0)})}{\omega}\bigg]\ ,
\end{equation}
times $\varepsilon^{\rk\alg}$ and a factor of order one (appendix~\ref{app:contributions}).
The solutions that carry the black hole are therefore those in the fiber over the dominant
saddle, the origin. Whether the sum over the solutions and the sum over the saddles agree
contribution by contribution beyond this order is a separate question, which does not
enter our results; we discuss it in appendix~\ref{app:contributions}.

\subsection{Solutions on walls and degenerate saddles}
\label{sub:walls}
\label{sub:BAEmatterwall}

The argument of section~\ref{sub:cardymap} needs two things: the limit $u^{(0)}$ must not
lie on a wall, and the Hessian there must be invertible. A \emph{wall} is a locus where
the argument of a chiral multiplet is an integer,\footnote{The name is borrowed from the walls of the alcoves of the affine Weyl group, the hyperplanes $\langle\alpha,u\rangle\in\zz$, in which a root replaces the weight and there is no shift. In \cite{Ardehali:2021irq} these loci are called ``singular hyperplanes''.}
\begin{equation}\label{eq:wall}
    \langle\rho_*,u^{(0)}\rangle+\Delta_I\in\zz
\end{equation}
for a weight $\rho_*$ of $\mathcal{R}_I$, with $\Delta_I$ standing for its value at
$\varepsilon=0$. (The vector multiplets enter the BAEs only through a sign, see
appendix~\ref{sub:BAformula}, and their walls play no role.) Some solutions of the BAEs
fail one condition or the other. The Bethe--Cardy map does not break down on them: it sends them to saddles only in a generalized sense: saddles on a wall, at which the gradient
of $S_{-2}$ does not vanish, and degenerate saddles. Together with the ordinary saddles whose
position depends on the $\Delta_I$ (appendix~\ref{sub:higherranks}), which the previous section
already covers, these are what we call exotic saddles.
None of these solutions flows to the origin, and they play no role for
the black hole. But they can dominate the index elsewhere, and the Bethe--Cardy map tells
us what they are. We describe them briefly, at leading order; examples are in
appendix~\ref{sub:cardyrank2}.

A careful steepest-descent evaluation of the integral would have to include the exotic
saddles too. We do not attempt it, and we describe them from the side of the BAEs only.
The Cardy side would tell us nothing more about the index, and the BAEs are much simpler
to analyze. The same holds for the ordinary saddles. Once the Bethe--Cardy map is
available, the Cardy equations only tell us where to look: their solutions are the
starting points from which the solutions of the BAEs are followed to finite~$\omega$.

\subsubsection{Solutions on a wall}
\label{subsub:solwall}

Across a wall $S_{-2}$ passes from one polynomial to
another, and along it, at a distance of order $\varepsilon$ from one another, lie the points
at which the argument belongs to the lattice $\zz+\omega\,\zz$. At these points the
elliptic gamma function of the multiplet has a pole or a zero, and so does one Bethe
operator. A solution of the BAEs can end next to such a point,
\begin{equation}\label{eq:wallansatz}
    \langle\rho_*,u\rangle+\Delta_I=n+\omega+d\ ,\qquad n\in\zz\ ,
\end{equation}
with $d$ vanishing faster than any power of $\varepsilon$. (Shifting $u$ by a multiple of
$\omega$ along a direction $v$ of $L$ with $\langle\rho_*,v\rangle=1$ maps solutions to
solutions, and brings any lattice point to the form $n+\omega$.) In the BAE along $v$ the
multiplet then enters through $\tilde\Gamma(n+d)/\tilde\Gamma(n+\omega+d)\simeq g/d$, with
$g$ the residue of the elliptic gamma function at its pole, and this BAE becomes an
equation for $d$,
\begin{equation}\label{eq:wallBAE}
    d\simeq g\,e^{S'(u-\omega v)-S'(u)}\ ,
\end{equation}
with $S'$ the effective action without the singular factor. The BAEs along the wall do not
contain $d$. Expanding both in $\omega$ as in section~\ref{subsub:bethexp}, with
$g\simeq\frac{\omega}{2\pi}\,e^{\pi i/(6\omega)}$, gives at leading order
\begin{equation}\label{eq:wallsaddle}
    \partial_iS_{-2}(u^{(0)})=\lambda\,\rho_{*i}\ ,\quad
    d=\frac{\omega}{2\pi}\,e^{-\lambda/\omega+\mathcal{O}(1)}\ ,\quad
    \operatorname{Re}\frac{\lambda}{\omega}>0\ .
\end{equation}
Together with \eqref{eq:wall}, the first equation says that $u^{(0)}$ is a saddle of
$S_{-2}$ restricted to the wall, with Lagrange multiplier $\lambda$: we call it a
\emph{saddle on the wall}. The second fixes the distance to the lattice point, and the
inequality, which makes it small, allows only one sign of the multiplier. The first-order
data along the wall follow as in \eqref{eq:BAEOrd1}, with the Hessian restricted to the
wall. The Bethe--Cardy map thus extends to these solutions, with a saddle on a wall as
their image.

Their contribution to the Bethe Ansatz formula is that of a residue. The Jacobian $H$ has
the same pole $1/d$ as the Bethe operator along $v$, so that $\mathcal{Z}/H$ stays finite
as $d\to0$. Up to terms of order $d$,
\begin{equation}\label{eq:wallZH}
    \frac{\mathcal{Z}(\hat u)}{H(\hat u)}=-2\pi i\,\frac{\operatorname{Res}\mathcal{Z}}{H_\parallel}\ ,
\end{equation}
where the residue is that of $\mathcal{Z}$ at its pole on the wall, at $\hat u-\omega v$, in
the variable $\langle\rho_*,u\rangle$, and $H_\parallel$ is the Jacobian of the BAEs along
the wall.\footnote{Computed in a basis of $L$ that contains $v$ and vectors along the wall.}
Its size is set by $S_{-2}(u^{(0)})$, as for an ordinary saddle. On the Cardy side,
contributions of this kind arise when the contour of \eqref{eq:matrixmodel} is deformed
across the poles of a chiral multiplet. The neighborhoods of the walls were analyzed
systematically in \cite{Ardehali:2021irq}, for real holonomies and real flavor fugacities.
There the multiplets that become light on a wall are kept exactly, through hyperbolic gamma
functions, and the index is dominated by the minima of the real part of the leading action,
which may lie on a wall. The saddles on a wall found here are of a different kind: the
gradient of $S_{-2}$ does not vanish at them, and the solution ends next to a pole of the
light multiplet, which the real contour of \cite{Ardehali:2021irq} avoids.

The surjectivity of section~\ref{sub:cardymap} extends to saddles on a wall. Transverse to the
wall, \eqref{eq:wallBAE} fixes $d$ explicitly; along it, the BAEs are ordinary type with the Hessian restricted to the wall. Hence every saddle on a wall
that is nondegenerate along it, and whose multiplier obeys the inequality
in~\eqref{eq:wallsaddle}, is reached as well.

We note that a solution can also end at an intersection of several walls. Then the singular
factors of all of them are removed from $S'$, \eqref{eq:wallsaddle} acquires one Lagrange
multiplier for each wall, each subject to its own inequality, and the contribution
\eqref{eq:wallZH} becomes an iterated residue.

\subsubsection{Degenerate saddles}
\label{subsub:smallJacobian}

The second condition fails at a saddle where the Hessian of $S_{-2}$ (restricted to the
wall, for a solution on a wall) is degenerate. Since the BAEs are linear up to nonperturbative terms, along a null direction of the Hessian they are then solved to
all orders in $\omega$ by a whole line of points, and only the nonperturbative terms select one. When a Weyl reflection, combined with a shift by the periods, fixes $u^{(0)}$
and reverses the null direction, the solution sits at its fixed point. It is isolated, but
its Jacobian $H$ is nonperturbative in $\varepsilon$, and its contribution to the Bethe Ansatz formula is
enhanced by as much, by a factor whose rate is set by the distance of $u^{(0)}$ to the
nearest walls. On the Cardy side the saddle belongs to a continuous
family of saddles, a case treated in \cite{Ardehali:2021irq} for real holonomies.

\subsubsection{Where they matter}

Solutions on a wall and solutions over degenerate saddles occur already at rank two, for
$B_2\cong C_2$ SYM. Solutions on a wall are absent for $\su{N}$ SYM at the ranks that we have
examined, $N\leq6$,\footnote{\label{fn:nonreduced} In the
nonreduced presentations of \cite{Fazzi:2026fao}, whose solutions do not contribute to the index,
solutions that flow to saddles on a wall may occur already for $\su{N}$. This is implicit in
\cite[App.~C.2.1]{ArabiArdehali:2019orz}.} while at ranks three and four of the $B$ and $C$ series they are the most
numerous kind (appendix~\ref{app:cardysaddlesSYM}). In the black hole region they are subleading, as far
as we could test, and the solution over the origin alone gives the index where it grows
(section~\ref{sub:SYMnumerics}). Elsewhere they can dominate: along the path of
figure~\ref{fig:B2Cardy}, two solutions on a wall are the largest terms of the Bethe Ansatz
formula at small $\varepsilon$ (appendix~\ref{subsub:cardyB2}). They must be kept in any
treatment of the index away from the black hole region.

\subsection[The multiplicity of a saddle and the term \texorpdfstring{$\log\Gamma_Z$}{log GammaZ}]{The multiplicity of a saddle and the term \texorpdfstring{$\boldsymbol{\log\Gamma_Z}$}{log GammaZ}}
\label{sub:GammaZ}

The Bethe--Cardy map also accounts for a finite term of the Cardy-like expansion. A
correction $\log\Gamma_Z$ to \eqref{eq:ABCDcardy}, with $\Gamma_Z$ the order of a center, has
long been known, for $\mathcal{N}=4$ SYM with any $ABC\!D$ gauge algebra and for
$\mathcal{N}=1$ CFTs built on them
\cite{GonzalezLezcano:2020yeb,Amariti:2020jyx,Amariti:2021ubd,Amariti:2023rci,Cassani:2021fyv,ArabiArdehali:2021sfg}.
It has been attributed to the one-form center symmetry of the theory, the saddle at the
origin coming with its images under the center. This cannot
be its origin. The index counts local operators, and is blind to the global form of the
gauge group (appendix~\ref{sub:BAformula}), whereas a change of global form changes the
center, and would rescale the contribution of the saddle by its order.

On the Bethe side the term has an elementary origin \cite{Benini:2018mlo,Benini:2018ywd, Fazzi:2026fao}. In the Bethe
Ansatz formula \eqref{eq:index-finite} each physical solution $\hat u$ is weighted by the
size of its orbit under $\mathcal{S}_\text{gauge}$. This is what the literature calls the
multiplicity of a solution, and it has a precise group-theoretic meaning: it counts the
solutions of the BAEs that $\mathcal{S}_\text{gauge}$ identifies. The orbit size depends on
the choices made, the global form $G$ and the basis of $L$, and so does the Jacobian $H$.
The full contribution of the solution,
\begin{equation}\label{eq:full-contribution}
    \big|\mathcal{S}_\text{gauge}(\hat u)\big|\;
    \mathcal{Z}(\hat u;\Delta_I,\omega)\,H(\hat u;\Delta_I,\omega)^{-1}\ ,
\end{equation}
does not \cite{Fazzi:2026fao,Eghrari:2026hhq}. It is this choice-independent combination,
evaluated on the solution over the origin, that produces the finite term in
\eqref{eq:ABCDcardy}, with
\begin{equation}\label{eq:GammaZ}
    \Gamma_Z\coloneqq\big|Z_\text{mat}(\widetilde G)\big|=[\Lambda_\text{mat}:\Lambda_\text{cr}]\ .
\end{equation}
Here $\widetilde G$ is the universal cover of $G$ (i.e., the simply connected global form),
$\Lambda_\text{cr}$ is the coroot lattice, and $\Lambda_\text{mat}$ is the lattice dual to
the matter weights, so that $Z_\text{mat}(G)=\Lambda_\text{mat}/L$ (a point already stressed in \cite[Sec.~3]{Amariti:2021ubd}). For adjoint matter
$Z_\text{mat}$ is the full center; for general matter it is smaller.

How the number $\Gamma_Z$ is apportioned between the two factors depends on the
presentation. Part of it is the orbit of the solution under the center shifts in
$\mathcal{S}_\text{gauge}$, which on the Cardy side is a degeneracy of saddles. Part is the
factor $[\Lambda_\text{mat}:L]^2$ relating $H$ computed in a basis of $L$ to $H$ computed in
a basis of $\Lambda_\text{mat}$, which on the Cardy side is an extra factor in the evaluation
of the Chern--Simons partition function
\cite{GonzalezLezcano:2020yeb,Amariti:2020jyx,Amariti:2021ubd,Amariti:2023rci,Cassani:2021fyv,ArabiArdehali:2021sfg}.
Only the total is invariant. No appeal to the one-form symmetry is needed. We will see this
at work in section~\ref{sec:results}: for the solution next to $u_\text{basic}$ the
contribution \eqref{eq:full-contribution} carries exactly the factor $\Gamma_Z$, whichever
lattice one uses.

\section{New holographic theories}
\label{sec:results}
\label{sec:largeN}

We now apply the results of section~\ref{sec:basic} to two families of holographic theories
outside the class of $\su{N}$ quivers of equal rank. For each of them we first recall the
gravity dual and the entropy that the index must reproduce. We then specialize the three
results: how far the basic solution $u_\text{basic}$ is from a true one $\hat u$, where the true one sits, and what it
contributes at large $N$. Finally we collect the numerical evidence for the two assumptions
of section~\ref{sec:basic}.

\subsection{\texorpdfstring{$\mathcal{N}=4$}{N=4} SYM with orthosymplectic gauge algebra}
\label{sec:SYM}

\subsubsection{The gravity dual and the entropy}
\label{sub:SYMentropy}

The dual of $\mathcal{N}=4$ SYM with $\alg$ in the $BC\!D$ series is Type IIB on
AdS$_5\times\mathbb{RP}^5$, with $\mathbb{RP}^5$ the quotient of $S^5$ by the antipodal map
\cite{Witten:1998xy}. The $B$, $C$ and $D$ series differ only by the discrete torsion of the
two two-forms, each valued in $H^3(\mathbb{RP}^5,\widetilde{\mathbb{Z}})=\mathbb{Z}_2$ and
carried by flat fields \cite{Witten:1998xy,Bergman:2022otk}.

A black hole exists in this background for a simple reason. $\mathbb{RP}^5$ is
Sasaki--Einstein only locally (it is not spin; the orientifold acts on spinors also through
the center of $\mathrm{SL}(2,\mathbb{Z})$, and no supersymmetry is lost
\cite{Witten:1998xy}), but one can take a quotient of what is known for $S^5$. The
$\mathbb{Z}_2$ acts freely: there are no new light states, and the supergravity fields are
the invariant ones among those on $S^5$ \cite{Witten:1998xy}. The metric and the five-form are even, and the antipodal map is central in $\SO(6)$. Hence the reduction of Type IIB on
$S^5$ that keeps the metric and the five-form \cite{Cvetic:2000nc} descends to
$\mathbb{RP}^5$;\footnote{The gauge algebra is selected by the discrete torsion of the NSNS and RR
two-forms, classified by $H^3(\mathbb{RP}^5,\widetilde{\mathbb{Z}})=\mathbb{Z}_2$ for each
of them \cite{Witten:1998xy}. The torsion is flat and the two-forms are not part of the
reduction, so that the black hole is the same for the three series. The orientifold is the
first of the S-folds $S^5/\mathbb{Z}_k$, with $k=2,3,4,6$, whose variants are likewise
labeled by a discrete torsion \cite{Garcia-Etxebarria:2015wns,Aharony:2016kai}. For $k>2$
the dual theories have $\mathcal{N}=3$ supersymmetry and no Lagrangian, hence no Bethe
Ansatz formula, and they are beyond our scope.} it contains the
$\U(1)^3$ theory \cite{Cvetic:1999xp}, hence the black holes with three charges
\cite{Gutowski:2004ez,Kunduri:2006ek,Kim:2006he}. The only change is in
Newton's constant: with $N$ units of flux on the covering $S^5$ the volume is halved, and
$N^2$ is replaced by $N^2/2$, which is $\dim\alg$ at leading order. This has a counterpart in
field theory at weak coupling: at leading order in $N$ the correlators of the orientifold
theory are those of the parent $\mathfrak{su}(N)$ theory, up to this normalization, because
crosscaps cost a power of $1/N$ \cite{Kakushadze:1998tr} (see \cite{Bershadsky:1998mb} for
orbifolds).

On the field theory side, $a=c=\tfrac14\dim\alg$ at any rank, with
\begin{equation}\label{eq:dimBCD}
\dim\alg= \begin{cases}
    N(2N+1) & B_N,\,C_N\\ N(2N-1) & D_N
\end{cases}\ .
\end{equation}
The term of \eqref{eq:ABCDcardy} in $c-a$ then vanishes identically, and the Cardy-like
limit gives \eqref{eq:logIuniv} already at finite $N$:
\begin{equation}\label{eq:SYMcardy}
    \log\mathcal{I}=-\frac{\pi i\dim\alg}{27}\,\frac{(2\omega-\eta)^3}{\omega^2}
    +\log\Gamma_Z+\mathcal{O}(\varepsilon)\ ,
\end{equation}
with $\Gamma_Z=2$ for $\alg=B_N,C_N$ and $\Gamma_Z=4$ for $\alg= D_N$, in the region of the
$\Delta_I$ where the dominant saddle is the origin
\cite{Honda:2019cio,ArabiArdehali:2019tdm,Amariti:2020jyx}.\footnote{For $C_N$, other saddles
dominate in other regions of the $\Delta_I$; see appendix~\ref{app:cardysaddlesSYM}.} With
flavor chemical potentials, the leading term is \eqref{eq:logIthree}. The Legendre transform
gives \eqref{eq:SBHuniv} and \eqref{eq:SBHthree} with $4a=\dim\alg$, the entropy of the black
holes in the orientifold AdS$_5\times\mathbb{RP}^5$. This is the Cardy route of
figure~\ref{fig:limits}. We now take the Bethe route.

\subsubsection{The basic solution and the true one}
\label{sub:SYMbasic}

We use the orthogonal basis $v_i=e_i$ of $L=\zz^N$, as in \cite{Eghrari:2026hhq}: this is
the cocharacter lattice of $\mathrm{SO}(2N+1)$, $\mathrm{USp}(2N)$ and $\mathrm{SO}(2N)$
respectively. In this basis the basic solution is $u^i_\text{basic}=\omega\,t_i$, with the
$t_i$ of table~\ref{tab:basicsol}.

By \eqref{eq:logQseed}, what decides whether $u_\text{basic}$ solves the BAEs are the sums $S_i$
\eqref{eq:Ssum} over the weights of the adjoint. The roots $\pm e_i\pm e_j$ contribute
\begin{equation}
    4i\,\sin(2\pi t_i)\sum_{j\neq i}\cos(2\pi t_j)\ ,\qquad\text{with}\qquad
    \sum_{j=1}^N\cos(2\pi t_j)=
    \begin{cases}-\tfrac12 & B_N\\ \ \ 0 & C_N,\ D_N\end{cases}\ .
\end{equation}
The short roots $\pm e_i$ of $B_N$ add $2i\sin(2\pi t_i)$, and the long roots $\pm2e_i$ of
$C_N$ add $4i\sin(4\pi t_i)$. Altogether
\begin{equation}\label{eq:SBCD}
    S_i(1)=
    \begin{cases}
        -2i\,\sin(4\pi t_i) & B_N,\ D_N\\
        +2i\,\sin(4\pi t_i) & C_N
    \end{cases}\ .
\end{equation}
This does not vanish, and its size does not depend on $N$. Along any other $v$, in
particular along the basis vectors of a different lattice $L$, the sum is the corresponding
linear combination of the $S_i(1)$.

The basic solution is therefore not a solution, and \eqref{eq:logQseed} says by how much.
With $S_i(-1)=-S_i(1)$,
\begin{equation}\label{eq:logQBCD}
    \log Q_i(u_\text{basic})=S_i(1)\sum_{a=1}^3\left(\frac{\tilde q}{\tilde y_a}-\tilde y_a\right)
    +\ldots\ ,
\end{equation}
where the dots are the terms with $\ell\geq2$ and corrections smaller by a factor
$\tilde q$. The rate \eqref{eq:kappadef} is
\begin{equation}\label{eq:kappaBCD}
    k=2\pi s\,\min_{a=1,2,3}\,\min\big(\{a_a\},\,1-\{a_a\}\big)\ \leq\ \frac{2\pi s}{3}\ ,
    \qquad s=\operatorname{Im}\varpi\ .
\end{equation}
It is the same for the three series, and it does not depend on the rank.\footnote{For
$\mathcal{N}=4$ SYM the two sheets are related by a flavor rotation
(section~\ref{sub:sheets}), and the black hole region of appendix~\ref{app:basic} can be
enlarged to any generic $\Delta_a$, with $\eta$ replaced by the sign in the footnote to
\eqref{eq:BHchamber}.}

The true solution is $\hat u=u_\text{basic}+\delta$, with $\delta$ given by
\eqref{eq:deltaseed}. In the orthogonal basis $K_{ij}=h^\vee\delta_{ij}$ for $B_N$ and
$D_N$, and $K_{ij}=2h^\vee\delta_{ij}$ for $C_N$, so that
\begin{equation}\label{eq:deltaBCD}
    \delta^i=\frac{\eta\,\omega}{\pi}\,\sin(4\pi t_i)\,
    \sum_{a=1}^3\left(\frac{\tilde q}{\tilde y_a}-\tilde y_a\right)\cdot
    \begin{cases}
        \ 1/{h^\vee} & B_N,\ D_N \\[5pt]
        \,-1/{2h^\vee} & C_N
    \end{cases}\ ,
\end{equation}
up to terms smaller by a factor $e^{-k_0/\varepsilon}$. At fixed rank the distance vanishes
exponentially as $\varepsilon\to0$. At fixed $\varepsilon$ it decreases like $1/N$ as the
rank grows, and since $h^\vee\simeq2N$ for $B_N$, $D_N$ and $h^\vee\simeq N$ for $C_N$, the
coefficient is the same for the three series:
\begin{equation}\label{eq:deltalargeN}
    |\delta^i|\simeq\frac{\varepsilon}{2\pi N}\,\big|\sin(4\pi t_i)\big|\,
    \bigg|\sum_{a=1}^3\left(\frac{\tilde q}{\tilde y_a}-\tilde y_a\right)\bigg|\ .
\end{equation}
The bound \eqref{eq:deltabound} thus holds at this order, with a constant that does not
depend on $N$.

\subsubsection{The contribution at large \texorpdfstring{$N$}{N}}
\label{sub:largeNSYM}

For $\mathcal{N}=4$ SYM the trial R-charges of the three adjoint chirals add up to two, and
the traces \eqref{eq:trialtraces} are
\begin{equation}
    \operatorname{Tr}\hat R=0\ ,\qquad
    \operatorname{Tr}\hat R^{\,3}
    =\dim\alg\,\Big[\sum_{a=1}^3\big(\hat\Delta_a-1\big)^3+1\Big]
    =3\dim\alg\,\hat\Delta_1\hat\Delta_2\hat\Delta_3\ .
\end{equation}
The two trial central charges therefore coincide at any rank,
\begin{equation}
    a(\hat\Delta)=c(\hat\Delta)=\frac{27}{32}\,\dim\alg\,\hat\Delta_1\hat\Delta_2\hat\Delta_3\ ,
\end{equation}
and the general result \eqref{eq:logIuhat} reads
\begin{equation}\label{eq:SYMlargeN}
    \log\mathcal{I}_{\hat u}=-\pi i\,\dim\alg\,\frac{\Delta_1\Delta_2\Delta_3}{\omega^2}
    +\mathcal{O}(N\log N)\ ,\qquad\Delta_1+\Delta_2+\Delta_3=2\omega-\eta\ .
\end{equation}
This is \eqref{eq:logIthree}, for every classical gauge algebra. For $A_{N-1}$ it is the
result of \cite{Benini:2018ywd}, and there is no displacement. For $B_N$, $C_N$ and $D_N$
the dimension is $2N^2$ at leading order, half that of the parent theory with gauge algebra
$\su{2N}$, as Newton's constant on $\mathbb{RP}^5$ requires
(section~\ref{sub:SYMentropy}); the displacement contributes at most
$N\log N\,e^{-k/\varepsilon}$, with the rate \eqref{eq:kappaBCD}. At equal $\Delta_a$ the
Laurent part of \eqref{eq:SYMlargeN} in $\omega$ is the term of order $N^2$ of the Cardy-like
limit \eqref{eq:SYMcardy}: the two routes of figure~\ref{fig:limits} meet.

The finite-$N$ formula \eqref{eq:sharp} says more. Since $a=c$, it becomes
\begin{equation}\label{eq:SYMsharp}
    \log\mathcal{I}_{\hat u}=-\pi i\,\dim\alg\,\frac{\Delta_1\Delta_2\Delta_3}{\omega^2}
    +\log\Gamma_Z+\ldots
\end{equation}
up to integer multiples of $2\pi i$, with the exact dimension \eqref{eq:dimBCD}, no term of
order $N\log N$ or $N$, and a remainder, the ellipsis, that is nonperturbative in $\varepsilon$. This is the form in which the result is known from the Cardy-like limit
\cite{GonzalezLezcano:2020yeb,Amariti:2020jyx}.

For $A_{N-1}$ the remainder is known in closed form, because the contribution of the basic
solution has been computed exactly \cite{Mamroud:2022msu}. In our notation, and up to terms
that are exponentially small in $N$,
\begin{equation}\label{eq:mamroud}
    \mathcal{I}_{\hat u}=\frac{\eta\,e^{\eta\pi i/12}}{\omega\,\mathcal{I}_{\mathfrak{u}(1)}}\;N\,
    \exp\bigg(\!-\pi i\,N^2\,\frac{\Delta_1\Delta_2\Delta_3}{\omega^2}\bigg)\,
    \prod_{\ell\geq1}\bigg[\frac{1-\tilde q^{\,\ell}}
    {\big(1-\tilde y_1^{\,\ell}\big)\big(1-\tilde y_2^{\,\ell}\big)\big(1-\tilde y_3^{\,\ell}\big)}\bigg]^2\ ,
\end{equation}
where
\begin{equation}
    \mathcal{I}_{\mathfrak{u}(1)}\coloneqq(q;q)_\infty^2\,\prod_{a=1}^3\tilde\Gamma(\Delta_a;\omega)
\end{equation}
is the index of the free theory with gauge group $\mathfrak{u}(1)$.\footnote{The product is written for
$\eta=-1$; for $\eta=+1$ each $\tilde y_a$ is replaced by $\tilde q/\tilde y_a$. The two
sheets are the ``second'' and the ``first case'' of \cite{Mamroud:2022msu}, where our
$\Delta_a$ are called $[\Delta_a]'_\tau$ and $[\Delta_a]_\tau$ respectively.} Up to nonperturbative terms, the first factor turns $N^2$ into $N^2-1$ in the exponent. Hence
\eqref{eq:mamroud} is \eqref{eq:SYMsharp} with the remainder in closed form, and the
remainder does not depend on $N$. For $B_N$, $C_N$ and $D_N$ it does not depend on $N$
either, and it is the same for the three series (section~\ref{sub:SYMnumerics}). To leading
order it is the remainder of \eqref{eq:mamroud}: the two differ by terms of the order of
its square.

The factor $\Gamma_Z$ arises as explained in section~\ref{sub:GammaZ}. In a basis of the
coroot lattice the contribution of a single solution carries no constant factor. The orbit
of $\hat u$ supplies it: the shifts by the center along the period $1$ give $\Gamma_Z$
distinct solutions, while those along $\omega$ map $u_\text{basic}$, and hence the true
solution next to it, to itself up to the Weyl group. In the basis of $L=\zz^N$ used above
the same number is shared differently between $H$ and the orbit.

\subsubsection{Numerical evidence}
\label{sub:SYMnumerics}

We have tested the results above numerically, for the three series at every $N$ up to
$20$ and at selected values of $N$ up to $200$, on both black hole sheets ($\eta=\pm1$), and for
$\varepsilon$ between $1.82$ and $0.03$. The chemical potentials
$\Delta_a=r_a\Big(\omega-\frac\eta2\Big)+\xi_a$ are generic,
\begin{equation}\label{eq:SYMsample}
    r=(0.62,\,0.65,\,0.73)\ ,\quad
    \xi=(0.021+0.013\,i,\ -0.017+0.019\,i,\ -\xi_1-\xi_2)\ ,
\end{equation}
and the phase of $\omega$ is $60^\circ$ on the sheet $\eta=+1$ and $120^\circ$ on
$\eta=-1$. (For purely imaginary $\omega$ the leading term of \eqref{eq:SYMsharp} is a pure
phase, and the growth of the index does not show in its absolute value.) We take the results
of section~\ref{sec:basic} in their order: the true solution, its contribution, and whether
this contribution is the index.

\begin{figure}[ht]
\centering
\includegraphics[width=\linewidth]{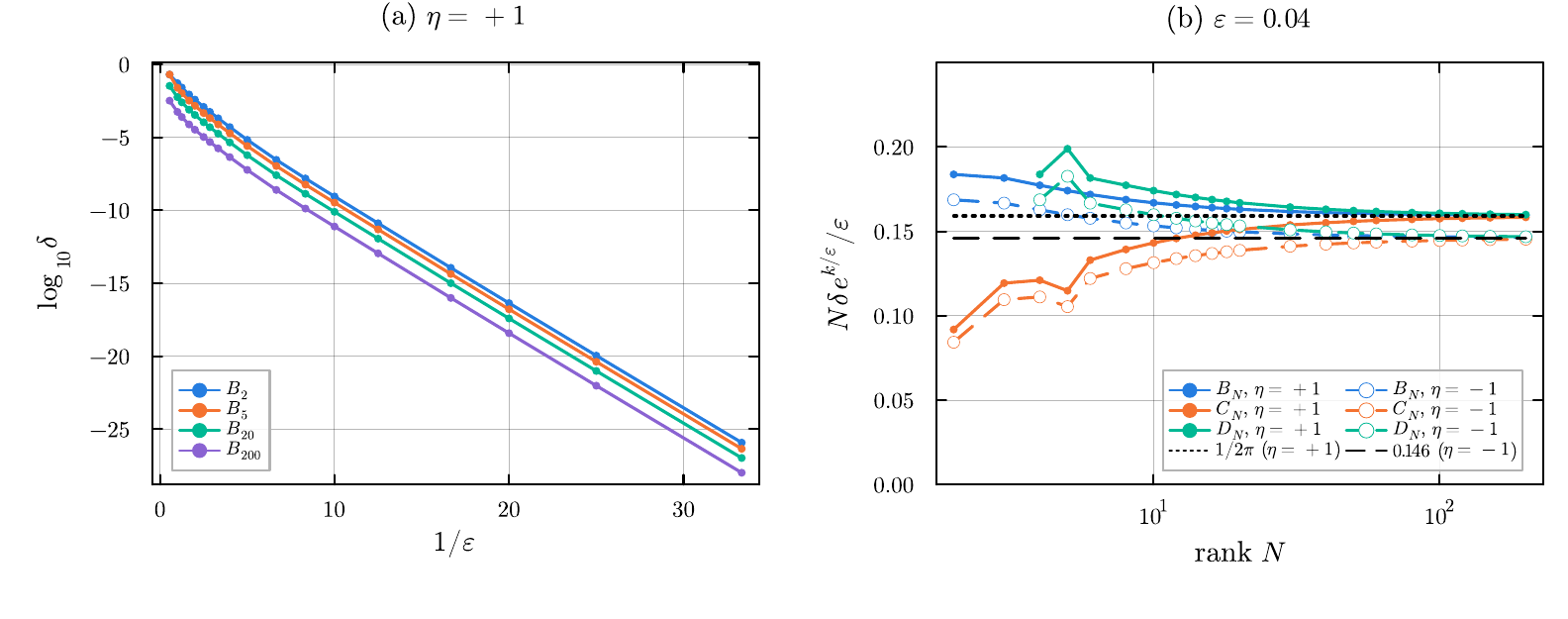}
\caption{The displacement $\delta$ of the true solution from $u_\text{basic}$. (a)
$\log_{10}\delta$ as a function of $1/\varepsilon$ for $B_N$ with $N=2,5,20,200$, at
$\eta=+1$: parallel straight lines, whose common slope is the rate $k$ of
\eqref{eq:kappaBCD}. For $C_N$ and $D_N$ the picture is the same. (b) The prefactor
$N\delta\,e^{k/\varepsilon}/\varepsilon$ at $\varepsilon=0.04$, as a function of the rank, on
both sheets (filled $\eta=+1$, open $\eta=-1$). At large rank it is the same for the three
series, and it is the value predicted by \eqref{eq:deltaBCD}.}
\label{fig:SYMdelta}
\end{figure}

\begin{figure}[ht]
\centering
\includegraphics[width=\linewidth]{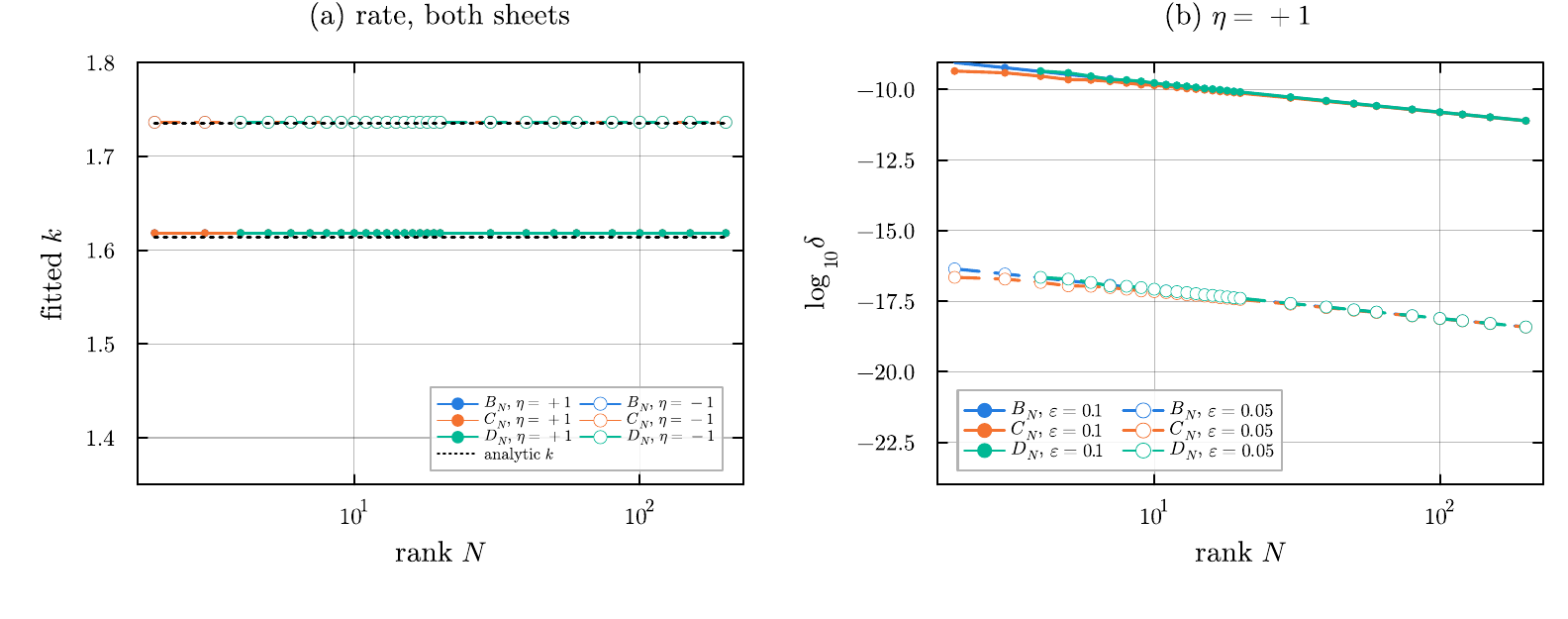}
\caption{(a) The rate $k$, fitted from the decay of $\delta$ at small $\varepsilon$, as a function of
the rank, on both sheets (filled $\eta=+1$, open $\eta=-1$). The dotted lines are the rate
\eqref{eq:kappaBCD} for the chemical potentials \eqref{eq:SYMsample}. The fitted rate does
not depend on the rank or on the series, and agrees with \eqref{eq:kappaBCD} within the
accuracy of the fit. (b) $\log_{10}\delta$ as a function of the rank at $\varepsilon=0.1$
(filled) and $0.05$ (open), $\eta=+1$: the displacement decreases like $1/N$.}
\label{fig:SYMkappa}
\end{figure}

Newton's method, started at $u_\text{basic}$, converges at every rank and at every
$\varepsilon$, and what it finds is the true solution $\hat u$ of
section~\ref{sub:SYMbasic}. Let $\delta$ be the largest component of its displacement from
$u_\text{basic}$, in the orthogonal basis. Figures~\ref{fig:SYMdelta}
and~\ref{fig:SYMkappa} show that \eqref{eq:deltaBCD} describes it completely, in its
dependence on both $\varepsilon$ and $N$. At fixed rank, $\log\delta$ is a straight line in
$1/\varepsilon$ (figure~\ref{fig:SYMdelta}a): the displacement is nonperturbative in
$\varepsilon$, of the form $e^{-k/\varepsilon}$. The lines of different ranks are parallel,
and their common slope is the rate \eqref{eq:kappaBCD}, for the three series and on both
sheets (figure~\ref{fig:SYMkappa}a): the rate depends neither on the rank nor on the series,
only on the chemical potentials. At fixed $\varepsilon$, the displacement decreases like
$1/N$ (figure~\ref{fig:SYMkappa}b). Once the exponential and this factor are taken out, what
is left is the same for the three series at large rank, and it is the prefactor of
\eqref{eq:deltaBCD} (figure~\ref{fig:SYMdelta}b).

\begin{figure}[ht]
\centering
\includegraphics[width=\linewidth]{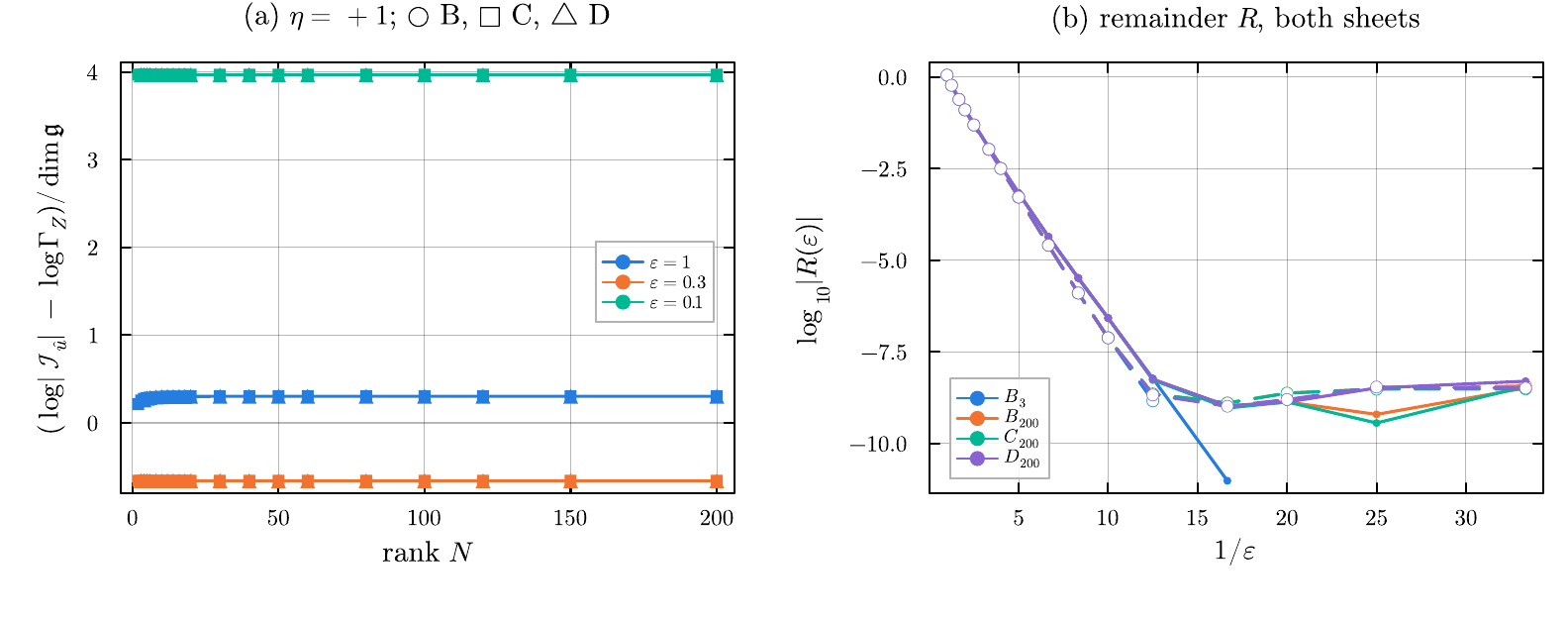}
\caption{(a) $(\log|\mathcal{I}_{\hat u}|-\log\Gamma_Z)/\dim\alg$ as a function of the rank
for $B_N$ ($\circ$), $C_N$ ($\square$) and $D_N$ ($\triangle$) at
$\varepsilon=1,\,0.3,\,0.1$, $\eta=+1$: at each $\varepsilon$ it is a constant,
$f(\varepsilon)$, which does not depend on the rank and is the same for the three series.
(b) The absolute value of the remainder $R(\varepsilon)$ of \eqref{eq:SYMsharp},
$R=\log\mathcal{I}_{\hat u}+\pi i\dim\mathfrak g\,\Delta_1\Delta_2\Delta_3/\omega^2-\log\Gamma_Z$,
for $B_3$, $B_{200}$, $C_{200}$, $D_{200}$, on both sheets (filled $\eta=+1$, open $\eta=-1$).
It does not depend on the rank or on the series, and it decays as $e^{-k/\varepsilon}$ until
it reaches the accuracy of the computation.}
\label{fig:SYMcontribution}
\end{figure}

\begin{figure}[ht]
\centering
\includegraphics[width=0.8\linewidth]{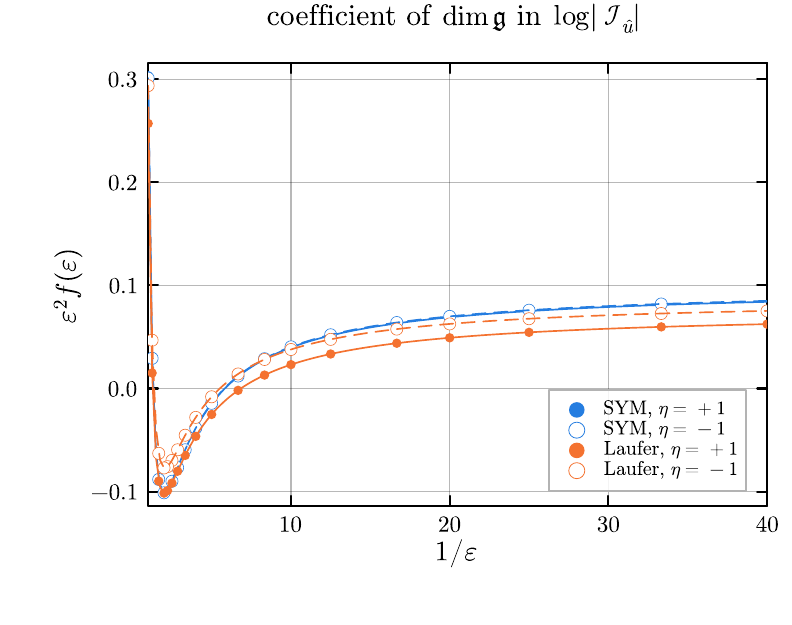}
\caption{$\varepsilon^2f(\varepsilon)$, with $f$ the coefficient of $\dim\alg$ in
$\log|\mathcal{I}_{\hat u}|$, from fits to a quadratic polynomial in $N$, for SYM and for
Laufer's theory, on both sheets (filled $\eta=+1$, open $\eta=-1$). The lines are the real
part of the first term of \eqref{eq:sharp} per unit of $\dim\alg$, i.e., of
\eqref{eq:SYMsharp} and \eqref{eq:laufersharp}, and the points lie on them. The curves
tend to a constant, the coefficient of $1/\varepsilon^2$, only slowly: the terms of lower
order in $1/\varepsilon$ matter throughout, and make $f$ negative at intermediate values of
$\varepsilon$.}
\label{fig:fclosed}
\end{figure}

The contribution of $\hat u$, with the size of its orbit, takes at every $N$ the form
\begin{equation}\label{eq:SYMfit}
    \log\big|\mathcal{I}_{\hat u}\big|=f(\varepsilon)\,\dim\alg+\log\Gamma_Z\ ,
\end{equation}
with one function $f$ for the three series. Figure~\ref{fig:SYMcontribution}a shows this:
with $\log\Gamma_Z$ subtracted and divided by $\dim\alg$, the contributions of $B_N$, $C_N$
and $D_N$ lie, at each $\varepsilon$, on one horizontal line, at height $f(\varepsilon)$.
There is no term of order $N\log N$ or $N$: in a fit by a quadratic polynomial in $N$, the
linear and quadratic coefficients stand in the same ratio as in $\dim\alg$,
\eqref{eq:dimBCD}. (The factor $(q;q)_\infty^{2\rk\alg}$ of $\kappa_\alg$
\cite{Fazzi:2026fao} is essential for this.) Finally, $f\dim\alg$ is the real part of the
entropy function, the first term of \eqref{eq:SYMsharp}, at every $\varepsilon$
(figure~\ref{fig:fclosed}).

\begin{figure}[ht]
\centering
\includegraphics[width=\linewidth]{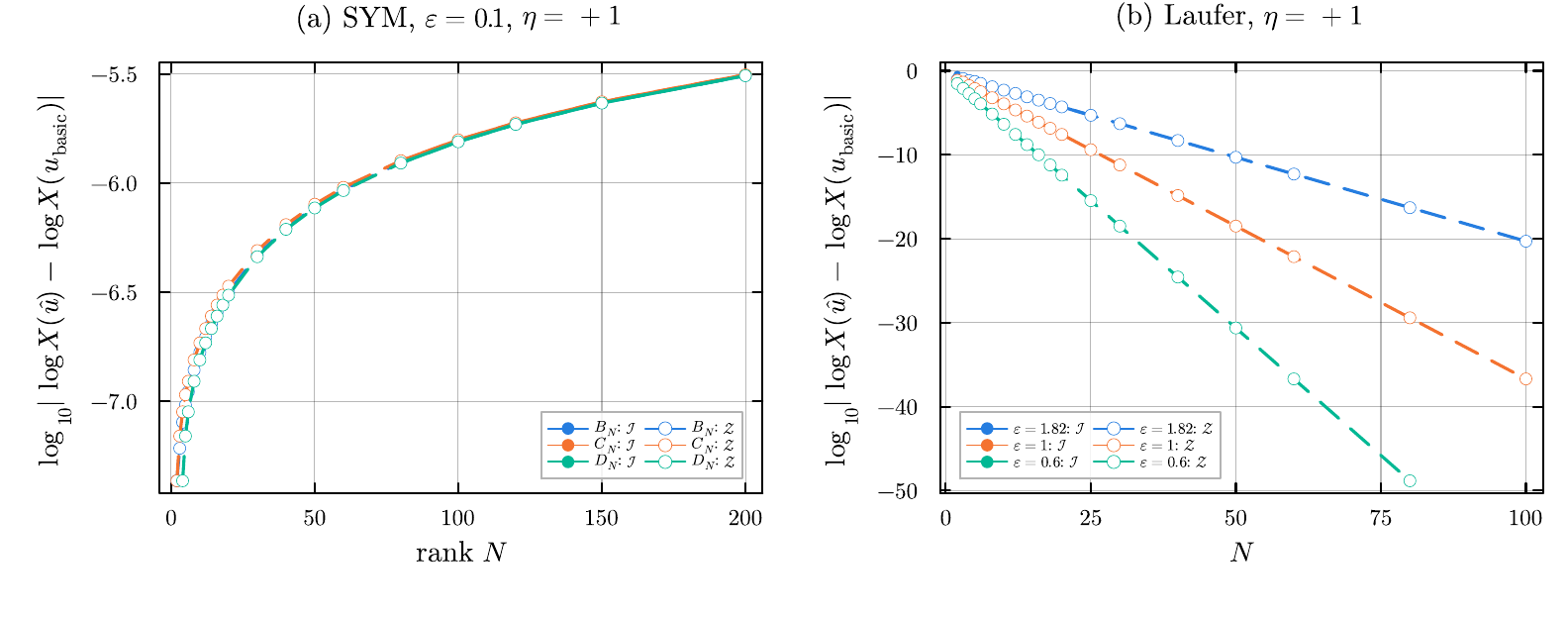}
\caption{The effect of the displacement: $|\log X(\hat u)-\log X(u_\text{basic})|$ for
$X=\mathcal{Z}$ (open) and for the full contribution $X=\mathcal{I}$ (filled), at $\eta=+1$.
(a) SYM at $\varepsilon=0.1$: it grows linearly with the rank, and it is the same for
$\mathcal{Z}$ and $\mathcal{I}$. (b) Laufer's theory at $\varepsilon=1.82,\,1,\,0.6$: it
decreases exponentially with $N$, like $\delta$.}
\label{fig:seedtrue}
\end{figure}

A finer test is the remainder of \eqref{eq:SYMsharp}, the complex number
$\log\mathcal{I}_{\hat u}$ minus the two terms on its right-hand side
(figure~\ref{fig:SYMcontribution}b). It does not depend on the rank, nor on the series. It
is nonperturbative in $\varepsilon$, and decays as $e^{-k/\varepsilon}$ until it reaches the
accuracy of the computation; to leading order it is the remainder of the closed form
\eqref{eq:mamroud} of $\su{N}$. None of this requires $\varepsilon$ to be small: at the
largest values of $\varepsilon$ that we have considered the remainder is of order one, but
it is still independent of $N$, and the coefficient of $N^2$ still agrees with
\eqref{eq:SYMsharp}. \phantomsection\label{todo:symdisp}The displacement, on the other hand, cannot be neglected at this
accuracy. Evaluated on $u_\text{basic}$ instead of $\hat u$, the same quantity acquires a
term linear in $N$, with a coefficient nonperturbative in $\varepsilon$
(figure~\ref{fig:seedtrue}a), within the bound of section~\ref{sub:largeNSYM}.

\begin{figure}[ht]
\centering
\includegraphics[width=.85\linewidth]{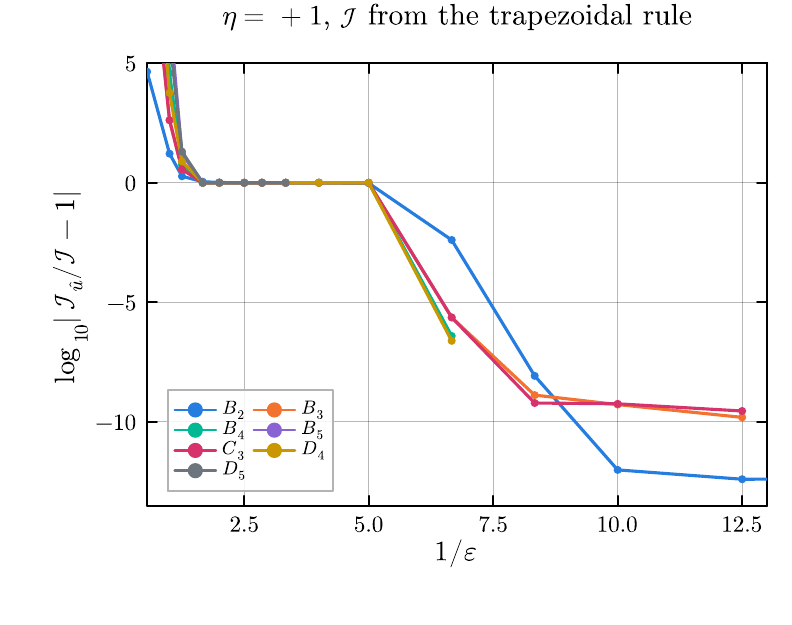}
\caption{$\log_{10}|\mathcal{I}_{\hat u}/\mathcal{I}-1|$ as a function of $1/\varepsilon$ at
$\eta=+1$, with $\mathcal{I}$ computed from \eqref{eq:int_formula} (see footnote~\ref{foot:trapez}), at ranks two to five. At
large $\varepsilon$ (left) the curves lie above zero: the contribution of the true solution
is larger than the index. On the plateau at zero it is negligible with respect to the index.
At small $\varepsilon$ (right) the curves drop: the contribution reproduces the index, to the
accuracy of the integral. The sheet $\eta=-1$ is indistinguishable.}
\label{fig:SYMdominance}
\end{figure}

Whether this contribution is the index is a separate question, which we can only address at
low rank, by computing the index from its integral representation \eqref{eq:int_formula},
whose cost grows exponentially with the rank of $\alg$. Figure~\ref{fig:SYMdominance} compares the two
at ranks two to five. The outcome is the same at every rank and on both sheets, and it
follows the sign of $f$ (figure~\ref{fig:fclosed}). At large $\varepsilon$, where $f$ is
positive, $\mathcal{I}_{\hat u}$ is exponentially larger than the index, which is of order
one, and other solutions must cancel it. At intermediate $\varepsilon$, where $f$ is
negative, it is exponentially smaller than the index, and the more so the higher the rank.
At small $\varepsilon$, where $f$ is positive again and the index starts to grow, the true
solution alone gives the index, to the accuracy of the integral \phantomsection\label{todo:rankfive}(at rank five
the integral is out of reach there). The solution over the
origin thus dominates where the index grows, and only there.

Except for $B_5$ and $C_5$, at these ranks all the solutions of the BAEs are known
\cite{Fazzi:2026fao,Eghrari:2026hhq}. The $D$ series has continuous families of solutions,
of growing dimension, and the statement above holds for $D_3$ and $D_4$ as well: at small
$\varepsilon$ the families do not contribute. For $B_N$ and $C_N$ we have not found any
continuous family up to rank four, and we have conjectured that there is none at any rank
\cite{Eghrari:2026hhq}.

Finally, the true solution is the one over the origin: followed to small $\varepsilon$, it
reaches the origin, with first-order data $u^{(1)}=\rho_\mathcal{W}/h^\vee$. \phantomsection\label{todo:class}To see that no other solution
does, we have followed every class of solutions of \cite{Eghrari:2026hhq} (an orbit of
isolated solutions under the Weyl group and the shifts \eqref{eq:centershifts}) to the Cardy-like
limit at ranks two to four, and for $A_5$ and $D_5$ (appendix~\ref{sub:higherranks}). For every algebra exactly one
class ends at the origin, with first-order data $\rho_\mathcal{W}/h^\vee$ up to the Weyl
group (and, for $D_5$, a shift of one component by $\omega$). All along the way it stays
next to $u_\text{basic}$, at the distance \eqref{eq:deltaBCD} (figure~\ref{fig:origindist}):
it is the true solution of section~\ref{sub:SYMbasic}. At rank two it is row~11 of
table~\ref{tab:b2_cardy_solutions}, and for $A_{N-1}$, $D_2$ and $D_3\cong A_3$ it is
$u_\text{basic}$ itself, at every $\varepsilon$. \phantomsection\label{todo:symunique}Some classes could not be followed all the
way to the limit, so that uniqueness holds among those that could. We conjecture
that the solution over the origin is unique, up to $\mathcal{S}_\text{gauge}$, at every
rank.

\subsection{Laufer's theory}
\label{sub:largeNlaufer}

\subsubsection{The gravity dual and the entropy}
\label{sub:lauferentropy}

Laufer's theory is a quiver with gauge algebra $\su{N}\oplus\su{2N}$, two adjoint chirals
$\Phi$ and $\Psi$ of $\su{2N}$, and two bifundamentals $A$ and $B$
(appendix~\ref{sec:laufer}). It describes $N$ D3-branes at a Calabi--Yau singularity that is
not toric, and at large $N$ it is dual to AdS$_5\times\mathrm{SE}_5$, with $\mathrm{SE}_5$ the link of
the singularity \cite{Fazzi:2019gvt}. The metric on this $\mathrm{SE}_5$ is not known explicitly.
This is no obstacle to the universal black hole: the truncation to minimal gauged
supergravity \cite{Buchel:2006gb,Gauntlett:2007ma} (and, more generally, to an
$\mathcal{N}=4$ gauged supergravity \cite{Gauntlett:2010vu}) uses the Sasaki--Einstein
structure and not the explicit metric. The only input is Newton's constant, i.e., the volume of the
$\mathrm{SE}_5$, i.e., the central charge of the $\mathcal{N}=1$ CFT at large $N$.

The R-charges are $r_\Phi=\tfrac12$, $r_\Psi=\tfrac34$ and $r_A=r_B=\tfrac12$, since the
baryonic symmetry does not mix with the R-symmetry \cite{Amariti:2021ubd}, and the central
charges are
\begin{equation}\label{eq:acLaufer}
    a=\frac{2268N^2-831}{2048}\ ,\quad c=\frac{2268N^2-671}{2048}\ .
\end{equation}
Their difference is $c-a=\tfrac{5}{64}$ at any $N$, and at large $N$ both tend to
$\tfrac{567}{512}N^2$ \cite{Fazzi:2019gvt}. The Cardy-like limit is \eqref{eq:ABCDcardy}
with these values and $\Gamma_Z=N$ \cite[Eq.~(4.54)]{Amariti:2021ubd}. At large $N$ its
leading term is \eqref{eq:logIuniv}, and the Legendre transform gives
\begin{equation}\label{eq:SBHLaufer}
    \mathcal{S}_\text{Laufer}=\pi\sqrt{3R^2-\tfrac{567}{64}N^2\,(J_1+J_2)}\ ,
\end{equation}
with the charges related by \eqref{eq:univconstraint} at $a=\tfrac{567}{512}N^2$.

What is not available in gravity is a black hole charged under the baryonic symmetry
$\U(1)_B$, which acts on $A$ and $B$ with charges $\pm1$. It would require a truncation that
keeps the Betti vector multiplet. One exists for $T^{1,1}$ \cite{Cassani:2010na}, where it
has been used for black holes \cite{Benini:2020gjh} and also for flows to AdS$_3$
\cite{Amariti:2016mnz}, but not for a general $\mathrm{SE}_5$. The recent derivations of the on-shell
action by equivariant localization
\cite{Colombo:2025ihp,Colombo:2025yqy,BenettiGenolini:2025icr,BenettiGenolini:2026cdw} do not need the explicit
solution, but they are five-dimensional, and apply once the five-dimensional theory is
known. The dependence of our result on the baryonic chemical potential $\xi_B$ is therefore
a prediction.\footnote{Baryonic charge can also be carried outside the horizon, by D3-branes wrapped on a
three-cycle around the black hole \cite{Amariti:2026grey}; whether such dressed
configurations compete with the black hole that we predict is an open question.}

\subsubsection{The basic solution and the true one}
\label{subsub:lauferbasic}

The Bethe route is where Laufer's theory departs from SYM. Its two sheets are related by no
flavor rotation (section~\ref{sub:sheets}), so that the BAEs relevant to the black hole are
those at $\eta=\pm1$, which are not the BAEs at $\eta=0$ at any value of the flavor chemical
potential. We write them in appendix~\ref{sec:laufer}, where we also describe what we know
of their solutions at small $N$.

Let $a^i$ and $b^l$ be the eigenvalues of the $\su{N}$ and $\su{2N}$ holonomies in the
fundamental representation. The basic solution \eqref{eq:basicsol} is
\begin{subequations}\label{eq:lauferbasic}
\begin{align}
    &a^i=\frac{2i-1-N}{2N}\,\omega\ ,\quad i=1,\ldots,N\ ,\\
    &b^l=\frac{2l-1-2N}{4N}\,\omega\ ,\quad l=1,\ldots,2N\ ,
\end{align}
\end{subequations}
on each node $\omega$ times the Weyl vector divided by the dual Coxeter number.

Whether it solves the BAEs is decided by the sums \eqref{eq:Ssum}. Those of the adjoints
$\Phi$ and $\Psi$ vanish. Those of the bifundamentals are \eqref{eq:Sbifund}, with $a$ the
$\su{N}$ node and $b$ the $\su{2N}$ node. Its first term would need $m$ divisible by $2N$ but
not by $N$, which is impossible: the component of $v$ along $\su{N}$ never contributes. Hence
the BAEs along the Cartan subalgebra of $\su{N}$ hold exactly at $u_\text{basic}$. Along
that of $\su{2N}$ the bifundamentals contribute through the second term, and only for
$m=N,3N,5N,\ldots$. The rate \eqref{eq:kappadef} is therefore proportional to $N$,
\begin{equation}\label{eq:kappaLaufer}
    k=N\cdot2\pi s\,\min\big(\{a_A\},\,1-\{a_A\},\,\{a_B\},\,1-\{a_B\}\big)\ ,
\end{equation}
and equals $N\pi s/2$ at $\xi_B=0$.

The true solution $\hat u=u_\text{basic}+\delta$ then has no displacement along the Cartan
subalgebra of $\su{N}$, exactly (appendix~\ref{subsub:lauferbasicapp}). Along that of
$\su{2N}$ the eigenvalues move alternately by $\pm\delta$, with
\begin{equation}\label{eq:lauferdelta}
    |\delta|\simeq\frac{\varepsilon}{4\pi N}\,e^{-k/\varepsilon}
\end{equation}
for generic $\xi_B$, and twice as much at $\xi_B=0$, where $A$ and $B$ contribute equally.
The displacement vanishes both as $\varepsilon\to0$ and as $N\to\infty$. The basic solution
of Laufer's theory is not exact, but at large $N$ it is as good as exact.

\subsubsection{The contribution at large \texorpdfstring{$N$}{N}}
\label{sub:lauferlargeN}

The flavor chemical potential enters the trial R-charges of the bifundamentals through
\begin{equation}
    \hat B\coloneqq\frac{\xi_B}{\omega-\eta/2}\ ,\qquad
    \hat\Delta_A=\frac12+\hat B\ ,\qquad\hat\Delta_B=\frac12-\hat B\ .
\end{equation}
At leading order in $N$ the traces \eqref{eq:trialtraces} are
\begin{equation}
    \operatorname{Tr}\hat R^{\,3}=N^2\left(\frac{63}{16}-6\hat B^2\right)\ ,\qquad
    \operatorname{Tr}\hat R=\mathcal{O}(1)\ ,
\end{equation}
and the general result \eqref{eq:logIuhat} reads
\begin{equation}\label{eq:lauferBetheLargeN}
    \log\mathcal{I}_{\hat u}=-\frac{4\pi i\,a(\hat\Delta)}{27}\,
    \frac{(2\omega-\eta)^3}{\omega^2}+\mathcal{O}(N\log N)\ ,\qquad
    a(\hat\Delta)=\frac{27}{512}\big(21-32\hat B^2\big)N^2\ .
\end{equation}
This is \eqref{eq:logIuniv}, with the large-$N$ trial central charge of Laufer's theory.
Since the rate \eqref{eq:kappaLaufer} is proportional to $N$, the contribution of the
displacement is here exponentially small in $N$. Expanded in $\omega$,
\eqref{eq:lauferBetheLargeN} reproduces the terms of order $N^2$ of \eqref{eq:ABCDcardy},
i.e., of \cite[Eq.~(4.54)]{Amariti:2021ubd}: the two routes of figure~\ref{fig:limits} meet.
At $\xi_B=0$ its Legendre transform is the entropy \eqref{eq:SBHLaufer}.

The finite-$N$ formula \eqref{eq:sharp} can be tested more stringently here than for SYM,
because $a\neq c$. The exact traces are
\begin{equation}
    \operatorname{Tr}\hat R=-\frac54\ ,\qquad
    \operatorname{Tr}\hat R^{\,3}=N^2\left(\frac{63}{16}-6\hat B^2\right)-\frac{119}{64}\ ,
\end{equation}
so that the trial central charges obey
\begin{equation}
    a(\hat\Delta)-c(\hat\Delta)=-\frac{5}{64}\ ,\qquad
    5a(\hat\Delta)-3c(\hat\Delta)=\frac{9}{16}\operatorname{Tr}\hat R^{\,3}
\end{equation}
for any $\xi_B$, and \eqref{eq:sharp} reads
\begin{equation}\label{eq:laufersharp}
    \log\mathcal{I}_{\hat u}=-\frac{2\pi i\,(2\omega-\eta)}{27\,\omega^2}
    \Big[(2\omega-\eta)^2\,\big(5a(\hat\Delta)-3c(\hat\Delta)\big)
    +\frac{45}{64}\,(1+2\omega^2)\Big]+\log N+\ldots
\end{equation}
At $\xi_B=0$ the central charges are \eqref{eq:acLaufer}, and the Laurent part of this
expression is the whole of \cite[Eq.~(4.54)]{Amariti:2021ubd}.

\subsubsection{Numerical evidence}
\label{sub:laufernumerics}

The tests are those of SYM, in the same order. We have solved the BAEs numerically at every
$N$ up to $20$ and at selected values up to $100$, on both black hole sheets, and for
$\varepsilon$ between $1.82$ and $0.025$, with the phases of $\omega$ used for SYM and the
baryonic chemical potential
\begin{equation}\label{eq:laufersample}
    \xi_B=0.137+0.071\,i\ .
\end{equation}

\begin{figure}[ht]
\centering
\includegraphics[width=\linewidth]{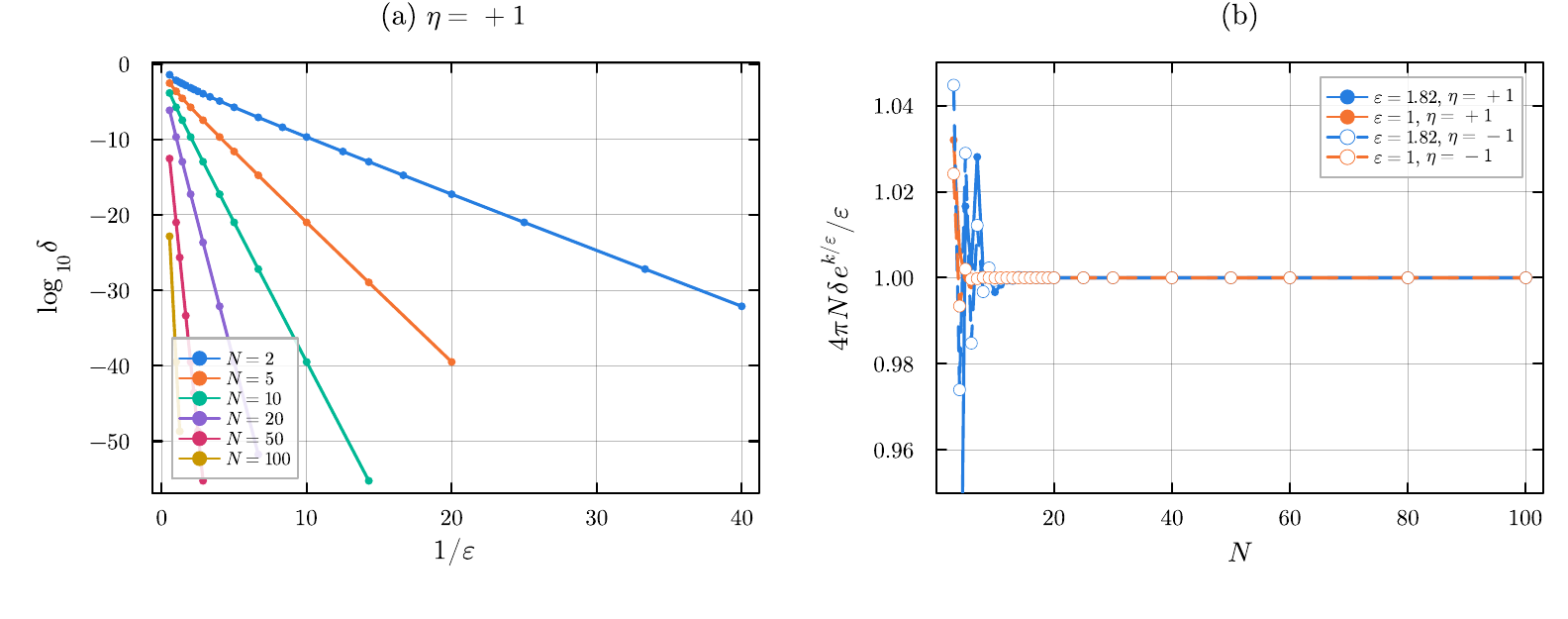}
\caption{The displacement $\delta$ of the true solution of Laufer's theory from
\eqref{eq:lauferbasic}, for the chemical potential \eqref{eq:laufersample}. (a)
$\log_{10}\delta$ as a function of $1/\varepsilon$ at $\eta=+1$, for $N$ between $2$ and
$100$: straight lines, whose slope grows linearly with $N$. Values below the precision of the
computation are not shown. (b) The prefactor $4\pi N\delta\,e^{k/\varepsilon}/\varepsilon$,
with $k$ from \eqref{eq:kappaLaufer}, at $\varepsilon=1.82$ and $1$ on both sheets (filled
$\eta=+1$, open $\eta=-1$): it tends to one as $N$ grows, as \eqref{eq:lauferdelta}
predicts.}
\label{fig:lauferdelta}
\end{figure}

\begin{figure}[ht]
\centering
\includegraphics[width=\linewidth]{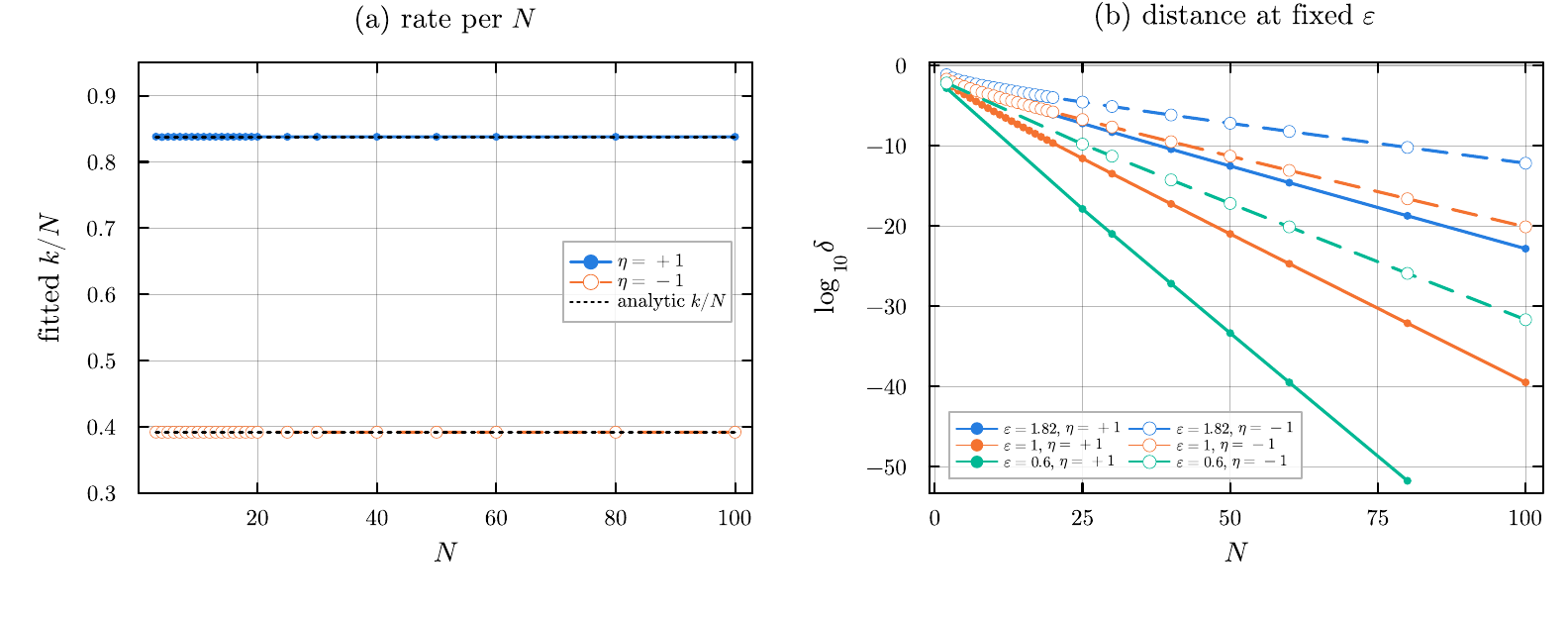}
\caption{(a) The rate per unit of $N$, $k/N$, fitted from the decay of $\delta$ in $1/\varepsilon$,
on both sheets (filled $\eta=+1$, open $\eta=-1$). The dotted lines are the rate
\eqref{eq:kappaLaufer}, set by $A$ at $\eta=+1$ and by $B$ at $\eta=-1$; beyond the smallest
values of $N$ the fit lies on them. (b) $\log_{10}\delta$ as a function of $N$ at
$\varepsilon=1.82,\,1,\,0.6$: straight lines, of slope $-k/(N\varepsilon\log10)$.}
\label{fig:lauferkappa}
\end{figure}

Newton's method started at \eqref{eq:lauferbasic} converges at every $N$, and the
displacement behaves as \eqref{eq:lauferdelta} predicts. At fixed $N$, $\log\delta$ is again
a straight line in $1/\varepsilon$, but its slope now grows linearly with $N$
(figure~\ref{fig:lauferdelta}a). This slope is the rate \eqref{eq:kappaLaufer}, proportional
to $N$, and set by $A$ on the sheet $\eta=+1$ and by $B$ on $\eta=-1$
(figure~\ref{fig:lauferkappa}a). At fixed $\varepsilon$ the displacement therefore decreases
exponentially with $N$ (figure~\ref{fig:lauferkappa}b), much faster than the $1/N$ of SYM.
Once the exponential is taken out, the prefactor is the one of \eqref{eq:lauferdelta}
(figure~\ref{fig:lauferdelta}b).

The contribution of the solution, with the size of its orbit, takes at every $N$ the form
\begin{equation}\label{eq:lauferfit}
    \log\big|\mathcal{I}_{\hat u}\big|=f_\text{L}(\varepsilon)\,N^2+\log N+f_0(\varepsilon)\ ,
\end{equation}
with no term linear in $N$, and with coefficient one in front of $\log N$, as a fit that
leaves it free confirms. This is the form of \eqref{eq:laufersharp}, which gives both
functions: $f_\text{L}$ is the real part of its coefficient of $N^2$
(figure~\ref{fig:fclosed}, \phantomsection\label{todo:fL}which shows $f_\text{L}/5$, per unit of
$\dim\alg=5N^2-2$), and $f_0$ that of its term of order one.

\begin{figure}[ht]
\centering
\includegraphics[width=.85\linewidth]{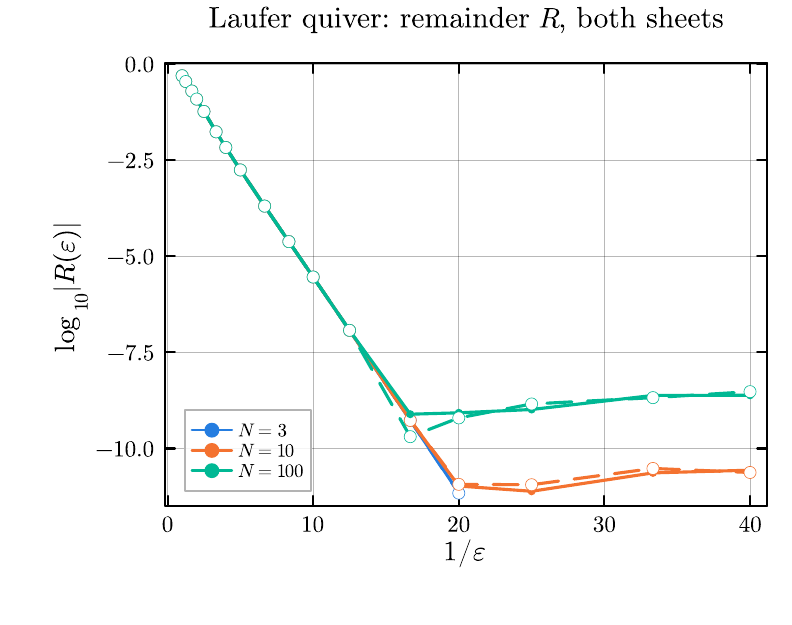}
\caption{The absolute value of the remainder $R(\varepsilon)$ of \eqref{eq:laufersharp} for Laufer's
theory, $R=\log\mathcal{I}_{\hat u}-(\text{right-hand side of \eqref{eq:laufersharp}})$, at
$N=3,10,100$, on both sheets (filled $\eta=+1$, open $\eta=-1$). It does not depend on
$N$, and it decays exponentially until it reaches the accuracy of the computation.}
\label{fig:laufercontribution}
\end{figure}

The finer test is again the remainder, the complex number $\log\mathcal{I}_{\hat u}$ minus
the terms written in \eqref{eq:laufersharp} (figure~\ref{fig:laufercontribution}). It does
not depend on $N$, it is nonperturbative in $\varepsilon$, and it takes complex conjugate
values on the two sheets. The term in $a-c$ is essential: without it the difference would be
of order one at every $\varepsilon$, so that the test concerns the whole of \eqref{eq:sharp},
and not only its leading term. As for SYM, nothing requires $\varepsilon$ to be small: at the
largest values of $\varepsilon$ the remainder is of order one, and it is still independent
of $N$. Unlike for SYM, the basic solution gives the same contribution as the true one, up
to terms that decrease exponentially with $N$, like the displacement itself
(figure~\ref{fig:seedtrue}b).

\begin{figure}[ht]
\centering
\includegraphics[width=.85\linewidth]{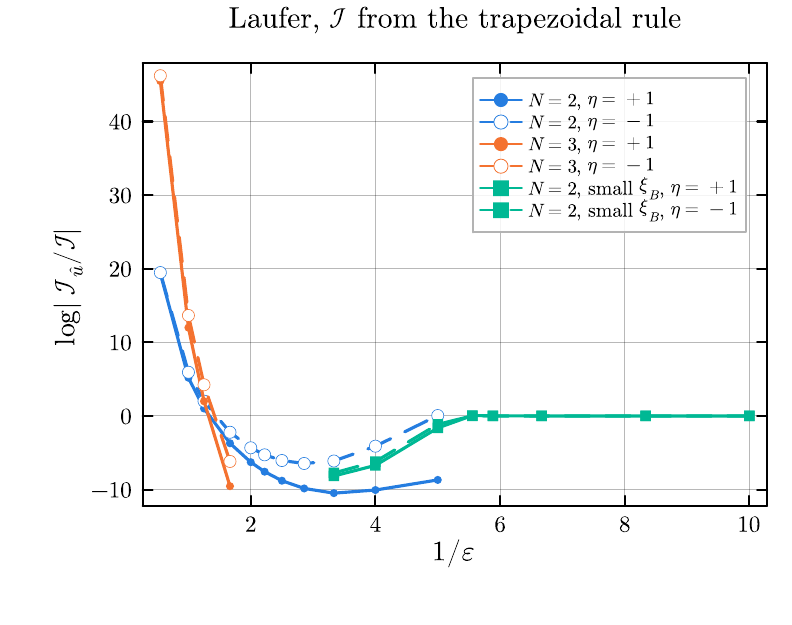}
\caption{$\log|\mathcal{I}_{\hat u}/\mathcal{I}|$ for Laufer's theory, with $\mathcal{I}$
computed from \eqref{eq:int_formula}, at $N=2,3$ on both sheets (filled $\eta=+1$, open
$\eta=-1$). The integral exists only for $\varepsilon$ above the value at which
$\operatorname{Im}\Delta_B$ vanishes. Squares: $N=2$ with $\xi_B=0.071+0.013\,i$, for which
it exists down to $\varepsilon\approx0.03$ (solid $\eta=+1$, dashed $\eta=-1$).}
\label{fig:lauferdominance}
\end{figure}

The comparison with the index is more limited than for SYM
(figure~\ref{fig:lauferdominance}). The integral representation \eqref{eq:int_formula}
requires $\operatorname{Im}\Delta_B>0$, which for \eqref{eq:laufersample} bounds $\varepsilon$
from below, and its cost grows faster with $N$: \phantomsection\label{todo:lauferreach}only $N=2$ and $N=3$ are within reach. In
this range the pattern is that of SYM. The index is of order one, and
$\log|\mathcal{I}_{\hat u}/\mathcal{I}|$ follows the real part of \eqref{eq:laufersharp}: it
is large and positive at large $\varepsilon$, where other solutions must cancel the true one,
and negative at intermediate $\varepsilon$. At $N=2$ the contribution of the true solution starts to grow right at the edge of the
range in which the integral exists: just outside it on the sheet $\eta=+1$, and just
inside it on $\eta=-1$, where at the edge the two are already close. \phantomsection\label{todo:lauferN2}To reach the regime in which the true solution grows,
we have repeated the comparison at $N=2$ with $\xi_B=0.071+0.013\,i$, whose smaller imaginary
part keeps the integral representation valid down to much smaller $\varepsilon$ (squares in
figure~\ref{fig:lauferdominance}). The picture is then that of SYM. Where the real part of
\eqref{eq:laufersharp} is negative, the index is of order one and $\mathcal{I}_{\hat u}$ is
exponentially smaller. Where it is positive, the index grows with $\mathcal{I}_{\hat u}$, and
the two agree better and better as $\varepsilon$ decreases, until the true solution alone gives
the index, to the accuracy of the integral. For $N\geq3$ the integral is out of reach at these
values of $\varepsilon$.

At small $N$ the BAEs on the black hole sheet have other isolated solutions, and continuous
families along which $H$ vanishes (appendix~\ref{sub:contlauf}). The families cannot be
neglected at large $\varepsilon$: at $N=2$ the isolated solutions alone exceed the index by
many orders of magnitude. For the $D$ series of SYM, however, the true solution alone gives the
index at small $\varepsilon$ in spite of the families (section~\ref{sub:SYMnumerics}), and
\phantomsection\label{todo:lauferfamilies}at $N=2$ we find the same here (figure~\ref{fig:lauferdominance}).

Finally, the true solution is the one over the origin. \phantomsection\label{todo:lauferdual}The saddle of the Cardy-like limit
that is dual to the black hole has the holonomies of both nodes at the origin, with free first-order data
\cite{Amariti:2021ubd}. By \eqref{eq:lauferdelta}, which we have checked down to the
smallest $\varepsilon$ for every $N$, the true solution lands on it, and selects
$u^{(1)}=\rho_\mathcal{W}/h^\vee$ on each node (appendix~\ref{sub:Cardymaplaufer}).

At $N=2$ we have also followed to small $\varepsilon$, along purely imaginary $\omega$ and at
fixed $\xi_B$, the isolated solutions of each sheet at which $\mathcal{Z}$ does not vanish.
On each sheet exactly one of them reaches the origin, with the first-order data above. One
more reaches the point at which the $\su{4}$ holonomy differs from the $\su{2}$ one by a
generator of the center of $\mathrm{SU}(4)$. This is a different saddle and not an image of
the origin, since such a shift acts on the bifundamentals. These two are the only solutions
whose contributions contain a term in $1/\omega^2$, given by the Cardy effective action at the
saddle they reach: on the sheet $\eta=-1$ the contribution of the solution over the origin
grows and the other one is suppressed, while on $\eta=+1$ it is the other way round. For
purely imaginary $\omega$ and complex $\xi_B$, then, the origin is the dominant saddle on the
sheet $\eta=-1$ but not on $\eta=+1$: which saddle dominates depends on the chemical
potentials, as anticipated in section~\ref{sec:basic}. The other solutions that we could
follow end at points of the real period, and their contributions grow only as an exponential
of $1/\varepsilon$. \phantomsection\label{todo:lauferother}The remaining solutions, fourteen on the sheet $\eta=+1$ and fifteen on
$\eta=-1$, could not be followed to $\varepsilon\to0$. Most of them stall at small
$\varepsilon$, along directions in which the BAEs vary only by nonperturbative terms, at
points of none of the kinds above; a few approach a zero of $\theta_0$; and two run into a
point at which two eigenvalues of the $\su{4}$ holonomy coincide, so that $\mathcal{Z}$
vanishes. The uniqueness of the solution over the origin thus holds among the solutions that
could be followed.

One more saddle deserves a comment. At the point at which the $\su{4}$ holonomy is shifted
by $\tfrac12$, the Cardy-like action is that of the origin with the opposite sign, so that on
the sheet $\eta=+1$ this saddle would dominate both of the above. No solution that
contributes reaches it, however. The solution over it obtained from the basic one by the
same shift has two coincident $\su{4}$ eigenvalues, so that $\mathcal{Z}$ vanishes there,
and the two solutions that we followed towards it are the two that run into coincident
eigenvalues. We have not followed the continuous families.

\section{Outlook}
\label{sec:conc}

We close with what is left open. Part of what we know about it is in
appendices~\ref{app:cardysaddlesSYM} and~\ref{sec:laufer}, which the results of this paper
do not use, and which we describe along the way.

The first point is the existence of the solution. That a solution of the BAEs lies next to
the basic one is proved for $\varepsilon$ below a threshold that does not depend on $N$, and at any $\varepsilon$ for large $N$ provided the inverse of the Jacobian at
$u_\text{basic}$ is bounded uniformly in $N$ (proposition~\ref{prop:existence}). We have
checked this bound numerically for SYM, up to $\varepsilon=1.82$, but we have not proved it.
The threshold is far from optimal: numerically the solution is there at every $N$ and at
every $\varepsilon$ that we have tried. A proof at any $\varepsilon$ and any $N$ would need an
argument of a different kind, since the terms that our bounds treat as small are then of
order one.

The second point is that this solution gives the index, which we assume. The numerics of
section~\ref{sec:results} show what the assumption amounts to. At low rank the index can be
computed from its integral representation, and the solution over the origin alone gives it,
to the accuracy of the integral, in the range of $\varepsilon$ in which the index grows. At
larger $\varepsilon$ the index is of order one, and no single solution gives it: the
contribution of ours is at first exponentially smaller, then exponentially larger, and
other solutions must cancel it. \phantomsection\label{todo:outlookdominance}This is what we find for SYM, and for Laufer's theory at $N=2$, once the baryonic
chemical potential is small enough for the integral representation to exist where the index
grows. In both theories, at the low ranks at which we have followed the solutions to small
$\varepsilon$, a single one ends at the origin. We conjecture that this is so at every
rank.

Dominance is a statement about all the other solutions. The Bethe--Cardy map organizes
them by the saddles over which they lie: every nondegenerate saddle is reached, on a wall or off it (sections \ref{sub:cardymap} and \ref{subsub:solwall}), while some solutions end at a degenerate saddle (section \ref{subsub:smallJacobian}). For $\su{N}$ SYM the correspondence is explicit. The solutions of Hong and Liu \cite{Hong:2018viz},
which have also been matched to saddles of the gravitational path integral
\cite{Aharony:2021zkr}, land on the saddles in which the holonomies are distributed over
equally spaced points of the real period. For the other classical series only one side is
available. No analogue of the solutions of Hong and Liu is known, and the BAEs have been
solved only at low rank \cite{Fazzi:2026fao,Eghrari:2026hhq}. Saddles, on the other hand,
have been found at every rank \cite{Cabo-Bizet:2019osg,Honda:2019cio,Amariti:2020jyx,Amariti:2021ubd,Amariti:2023rci}, and
we list them in appendix~\ref{app:cardysaddlesSYM} for reference: the holonomies sit at the
origin or at the midpoint of the real period, in varying numbers, and for $C_N$ also at a
quarter of it. Applying the Bethe--Cardy map to the known solutions at low rank, we find that
these lists are not exhaustive, even for ordinary saddles off the walls: a completely
standard family of saddles was overlooked for type $D$ SYM, and the $BC\!D$ series also have
ordinary saddles that depend on the $\Delta_I$ (appendix~\ref{sub:higherranks}). Of all these
saddles we have used the origin. The others are the places over which to look for the
remaining solutions, and for $C_N$ some of them dominate in other regions of the chemical
potentials.

The solutions on a wall deserve a study of their own. They are absent for $\su{N}$ SYM at the
ranks that we have examined, but they occur for $B_2\cong C_2$, and at ranks three and four
they are the majority for the $B$ and $C$ series (appendix~\ref{app:cardysaddlesSYM}). Their
contributions are residues of the integrand, and along some paths in the space of chemical
potentials they are the largest terms of the Bethe Ansatz formula
(appendix~\ref{subsub:cardyB2}). On the Cardy side they should arise when the contour of the
integral is deformed across the poles of a chiral multiplet. The neighborhoods of the walls
have been analyzed for real holonomies \cite{Ardehali:2021irq}; deriving these contributions
from the integral remains to be done.

Appendix~\ref{sec:laufer} is devoted to the BAEs of Laufer's theory, which differ from
those of SYM in two respects. The first concerns the canonical sheet. There the equations
can be solved exactly, and they have \emph{no} isolated solution. The eigenvalues of the $\su{2N}$
holonomy form $N$ pairs, the two members of a pair being separated by $\omega/2$. Each pair
can be moved freely on the torus, and the $\su{N}$ holonomy is not constrained at all
(figure~\ref{fig:lauferfamily}). The solutions thus form a single continuous family, a
product of tori, along which the numerator $\mathcal{Z}$ of the Bethe Ansatz formula
\eqref{eq:index-finite} has a pole. The black hole lives on another sheet, and none of this
enters our results. We include it because we know of no other theory whose BAEs lack
isolated solutions altogether, which makes it the simplest setting in which to ask how a
continuous family contributes to the index, since the formula of \cite{Closset:2017bse,Benini:2018mlo} cannot be used in this case. We have proposed a solution to this problem in \cite[Sec.~8]{Fazzi:2026fao}.

The second concerns the black hole sheet, where the equations cannot be solved in closed
form. One class of solutions is nevertheless within reach. In it the eigenvalues of the
$\su{N}$ holonomy are $N$ equally spaced points on the torus, which we call a string, and
those of the $\su{2N}$ holonomy form two strings (figure~\ref{fig:lauferstrings}). The
spacing is a point of order $N$, so that each string is mapped to itself by the center
$\zz_N$, which acts trivially on the matter. This symmetry reduces the BAEs to one equation
in one unknown, the relative position of the two strings of $\su{2N}$. Strings are the
analogue of the solutions of Hong and Liu. The solution of this paper is the one with
spacing $\omega/N$, which is why its displacement from $u_\text{basic}$ is a single number
(section~\ref{subsub:lauferbasic}), and why for this theory existence at any
$\varepsilon$ is a statement about one equation. The other strings we have studied only at $N=2$, where every
isolated solution that contributes to the Bethe Ansatz formula is one. There we also find
continuous families of a second kind, along which $\mathcal{Z}$ is finite. They cannot be
dropped: without them the formula misses the index by many orders of magnitude.

Continuous families are known in many theories
\cite{ArabiArdehali:2019orz,Benini:2021ano,GonzalezLezcano:2021nzk,Eghrari:2026hhq,DeMarco:2026wud},
and the Bethe Ansatz formula has to be completed to include them (see e.g.,
\cite{Cabo-Bizet:2024kfe}). The Bethe--Cardy map suggests how to organize the question. As
$\varepsilon\to0$ a family, like an isolated solution, should flow to the saddles of the
Cardy-like limit, and only what lands on the dominant one can compete with the solution
that we have studied. \phantomsection\label{todo:outlookfamilies}For the $D$ series, at the ranks that we could test, and for Laufer's theory at
$N=2$, the families do not contribute where the index grows
(sections~\ref{sub:SYMnumerics} and~\ref{sub:laufernumerics}). Which saddles the
families of Laufer's theory flow to, and whether their contribution survives at large $N$,
we do not know.

The formula \eqref{eq:resultfiniteN} is a theorem for $\su{N}$ SYM \cite{Mamroud:2022msu},
and in general for the part that comes from the matter (appendix~\ref{sub:analytics3}). What
remains to be proved is the part that comes from the vector multiplets and from the
Jacobian, whose terms of order $N\log N$ must cancel. The formula coincides with the
expansion of the index in the Cardy-like limit \cite{Amariti:2021ubd}, which stops at order
$\varepsilon$ \cite{Cassani:2021fyv,ArabiArdehali:2021nsx}. Where the origin is the
dominant saddle, then, a single solution of the BAEs with its images under the center
accounts for the index to all orders in $\varepsilon$, and what is left is nonperturbative in $\varepsilon$. It has two sources. One is the solution itself, whose contribution differs from
\eqref{eq:resultfiniteN} by a remainder. For $\su{N}$ SYM the remainder is known in closed
form, \eqref{eq:mamroud}, and does not depend on $N$. For the orthogonal and symplectic
series our numerics indicate that it does not depend on $N$ either, that it is the same for
the three series, and that it agrees with that of $\su{N}$ to leading order. For Laufer's
theory \phantomsection\label{todo:remainderxiB}it depends neither on $N$ nor, at the two values of $\xi_B$ that we tested, on the baryonic chemical potential. Closed forms
should exist. The other source is the rest of the solutions, about which nothing is known
at this order.

Three of our results ask for a counterpart in supergravity. The first is the dependence of
the entropy function of Laufer's theory on the baryonic chemical potential, which predicts
the entropy of a black hole that has not been constructed
(section~\ref{sub:lauferentropy}). The second is the finite term $\log\Gamma_Z$. In field
theory it counts the images of the solution under the center; on $\mathbb{RP}^5$ it is
$\log2$ for the $B$ and $C$ series and $\log4$ for the $D$ series (as in \cite{Amariti:2020jyx}), which differ in the bulk
only by the flat two-form fields \cite{Witten:1998xy,Bergman:2022otk}. It would be
interesting to see it arise there. The third is the strings of Laufer's theory. The
solutions of Hong and Liu correspond to further saddles of the gravitational path integral
\cite{Aharony:2021zkr}, and one may ask what the strings correspond to when the internal
space is not a sphere and the two nodes have different ranks.

Finally, the setup can be widened in directions that we have not explored. One is unequal
angular momenta, where the Bethe Ansatz formula is more involved
\cite{Benini:2018mlo,Benini:2020gjh,Aharony:2024ntg}. Another is exceptional gauge algebras, for which the basic solution still solves the BAEs up
to nonperturbative terms, with a true solution next to it, but there is no large $N$ to take. A third is the many
holographic theories beyond our two examples, orientifolds of toric quivers to begin with.
The orientifold of section~\ref{sub:SYMentropy} has itself a generalization, the S-folds
\cite{Garcia-Etxebarria:2015wns,Aharony:2016kai}, in which $\mathbb{RP}^5=S^5/\zz_2$ is
replaced by $S^5/\zz_k$ with $k=3,4,6$, also in the presence of seven-branes
\cite{Apruzzi:2020pmv,Giacomelli:2020jel,Heckman:2020svr}. Their gravity duals are known,
and the index has been obtained from them at large $N$ \cite{Imamura:2016abe}, with
corrections at finite $N$ \cite{Arai:2019xmp}. For $k>2$, however, no Lagrangian is known,
hence no BAEs: the methods of this paper would need a different starting point.

\section*{Acknowledgments}

We are grateful to A.~Amariti, A.~Arabi~Ardehali, F.~Benini, C.~Closset, and O.~Mamroud for discussions. We would like to thank the Universities of Birmingha, Milano, and Milano-Bicocca
for hospitality during various stages of this work. This work is
supported by the Royal Society International Exchanges grant
IES\textbackslash R2\textbackslash 242034, and forms part of the Ph.D.\ projects of A.E.\ and
K.K., the latter supported by the Engineering and Physical Sciences Research Council
[Studentship 2934922]. 

\appendix

\section{The index as a multivalued function}
\label{sec:trace}
\label{sec:reviewBethe}

We follow the conventions of \cite{Benini:2018mlo,Fazzi:2026fao,Eghrari:2026hhq}.

The superconformal index of a 4D $\mathcal{N}=1$ CFT is the refined Witten index
\cite{Kinney:2005ej,Romelsberger:2005eg}
\begin{equation}\label{eq:SCI_def}
    \mathcal{I}=\operatorname{Tr}\,(-1)^F\,e^{-\beta\{\mathcal{Q},\mathcal{Q}^\dagger\}}\,
    p^{J_1+\frac{R}{2}}\,q^{J_2+\frac{R}{2}}\prod_ky_k^{F_k}\ ,
\end{equation}
with $J_{1,2}$ the rotations in two orthogonal planes of $\mathbb{R}^4$, $R$ a
$\mathrm{U}(1)_R$ charge, and $F_k$ the Cartan generators of the flavor symmetry
(not to be confused with the fermion number $F$). Writing $p\eqqcolon e^{2\pi i\sigma}$,
$q\eqqcolon e^{2\pi i\tau}$ and $y_k\eqqcolon e^{2\pi i\xi_k}$, the trace depends on
$\sigma$ and $\tau$, not only on $p$ and $q$. Indeed a rotation by $2\pi$ in one plane
is $(-1)^F$, so the shift $\sigma\mapsto\sigma+1$ multiplies each state by
$e^{2\pi i(J_1+R/2)}=(-1)^Fe^{\pi iR}$ \cite{Cabo-Bizet:2018ehj}: unless all
R-charges are even, the index is multivalued in $p$ and $q$
\cite[Sec.~3.1]{Benini:2018mlo}.

We set $p=q\eqqcolon e^{2\pi i\omega}$, with $\operatorname{Im}\omega>0$, and write
$E\coloneqq\cc/(\zz+\omega\zz)$. This allows
$\sigma-\tau\in\zz$, and writing $\sigma+\tau=2\omega-\eta$, with $\eta\in\zz$,
\eqref{eq:SCI_def} becomes
\begin{equation}\label{eq:SCIeta}
    \mathcal{I}=\operatorname{Tr}\,(-1)^{(1+\eta)F}\,e^{-\pi i\eta R}\,
    e^{-\beta\{\mathcal{Q},\mathcal{Q}^\dagger\}}\,q^{J_1+J_2+R}\prod_ky_k^{F_k}\ .
\end{equation}
For $\eta=0$ this is the usual index; for odd $\eta$, $(-1)^F$ is replaced by
$e^{\mp\pi iR}$.\footnote{The latter is called R-charge index in \cite{Cassani:2021fyv}. In the parlance
of that paper, $\eta$ is the integer $n_0$ labeling the sheets of the multiple cover of the
space of complex structures on which the index lives (it is also the $-n_W$ of
\cite{Benini:2020gjh}): $\eta=0$ is the first sheet, and $\eta=\pm1$ are the second and
third, related by complex conjugation. At fixed flavor fugacities, $\eta$ matters at most
modulo the smallest $k$ with $k\,r_I\in2\zz$ for all $I$, giving the triple cover of
$\mathcal{N}=4$ SYM ($k=3$), and $k=8$ for Laufer's theory of section~\ref{sec:laufer}.}

For a gauge theory, localization writes \eqref{eq:SCIeta} as an integral over the
holonomies \cite{Romelsberger:2005eg,Dolan:2008qi}, in which a chiral multiplet
$\Phi_I$, in the representation $\mathcal{R}_I$, with R-charge $r_I$ and flavor weight
$\nu_I$, enters through
\begin{equation}\label{eq:DeltaI}
    \Delta_I\coloneqq r_I\Big(\omega-\frac\eta2\Big)+\xi_I\ ,\quad
    \xi_I\coloneqq\langle\nu_I,\xi\rangle\ .
\end{equation}
A global form $G$ of the gauge group, with algebra $\alg=\bigoplus_a\alg_a$, fixes a
cocharacter lattice $L$; choosing a basis $\{v_i\}$ of $L$, we write the holonomy as
$u=\sum_iu^iv_i$. The index is then
\begin{subequations}\label{eq:int_formula}
\begin{align}
    \mathcal{I}(\Delta_I,\omega) &=\kappa_\alg\int_{[0,1]^{\rk\alg}}
    \mathcal{Z}(u;\Delta_I,\omega)\prod_{i=1}^{\rk\alg}du^i\ ,\\[12pt]
    \mathcal{Z}(u;\Delta_I,\omega)&\coloneqq \frac{\prod_I\prod_{\rho\in\mathcal{R}_I}
    \tilde\Gamma\big(\langle\rho,u\rangle+\Delta_I;\omega\big)}
    {\prod_{\alpha\in\Phi}\tilde\Gamma\big(\langle\alpha,u\rangle;\omega\big)}\ ,
\end{align}
\end{subequations}
with $\Phi$ the roots, $\tilde\Gamma$ the elliptic gamma function in additive variables
at $p=q$, and $\kappa_\alg=(q;q)_\infty^{2\rk\alg}/|\mathcal{W}_\alg|$ a $u$-independent constant \cite{Eghrari:2026hhq}, the contribution of the
Cartan part of the vector multiplets divided by the order of the Weyl group. The integrand
depends on the $\Delta_I$ only modulo $1$. Since each monomial $M$ of the
superpotential must be flavor-neutral and have R-charge two, and each node $\alg_a$ is free
of mixed anomalies,
\begin{equation}\label{eq:nM}
    \sum_{I\in M}\Delta_I-2\omega\in\zz\ ,\quad
    \sum_I\mathcal{T}_a(\mathcal{R}_I)\,\Delta_I-n_a\,\omega\in\zz\ ,
\end{equation}
with\footnote{Here
$\mathcal{T}_a(\mathcal{R}_I)$ is twice the Dynkin index of $\mathcal{R}_I$ regarded as a
representation of $\alg_a$ alone. For an irreducible representation it is related to the
quadratic Casimir by $T_a(\mathcal{R}_I)\dim\alg_a=C_2(\mathcal{R}_I)\dim\mathcal{R}_I$.
In this normalization $T_a(\text{adj})=h^\vee_a$ and, e.g., $T(\mathbf{N})=\tfrac12$ for
$\su{N}$.}
\begin{equation}
 \mathcal{T}_a(\mathcal{R}_I)\coloneqq2T_a(\mathcal{R}_I^a)\prod_{b\neq a}\dim\mathcal{R}_I^b\ , \quad
n_a\coloneqq\sum_I\mathcal{T}_a(\mathcal{R}_I)-2h^\vee_a\ .   
\end{equation}
With the definition \eqref{eq:DeltaI}, the left-hand sides of the constraints \eqref{eq:nM} equal $-\eta$ and $-\eta\,n_a/2$, respectively. For instance, for
$\mathcal{N}=4$ SYM the first condition has the familiar form
\begin{equation}\label{eq:Delta_constraint}
    \Delta_1+\Delta_2+\Delta_3-2\omega\in\zz\ ,
\end{equation}
and the second, $2h_{\alg}^\vee(\Delta_1+\Delta_2+\Delta_3-2\omega)\in\zz$, follows from it.

\subsection{The black hole sheet}
\label{sub:sheets}

We call $\eta=0$ the canonical sheet, the choice of \cite[Eq.~(3.16)]{Benini:2018mlo}, and
$\eta=\pm1$ the black hole sheet. The latter is justified as follows: the Killing spinor of the
supersymmetric Euclidean black hole is antiperiodic around its contractible thermal circle,
which fixes the integer in the first condition of \eqref{eq:nM} to $\mp1$
\cite{Cabo-Bizet:2018ehj}, i.e., $\eta=\pm1$. On this sheet the Cardy-like limit of the
index reproduces the entropy of the black hole
\cite{Cabo-Bizet:2018ehj,Amariti:2021ubd,Cassani:2021fyv,Benini:2020gjh}
(section~\ref{sub:cardysaddle}). For $\mathcal{N}=4$ SYM it reads
$\Delta_1+\Delta_2+\Delta_3=2\omega\mp1$.

The two sheets differ only by a flavor rotation if and only if the theory admits an
anomaly-free R-symmetry $R'$, preserved by the superpotential, with even integer
charges $m_I$ on the chirals. Then $e^{\pi iR'}=(-1)^F$ on every field, since the chiral
fermions have $R'$-charge $m_I-1$ and the gaugini $1$, so that
$(-1)^{(1+\eta)F}e^{-\pi i\eta R}=(-1)^Fe^{-\pi i\eta(R-R')}$ for odd $\eta$. As $R-R'$ is a flavor symmetry, under which $\Phi_I$ has charge $r_I-m_I$, the black hole
sheet becomes the canonical one at $\xi_I\mapsto\xi_I-\frac\eta2(r_I-m_I)$.\footnote{For even $\eta$, integer charges suffice.} 

This is the case, e.g., for $\mathcal{N}=4$ SYM ($m_{I=1,2,3}=(2,0,0)$, or any permutation), for toric quivers ($m=2$ on the fields of an extremal perfect matching of the brane
tiling, $m=0$ on the others \cite{Butti:2005vn}), and for $\mathcal{N}=2$ Lagrangian theories ($m=2$ on one
chiral of each hypermultiplet), hence for all theories of section~\ref{sec:SYM}. It is
not the case for Laufer's theory of section~\ref{sec:laufer}, however, which has no
anomaly-free R-symmetry with integer charges at all: the node conditions
\begin{equation}\label{eq:exp-criterion}
    \sum_Im_I\,\mathcal{T}_a(\mathcal{R}_I)=n_a
\end{equation}
require $4(m_\Phi+m_\Psi)=5$ for its two adjoint chirals. Its black hole sheet is therefore related to the canonical one by no flavor rotation, and
its BAEs there have to be solved anew.

\subsection{Bethe operators and the Bethe Ansatz formula}
\label{sub:BAformula}

The main result of \cite{Closset:2017bse,Benini:2018mlo} is that the index \eqref{eq:int_formula} can be written as a finite sum over the solutions to an auxiliary system of equations known as Bethe Ansatz equations (BAEs), $Q_i=1$ for $i=1,\ldots,\rk \alg$. The Bethe operators $Q_i$ are defined as
\begin{equation}\label{eq:BAops}
    Q_i(u;\Delta_I,\omega)\coloneqq
    \frac{\mathcal{Z}(u-\omega v_i;\Delta_I,\omega)}{\mathcal{Z}(u;\Delta_I,\omega)}\ ,
\end{equation}
and are elliptic on $E^{\rk\alg}$. In terms of the matrix
$\mathcal{M}_{ij}\coloneqq\sum_\rho\Delta_\rho\,\rho_i\rho_j$ of \cite[App.~B]{Eghrari:2026hhq},
with $\rho$ running over the nonzero matter weights and $\Delta_\rho\coloneqq\Delta_I$ for
$\rho\in\mathcal{R}_I$,
\begin{equation}\label{eq:BAopstheta}
    Q_i=(-1)^{s_i}\,
    e^{-\frac{2\pi i}{\omega-\eta/2}\sum_j\mathcal{M}_{ij}u^j}\prod_\rho
    \theta_1\big(\langle\rho,u\rangle+\Delta_\rho;\omega\big)^{-\rho_i}\ ,
\end{equation}
with $s_i\coloneqq \langle2\rho_\mathcal{W},v_i\rangle$, $2\rho_\mathcal{W}$ the sum of the positive
roots, for odd $\eta$, and $s_i \coloneqq \frac12\sum_\rho\rho_i^2$ for even $\eta$. On the black hole
sheet the sign is thus that of the vector multiplet alone. At $\eta=0$, \eqref{eq:BAopstheta}
is the form of \cite{Eghrari:2026hhq}, where the sign is written as
$(-1)^{\langle2\rho_\mathcal{W},v_i\rangle}$; the two signs agree for the $\mathcal{N}=4$ SYM,
toric quivers and $\mathcal{N}=2$ Lagrangian theories studied there, but not for Laufer's theory at even
$N$.

We identify solutions to the BAEs related by
\begin{equation}\label{eq:Sgauge}
    \mathcal{S}_\text{gauge}\coloneqq
    \big(Z_\text{mat}(G)_1\times Z_\text{mat}(G)_\omega\big)\rtimes\mathcal{W}_\alg\ ,
\end{equation}
where $Z_\text{mat}(G)$ is the subgroup of the center of $G$ acting trivially on the
matter, acting on $T^{\rk\alg}$ by shifts along the periods $1$ and $\omega$, and
$\mathcal{W}_\alg$ is the Weyl group. The orbits of the solutions at which $\mathcal{Z}$
does not vanish are the physical solutions. If they are isolated,
\cite[Sec.~2.3.1]{Fazzi:2026fao} rewrites the formula of \cite{Closset:2017bse,Benini:2018mlo} as
\begin{subequations}\label{eq:index-finite}
\begin{align}
    \mathcal{I}(\Delta_I,\omega) &=\kappa_\alg
    \sum_{\substack{\hat u\,\in\,\text{physical}\\ \text{solutions}}}
    \big|\mathcal{S}_\text{gauge}(\hat u)\big|\,
    \mathcal{Z}(\hat u;\Delta_I,\omega)\,H(\hat u;\Delta_I,\omega)^{-1}\ ,\\[15pt]
    H&=\det_{ij}\left(\frac{1}{2\pi i}\frac{\partial\log Q_i}{\partial u^j}\right)\ ,
\end{align}
\end{subequations}
to make $|\mathcal{S}_\text{gauge}(\hat u)|$, the size of the orbit of $\hat u$, explicit.\footnote{This is what is typically referred to as multiplicity of a solution in the BAE literature.} Each summand, orbit size included, is independent of the choice of global
form $G$ and primitive basis of $L$ \cite{Fazzi:2026fao,Eghrari:2026hhq}. 

The derivation of the above formula uses only \eqref{eq:BAops} (which section~\ref{sub:finitediff} also uses)
and the ellipticity of the $Q_i$, and holds for every $\eta$. Of the shifts in
$\mathcal{S}_\text{gauge}$, only those along the real period survive the Cardy-like limit
\cite{Fazzi:2026fao}. Finally, when the solutions form continuous families, along which $H$
vanishes, \eqref{eq:index-finite} must be amended
\cite{ArabiArdehali:2019orz,Benini:2021ano,Fazzi:2026fao}.

\section{The basic solution: derivations}
\label{app:basic}

This appendix derives the results stated in section~\ref{sec:basic}. Section~\ref{sub:seedproof}
evaluates the Bethe operators on the basic solution, exactly, and finds the true solution
next to it. Section~\ref{sub:analytics3} evaluates the contribution of that solution to the
Bethe Ansatz formula at large $N$. Both are general: the two examples of this paper enter
only in section~\ref{sec:results}. Section~\ref{sub:basicsummary} collects what is exact, what is proved
by bounds, and what is assumed.

\subsection{The basic solution and the true one}
\label{sub:seedproof}

The basic solution $u_\text{basic}$ of \eqref{eq:basicsol}, placed on every node of the
quiver, does not solve the BAEs exactly, except in special cases. We now show that on the
black hole sheet it misses by an amount that is nonperturbative in $\varepsilon$, for any $\mathcal{N}=1$ gauge theory, compute this amount, and show that a true solution lies
next to it.

The mechanism is the following. The logarithm of a Bethe operator (in which the BAEs read
$\log Q_i=2\pi i\,w_i$) splits, exactly, into an affine function of the holonomies and a convergent series of terms nonperturbative in $\varepsilon$. Anomaly cancellation makes the affine function vanish
at $u_\text{basic}$. What is left there is the series, which we write in closed form, and a
true solution then follows from the Newton--Kantorovich theorem. No asymptotic expansion is
needed at any stage.

\subsubsection{Conventions}

We work on the black hole sheet, $\eta=\pm1$, with the chemical potentials $\Delta_I$ of
\eqref{eq:DeltaI}. In the form of \cite{Eghrari:2026hhq}, the Bethe operators
\eqref{eq:BAopstheta} read
\begin{equation}\label{eq:Pbh}
    Q_i(u)=(-1)^{\langle2\rho_\mathcal{W},v_i\rangle}\prod_I\prod_{\rho\in\mathcal{R}_I}
    P\big(\langle\rho,u\rangle+\Delta_I\big)^{\rho_i}\ ,\qquad
    P(x)\coloneqq\frac{e^{-\pi ix^2/(\omega-\eta/2)+\pi ix}}{\theta_0(x;\omega)}\ ,
\end{equation}
where $\{v_i\}$ is a primitive basis of the cocharacter lattice $L$ of the chosen global
form, and $\rho_i\coloneqq\langle\rho,v_i\rangle$. Nothing below depends on the choice of
$L$ or of its basis, unless explicitly stated.

We need two facts about the weights. The first is that, for any $v$ and $w$ in the Cartan
subalgebra \cite[App.~A]{Eghrari:2026hhq},
\begin{equation}\label{eq:Tkappa}
    \sum_{\rho\in\mathcal{R}_I}\langle\rho,v\rangle\langle\rho,w\rangle
    =\sum_a\mathcal{T}_a(\mathcal{R}_I)\,\kappa^a(v,w)\ .
\end{equation}
Here $\kappa^a$ is the invariant form of the node $a$, normalized so that long roots have
length squared two, and for the adjoint representation
$\mathcal{T}_a(\mathrm{adj})=2h^\vee_a$. The second is that the weights of each
representation add up to zero, and that all gauge anomalies cancel:
\begin{subequations}\label{eq:anomalies}
\begin{align}
    \sum_{\rho\in\mathcal{R}_I}\rho&=0
    &&\text{(weights add up to zero)}\ ,\label{eq:anomzero}\\
    \sum_I\sum_{\rho\in\mathcal{R}_I}\rho_i\,\rho_j\,\rho_l&=0
    &&\text{(gauge)}\ ,\label{eq:anomgauge}\\
    \sum_I\mathcal{T}_a(\mathcal{R}_I)\,\xi_I&=0
    &&\text{(gauge--flavor)}\ ,\label{eq:anomflavor}\\
    \sum_I\mathcal{T}_a(\mathcal{R}_I)\,(r_I-1)+2h^\vee_a&=0
    &&\text{(gauge--R)}\ .\label{eq:anomR}
\end{align}
\end{subequations}

As in the main text, $\omega=\varepsilon\,\varpi$ with $\varepsilon=|\omega|$, and
the Cardy-like limit is $\varepsilon\to0$ at fixed phase $\varpi$. We set
\begin{equation}
    s\coloneqq\operatorname{Im}\varpi>0\ ,\qquad
    \tilde q\coloneqq e^{-2\pi i/\omega}\ ,\qquad
    |\tilde q|=e^{-2\pi s/\varepsilon}\ .
\end{equation}
Every complex number can be written as $x=a+b\,\omega$ with $a$ and $b$ real, and
$\{x\}_\omega=a-\lfloor a\rfloor+b\,\omega$ as in \eqref{eq:gammaexp}. For the chemical
potentials we write
\begin{equation}
    \Delta_I=a_I+b_I\,\omega\ ,\qquad \{a_I\}\coloneqq a_I-\lfloor a_I\rfloor\ ,
\end{equation}
and we assume that no $a_I$ is an integer, so that $0<\{a_I\}<1$. To each chiral multiplet
we associate the number
\begin{equation}\label{eq:yI}
    \tilde y_I\coloneqq e^{-2\pi i\{\Delta_I\}_\omega/\omega}\ ,
\end{equation}
which is to $\Delta_I$ what $\tilde q$ is to $\omega$. Both $\tilde y_I$ and
$\tilde q/\tilde y_I$ vanish exponentially in the Cardy-like limit:
\begin{equation}\label{eq:yIsize}
    |\tilde y_I|=e^{-2\pi s\{a_I\}/\varepsilon}\ ,\quad
    \Big|\frac{\tilde q}{\tilde y_I}\Big|=e^{-2\pi s(1-\{a_I\})/\varepsilon}\ .
\end{equation}
The slowest of these rates is
\begin{equation}\label{eq:k0}
    k_0\coloneqq2\pi s\,\min_I\,\min\big(\{a_I\},\,1-\{a_I\}\big)\ .
\end{equation}
Finally, since the BAEs are $\log Q_i=2\pi i\,w_i$ with $w_i\in\mathbb{Z}$, only the value of $\log Q_i$ up to integer
multiples of $2\pi i$ matters. We write $A\equiv B$ when $A-B$ is such a multiple.

\subsubsection[Step 1: splitting \texorpdfstring{${\theta}_0$}{theta0}]{Step 1: splitting \texorpdfstring{$\boldsymbol{\theta}_0$}{theta0}}

The modular property of $\theta_0$ \cite{Felder:1999vf} can be written as follows: for any
$x=a+b\,\omega$ with $a$ not an integer,
\begin{equation}\label{eq:theta0exact}
    \log\theta_0(x;\omega)=\frac{\pi i}{\omega}\,\{x\}_\omega\big(1-\{x\}_\omega\big)
    +\pi i\,\{x\}_\omega-\frac{\pi i}{6\omega}\big(1+3\omega+\omega^2\big)-R(x)\ .
\end{equation}
The first three terms are the expansion \eqref{eq:gammaexp} used in the Cardy-like limit.
The identity says that the error of that expansion is exactly $-R(x)$, with
\begin{equation}\label{eq:theta0tail}
    R(x)\coloneqq\sum_{\ell\geq1}\frac{1}{\ell\,(1-\tilde q^{\,\ell})}
    \Big(e^{-2\pi i\ell\,\{x\}_\omega/\omega}+e^{-2\pi i\ell\,(1-\{x\}_\omega)/\omega}\Big)\ .
\end{equation}
The two exponentials have absolute values $e^{-2\pi s\ell\{a\}/\varepsilon}$ and
$e^{-2\pi s\ell(1-\{a\})/\varepsilon}$. The series, and its derivatives in $x$, each of which
brings down a factor $\pm2\pi i\ell/\omega$, converge at every $\varepsilon$; each term is
exponentially small as $\varepsilon\to0$.

\subsubsection{Step 2: the BAEs between two walls}

Consider the holonomies $u$ for which the real coordinate of every argument
$\langle\rho,u\rangle+\Delta_I$ lies in the same unit interval as $a_I$. They include the
holonomies along $\omega$, $u=\omega t$ with $t$ real, among which the basic solution: its
$t$ is the element of the real Cartan subalgebra fixed, node by node, by
\begin{equation}\label{eq:tbasic}
    \kappa^a(v,t)=\frac{\langle\rho^{(a)}_\mathcal{W},v\rangle}{h^\vee_a}
    \quad\text{for every }v\ ,
\end{equation}
i.e., $t=\rho_\mathcal{W}/h^\vee$ on each node, once the Cartan subalgebra and its dual are
identified by $\kappa^a$. For such $u$, with $n_I\coloneqq-\lfloor a_I\rfloor$,
\begin{equation}
    \big\{\langle\rho,u\rangle+\Delta_I\big\}_\omega=\langle\rho,u\rangle+\Delta_I+n_I\ .
\end{equation}
Inserting \eqref{eq:theta0exact} in the definition of $P$, for
$x=\langle\rho,u\rangle+\Delta_I$ with $\rho\in\mathcal{R}_I$ we find
\begin{equation}\label{eq:logPexact}
    \log P(x)=-\frac{\pi i\,x^2}{\omega-\eta/2}+\frac{\pi i}{\omega}\,(x+n_I)^2
    -\frac{\pi i}{\omega}\,(x+n_I)-\pi i\,n_I+\text{const}+R(x)\ .
\end{equation}
To obtain $\log Q_i$ we multiply by $\rho_i$ and sum over all the weights. The constants
drop, because the weights of each representation add up to zero, \eqref{eq:anomzero}. The
terms quadratic in $u$ drop, because the gauge anomaly cancels, \eqref{eq:anomgauge}. What
remains of the polynomial is linear in $u$: by \eqref{eq:Tkappa} it is a combination of the
$\kappa^a(v_i,u)$, and \eqref{eq:anomflavor} and \eqref{eq:anomR} fix the coefficients.
The result is
\begin{equation}\label{eq:logQexact}
    \log Q_i(u)\equiv\pi i\,\langle2\rho_\mathcal{W},v_i\rangle
    +\frac{2\pi i}{\omega}\sum_aC_a\,\kappa^a(v_i,u)
    +\sum_I\sum_{\rho\in\mathcal{R}_I}\rho_i\,R\big(\langle\rho,u\rangle+\Delta_I\big)\ ,
\end{equation}
with
\begin{equation}\label{eq:Ca}
    C_a\coloneqq\sum_I\mathcal{T}_a(\mathcal{R}_I)\Big(\{a_I\}-\frac12\Big)\ .
\end{equation}
This is exact.\footnote{Between two other walls the integers $n_I$ are replaced by integers
that depend on the weight, and the same computation gives an affine function of $u$ in place
of the first two terms. Hence, between any two walls, the BAEs are linear equations in $u$ up to nonperturbative terms: this is what section~\ref{sub:cardymap} uses.}

The constants $C_a$ depend on the chemical potentials only through the fractional parts
$\{a_I\}$. We call \emph{black hole region} the set of chemical potentials such that
\begin{equation}\label{eq:BHregion}
    0<-\eta\,a_I<1\quad\text{for all }I\ ,
\end{equation}
which holds whenever $0<r_I<2$ and the flavor chemical potentials are small enough. In this
region $\{a_I\}=\tfrac{1+\eta}{2}-\tfrac{\eta}{2}\,r_I$ up to flavor terms, which cancel in
\eqref{eq:Ca} by \eqref{eq:anomflavor}, and \eqref{eq:anomR} gives
\begin{equation}\label{eq:BHchamber}
    C_a=\eta\,h^\vee_a\quad\text{for every node }a\ .
\end{equation}
This is the anomaly constraint obeyed by the rescaled chemical potentials in the Cardy-like
limit \cite[Eq.~(3.9)]{Amariti:2021ubd}.\footnote{\label{fn:BHregionSYM}With $\hat\Delta_I=2\{a_I\}$ at $\eta=-1$.
For $\mathcal{N}=4$ SYM the black hole region can be enlarged: for any generic $\Delta_a$
the three fractional parts add up to one or two, so that
$C=h^\vee\big(2\sum_a\{a_a\}-3\big)=\pm h^\vee$, and everything below holds with $\eta$
replaced by this sign.} The affine part of \eqref{eq:logQexact} is then
\begin{equation}\label{eq:polypart}
    \pi i\,\langle2\rho_\mathcal{W},v_i\rangle+\frac{2\pi i\,\eta}{\omega}\sum_ah^\vee_a\,\kappa^a(v_i,u)\ .
\end{equation}
On the basic solution \eqref{eq:tbasic} this becomes
\begin{equation}
    \pi i\,(1+\eta)\,\langle2\rho_\mathcal{W},v_i\rangle\equiv0\ ,
\end{equation}
since $1+\eta$ is even and $\langle2\rho_\mathcal{W},v_i\rangle$ is an integer:
$2\rho_\mathcal{W}$ is a sum of roots, and the roots take integer values on $L$. The
affine part of every BAE vanishes at $u_\text{basic}$.\footnote{Among the holonomies along
$\omega$ it also vanishes at the $t$ obtained by adding to $\rho_\mathcal{W}$ in
\eqref{eq:tbasic} any element of the lattice dual to $L$ (the character lattice of the
chosen global form), and nowhere else. The basic solution belongs to this set for every
$L$.}

\subsubsection{Step 3: the remainder at the basic solution}

At $u_\text{basic}$ every weight has $\langle\rho,u_\text{basic}\rangle=\omega\,t_\rho$, with
\begin{equation}\label{eq:trho}
        t_\rho\coloneqq\sum_a\frac{\big\langle\rho^{(a)},\rho^{(a)}_\mathcal{W}\big\rangle}{h^\vee_a}
\end{equation}
a rational number. The exponentials in \eqref{eq:theta0tail} then factorize: for
$\rho\in\mathcal{R}_I$, they are $\tilde y_I^{\,\ell}\,e^{-2\pi i\ell\,t_\rho}$ and
$(\tilde q/\tilde y_I)^{\ell}\,e^{2\pi i\ell\,t_\rho}$. The weight enters only through a root
of unity, and summing over the weights of $\mathcal{R}_I$ we meet the finite sums
\begin{equation}\label{eq:Ssum}
    S^I_i(m)\coloneqq\sum_{\rho\in\mathcal{R}_I}\rho_i\,e^{2\pi im\,t_\rho}\ .
\end{equation}
With them, \eqref{eq:logQexact} becomes
\begin{equation}\label{eq:logQseed}
    \boxed{\ \log Q_i(u_\text{basic})\equiv\sum_{\ell\geq1}\frac{1}{\ell\,(1-\tilde q^{\,\ell})}
    \sum_I\bigg[\tilde y_I^{\,\ell}\,S^I_i(-\ell)
    +\Big(\frac{\tilde q}{\tilde y_I}\Big)^{\ell}S^I_i(\ell)\bigg]\ }
\end{equation}
This is exact, and it is our main formula. The sums \eqref{eq:Ssum} depend on the gauge
algebra, on the representation and, linearly, on the basis vector $v_i$, but not on $\omega$
or on the chemical potentials; we write $S_v(m)$ for the same sum along any $v$. When the
weights of $\mathcal{R}_I$ come in pairs $\pm\rho$, as for the adjoint,
$S^I_i(-m)=-S^I_i(m)$. By \eqref{eq:yIsize} every term in \eqref{eq:logQseed} is nonperturbative in $\varepsilon$,
\begin{equation}\label{eq:kappa}
    \log Q_i(u_\text{basic})\equiv\mathcal{O}\big(e^{-k/\varepsilon}\big)\ ,
\end{equation}
where $k\geq k_0$ is the slowest rate among the terms that are actually present:
\begin{equation}\label{eq:kappadef}
    k\coloneqq2\pi s\cdot\min
    \begin{cases}
        \ \ell\,\{a_I\} & \text{over the }I,\ell\text{ with }S^I_i(-\ell)\neq0\ ,\\[2pt]
        \ \ell\,\big(1-\{a_I\}\big) & \text{over the }I,\ell\text{ with }S^I_i(\ell)\neq0\ .
    \end{cases}
\end{equation}

Which terms are present is decided by the sums. On the basic solution of a node, the phases
$e^{2\pi i t_j}$ of $\su{N}$, and the phases $e^{\pm2\pi it_j}$ of the orthogonal and
symplectic algebras, are, up to a common phase, the $P$-th roots of unity, with
$P=\gamma h^\vee$, where $\gamma=2$ for $C_N$ and $\gamma=1$ otherwise, up to at most two
points added or removed. For $\su{N}$ no point is added
or removed, so that, with $t_j=\frac{N+1-2j}{2N}$,
\begin{equation}\label{eq:sigma}
    \sigma(m)\coloneqq\sum_{j=1}^Ne^{2\pi im\,t_j}=0\quad\text{unless $N$ divides $m$}\ .
\end{equation}
For the adjoint of $\su{N}$, along any $v$ in its Cartan subalgebra, with components
$v_j=\langle e_j,v\rangle$, the sum \eqref{eq:Ssum} is
$\sigma(-m)\sum_jv_je^{2\pi imt_j}-\sigma(m)\sum_jv_je^{-2\pi imt_j}$. It vanishes for every
$m$: if $N$ does not divide $m$ because $\sigma$ does, and if $N$ divides $m$ because all the
phases coincide and $\sum_jv_j=0$. For a bifundamental of $\su{N_a}\oplus\su{N_b}$, with
$t_j$ and $t'_l$ the numbers above on the two nodes, the same computation gives
\begin{equation}\label{eq:Sbifund}
    S_v(m)=\sigma_b(-m)\sum_{j=1}^{N_a}v^{(a)}_j\,e^{2\pi im\,t_j}
    -\sigma_a(m)\sum_{l=1}^{N_b}v^{(b)}_l\,e^{-2\pi im\,t'_l}\ ,
\end{equation}
which vanishes for all $m$ when $N_a=N_b$. For a quiver with $\su{N}$ nodes of equal rank and
adjoint or bifundamental matter all the sums vanish: by \eqref{eq:logQseed}, $u_\text{basic}$
is an exact solution throughout the black hole region, whatever the R-charges, the lattice
$L$ and its basis. This is the basic solution of
\cite{Hosseini:2016cyf,Hong:2018viz} used in
\cite{Benini:2018ywd,GonzalezLezcano:2019nca,Lanir:2019abx,Benini:2020gjh} and throughout
the $A$-type literature. When the ranks differ, or the nodes are not unitary, some sums
survive, and with them a finite rate: see \eqref{eq:kappaBCD} and \eqref{eq:kappaLaufer} for
our two examples. They remain bounded independently of the rank, however. For the adjoint of
a $BC\!D$ node, with $\theta=2\pi m$ and $c(m)\coloneqq\sum_je^{\pm i\theta t_j}$ the sum over
the $2N$ phases, the roots $\pm e_j\pm e_k$ give
\begin{equation}\label{eq:Sadj}
    4i\,\sin(\theta t_j)\Big[\tfrac12\,c(m)-\cos(\theta t_j)\Big]\ ,
\end{equation}
and since $|c(m)|\leq2$ unless $P$ divides $m$, when all the $\theta t_j$ are multiples of
$\pi$ and \eqref{eq:Sadj} vanishes, this is at most $3\sqrt3$ in absolute value. The roots
$\pm e_j$ of $B_N$ and $\pm2e_j$ of $C_N$ add at most $4$. The other representations at hand
are bounded in the same way, except for the bifundamentals of nodes of different ranks at
the $m$ divisible by $P$ of one node, which only enter \eqref{eq:logQseed} with a coefficient
of order $e^{-k_0P/\varepsilon}$.

\subsubsection{Step 4: the true solution}

The derivation of \eqref{eq:logQexact} only uses that no argument crosses a wall. It
therefore holds at $u_\text{basic}+\delta$, for complex $\delta$ small enough, and in the
black hole region, since the affine part \eqref{eq:polypart} vanishes at $u_\text{basic}$,
\begin{equation}\label{eq:logQoff}
    \log Q_i(u_\text{basic}+\delta)\equiv\frac{2\pi i\,\eta}{\omega}\sum_ah^\vee_a\,\kappa^a(v_i,\delta)
    +\sum_I\sum_{\rho\in\mathcal{R}_I}\rho_i\,R\big(\langle\rho,u_\text{basic}+\delta\rangle+\Delta_I\big)\ .
\end{equation}
The first term is linear in $\delta$. The Jacobian of the BAEs is thus
\begin{equation}\label{eq:Jseed}
    \frac{\partial\log Q_i}{\partial u^j}
    =\frac{2\pi i\,\eta}{\omega}\,K_{ij}+\ldots\ ,\qquad
    K_{ij}\coloneqq\sum_ah^\vee_a\,\kappa^a(v_i,v_j)\ ,
\end{equation}
where the dots come from the remainder, and are smaller by a factor of order
$e^{-k_0/\varepsilon}$. It is invertible, with an inverse of order $\varepsilon/h^\vee$, while
$\log Q_i(u_\text{basic})$ is of order $e^{-k/\varepsilon}$. A first Newton step from
$u_\text{basic}$ gives the displacement of the true solution $\hat u=u_\text{basic}+\delta$
at leading order,
\begin{equation}\label{eq:deltaseed}
    \boxed{\ \delta^i=-\frac{\eta\,\omega}{2\pi i}\,\sum_j\big(K^{-1}\big)^{ij}
    \log Q_j(u_\text{basic})+\ldots\ }
\end{equation}
with $\log Q_j(u_\text{basic})$ given by \eqref{eq:logQseed}, and the dots smaller by a factor
of order $e^{-k_0/\varepsilon}$. When the basis is adapted to the nodes, $K$ is block
diagonal, and on the node $a$ it is $h^\vee_a$ times the matrix of $\kappa^a$. In size,
\begin{equation}\label{eq:deltasize}
    |\delta|\sim\frac{\varepsilon}{h^\vee}\,e^{-k/\varepsilon}\ .
\end{equation}

It remains to show that the true solution exists, and how far from $u_\text{basic}$ it lies,
uniformly in the rank. Let the gauge algebra be a sum of classical algebras with ranks
proportional to $N$, and the matter be in adjoint, bifundamental, two-index or fundamental
representations. On each node we use the orthogonal coordinates $u_j=\langle e_j,u\rangle$
of table~\ref{tab:basicsol}, with $\sum_ju_j=0$ on a unitary node, in which
$\kappa^a(v,w)=\gamma_a\sum_jv_jw_j$, and we measure the holonomies by
$\|u\|\coloneqq\max_j|u_j|$, the maximum running over all the nodes. A weight
is then a vector of integers $\rho_j$ with $\sum_j|\rho_j|\leq2$, so that
$|\langle\rho,u\rangle|\leq2\,\|u\|$. Dividing \eqref{eq:logQoff} by $2\pi i\eta/\omega$ and
by the matrix $K$, which is diagonal in these coordinates, the BAEs near $u_\text{basic}$
become $F(\delta)=0$, with
\begin{equation}\label{eq:Fmap}
    F(\delta)\coloneqq\delta+\frac{\eta\,\omega}{2\pi i}\,K^{-1}\mathcal{R}(\delta)\ ,\qquad
    \mathcal{R}_j(\delta)\coloneqq\sum_I\sum_{\rho\in\mathcal{R}_I}\rho_j\,
    R\big(\langle\rho,u_\text{basic}+\delta\rangle+\Delta_I\big)\ ,
\end{equation}
where on a unitary node the average over the node is subtracted from the components of
$\mathcal{R}$. Its derivative $F'$ is the Jacobian of the BAEs divided by its constant
part, and $F(0)$ is $u_\text{basic}$ minus the result of a first Newton step. We restrict
$\delta$ to the ball
\begin{equation}\label{eq:domain}
    \|\delta\|<\frac{k_0}{16\pi}\ ,
\end{equation}
on which every argument $\langle\rho,u_\text{basic}+\delta\rangle+\Delta_I$ stays within a
quarter of its distance to the walls,\footnote{For $x=a+b\,\omega$ one has $|a|\leq|x|/s$.}
so that \eqref{eq:logQoff} holds, and each exponential in $R$ is at most
$y^\ell$ in absolute value, with $y\coloneqq e^{-3k_0/(4\varepsilon)}$; at $\delta=0$ it is at
most $z^\ell$, with $z\coloneqq e^{-k_0/\varepsilon}$. Finally, we count the weights that
involve a given coordinate, in units of the dual Coxeter number of its node, by
\begin{equation}\label{eq:mu}
    \mu\coloneqq\max_j\frac{1}{4\gamma_ah^\vee_a}\sum_I\sum_{\rho\in\mathcal{R}_I}|\rho_j|\,
    \sum_k|\rho_k|\ ,
\end{equation}
with $a$ the node of the coordinate $j$. It does not grow with $N$: $\mu\leq3$ for
$\mathcal{N}=4$ SYM with any classical gauge algebra, and $\mu\leq\frac52$ for Laufer's
theory.

Three estimates hold on the ball \eqref{eq:domain}, in the norm $\|\cdot\|$ and the operator
norm that it induces, with constants that do not depend on $N$. The number of weights that
involve a coordinate grows like $h^\vee$, as does the constant part $K$ of the Jacobian, and
the two cancel through $\mu$.
\begin{itemize}
\item \emph{The Jacobian varies slowly:}
\begin{equation}\label{eq:L}
    \big\|F'(\delta)-F'(\delta')\big\|\leq L\,\|\delta-\delta'\|\ ,\qquad
    L\coloneqq\frac{64\pi\mu}{\varepsilon}\,\frac{y}{(1-y)^3}\ .
\end{equation}
Indeed $|R''|\leq\frac{8\pi^2}{\varepsilon^2}\frac{y}{(1-y)^3}$ on the ball, and each row of
$F'(\delta)-F'(\delta')$ is a sum of such terms, weighted by $|\rho_j|(\sum_k|\rho_k|)^2$ and
by the prefactor $\varepsilon/(2\pi\gamma_ah^\vee_a)$; subtracting the average on a unitary node
at most doubles the norm.
\item \emph{The Jacobian at the basic solution is close to its constant part:}
\begin{equation}\label{eq:E0}
    \big\|F'(0)-1\big\|\leq\frac{16\,\mu\,z}{(1-z)^2}\ ,
\end{equation}
in the same way, with $|R'|\leq\frac{4\pi}{\varepsilon}\frac{z}{(1-z)^2}$ at $\delta=0$.
\item \emph{The basic solution is close to a solution:}
\begin{equation}\label{eq:F0}
    \big\|F(0)\big\|\leq\frac{\varepsilon}{2\pi}\,\frac{16\,\mu\,z}{(1-z)^2}\ ,\qquad
    \big\|F(0)\big\|\leq C_F\,\frac{\varepsilon}{N}\ .
\end{equation}
The first bound holds for any matter content, with $|R|\leq2z/(1-z)^2$ at $\delta=0$. The
second uses the cancellations of Step~3: at $u_\text{basic}$ the components of
$\mathcal{R}$ are the sums \eqref{eq:logQseed}, which are bounded independently of $N$,
while the prefactor $\varepsilon/(2\pi\gamma_ah^\vee_a)$ is of order $\varepsilon/N$. With
$n_\chi$ the number of chiral multiplets, $n_\text{bif}$ that of the bifundamentals, and
$r_\text{min}N$ and $r_\text{max}N$ the smallest and largest rank of a node,
\begin{equation}
    C_F=\frac{2}{\pi\,r_\text{min}}\,\frac{z}{(1-z)^2}
    \Big((3\sqrt3+4)\,n_\chi+6\,n_\text{bif}\,\frac{r_\text{max}}{r_\text{min}}\,
    z^{\,r_\text{min}N-1}\Big)
\end{equation}
for $N\geq2/r_\text{min}$, where the last term comes from the bifundamentals at the $m$
divisible by $P$. $C_F$ decreases with $N$, and it is nonperturbative in $\varepsilon$. For SYM with a $BC\!D$ gauge algebra only the first term is present; for
Laufer's theory only the second, so that $F(0)$ is exponentially small in $N$.
\end{itemize}

\noindent These estimates are the input of the Newton--Kantorovich theorem
\cite{Kantorovich:1948,Deuflhard:1979},\footnote{One of us (K.K.) came up with the idea of using the Newton--Kantorovich theorem. The argument and the proof of Proposition~\ref{prop:existence} were then formalized with the help of AI assistants (Claude Fable 5.2 and Claude Opus 5.5).} which we use in the following form. Let $F$ be
continuously differentiable on an open convex set $D$ containing $0$, let $F'(0)$ be
invertible with $\|F'(0)^{-1}\|\leq\kappa$, and let $\|F'(\delta)-F'(\delta')\|\leq
L\,\|\delta-\delta'\|$ on $D$. If
\begin{equation}\label{eq:NKcond}
    \kappa^2L\,\|F(0)\|\leq\frac12
\end{equation}
and $D$ contains the closed ball of radius $2\kappa\|F(0)\|$ around $0$, then $F$ has a zero
in that ball, the only one in $D$ within a distance $1/(\kappa L)$ of $0$, and Newton's method
started at $0$ converges to it.

The three estimates bound every quantity in \eqref{eq:NKcond} but one: the norm $\kappa$ of
the inverse of $F'(0)$. At small $\varepsilon$ this one is under control as well, since
$F'(0)$ is then close to the identity, by \eqref{eq:E0}, and can be inverted by its Neumann
series. Beyond small $\varepsilon$ the estimates do not reach it, and we assume what we need.
\begin{assumption}\label{ass:A}
The matrix $F'(0)$ is invertible, and $\|F'(0)^{-1}\|\leq\kappa_\infty$ for all $N$ large
enough, with a constant $\kappa_\infty$ that does not depend on $N$.
\end{assumption}

\begin{proposition}\label{prop:existence}
In the black hole region, the BAEs have a solution $\hat u=u_\text{basic}+\delta$, to which
Newton's method started at $u_\text{basic}$ converges, in the following two regimes.
\begin{enumerate}
\item[\emph{i)}] At small $\varepsilon$ and any $N$: if $\varepsilon\leq3k_0/16$ and
$16\,\mu\,y/(1-y)^2\leq\frac14$, then
\begin{equation}\label{eq:deltaprop}
    \|\delta\|\leq\frac{64\,\mu}{3\pi}\,\frac{\varepsilon\,e^{-k_0/\varepsilon}}{\big(1-e^{-k_0/\varepsilon}\big)^2}
    \qquad\text{and}\qquad
    \|\delta\|\leq\frac83\,C_F\,\frac{\varepsilon}{N}\ .
\end{equation}
\item[\emph{ii)}] At any $\varepsilon$ and large $N$, under assumption~\ref{ass:A}: for $N$
larger than $2/r_\text{min}$, $2\kappa_\infty^2\,\varepsilon L\,C_F$ and
$32\pi\kappa_\infty C_F\,\varepsilon/k_0$,
\begin{equation}\label{eq:largeNresult}
    \|\delta\|\leq2\,\kappa_\infty\,C_F\,\frac{\varepsilon}{N}\ .
\end{equation}
\end{enumerate}
In both cases $|\langle\rho,\delta\rangle|\leq2\|\delta\|$ for every weight and root.
\end{proposition}

\begin{proof}
In \emph{ii)}, take $\kappa=\kappa_\infty$ and the second bound of \eqref{eq:F0}: the two
conditions on $N$ are \eqref{eq:NKcond} and $2\kappa\|F(0)\|<k_0/(16\pi)$. In \emph{i)},
$16\mu y/(1-y)^2\leq\frac14$ bounds \eqref{eq:E0} by $\frac14$, so that $\kappa\leq\frac43$ by
the Neumann series. With the first bound of \eqref{eq:F0},
$\kappa^2L\|F(0)\|\leq\frac{32}{9}\big(16\mu y/(1-y)^2\big)^2/(1-y)<\frac12$, using $\mu>\frac12$,
which holds for $0<r_I<2$ by \eqref{eq:anomR}, so that $y<\frac{1}{32}$. Moreover
$2\kappa\|F(0)\|\leq\varepsilon/(3\pi)<k_0/(16\pi)$. The theorem gives a zero of $F$ within
$2\kappa\|F(0)\|$ of $0$, which is \eqref{eq:deltaprop} and \eqref{eq:largeNresult}.
\end{proof}

Part \emph{i)} holds uniformly in the rank, which appears nowhere in its conditions. Its
threshold on $\varepsilon$ is a fixed fraction of $k_0$, and far from optimal, since the
constants of the three estimates are crude. Above it, part \emph{ii)} takes over at large
$N$, at the price of assumption~\ref{ass:A}. The price is modest. The assumption concerns a
single explicit matrix, built from the basic solution alone, and for each $N$ it can fail
only at isolated values of $\omega$, where the true solution collides with another one. We
have checked it numerically for SYM, for the three series and on both sheets, at the
chemical potentials \eqref{eq:SYMsample}. As $N$ grows, $\|F'(0)^{-1}\|$ settles to a limit
common to the three series. The limit is close to one at small $\varepsilon$, as the Neumann
series predicts, and grows only slowly with $\varepsilon$: it is still of order one at the
largest $\varepsilon$ that we have considered, where the Neumann series no longer applies.

The proposition is also the recipe that we follow in section~\ref{sec:results}: Newton's
method, started at $u_\text{basic}$, converges to $\hat u$, and does so quadratically. What
it finds is the zero of $F$, which is unique on the branch of the logarithms on which
\eqref{eq:logQoff} vanishes. Other solutions of the BAEs may lie nearby, but on other
branches, where the left-hand side of \eqref{eq:logQoff} is a nonzero multiple of $2\pi i$.

In short, on the black hole sheet and in the black hole region, the basic solution misses the
BAEs only by the convergent series \eqref{eq:logQseed}, all of whose terms are
nonperturbative in $\varepsilon$, at the rate \eqref{eq:kappadef}; for $\su{N}$ nodes of
equal rank the series vanishes, and $u_\text{basic}$ is exact. A true solution lies next to
it, displaced by \eqref{eq:deltaseed}. It exists at every $N$ for $\varepsilon$ below a
threshold, and at any $\varepsilon$ for large $N$ under assumption~\ref{ass:A}
(proposition~\ref{prop:existence}). In both regimes its displacement is bounded by
$\varepsilon/N$ times a factor nonperturbative in $\varepsilon$, which is the input
\eqref{eq:deltabound} of section~\ref{sub:analytics3}.

\subsection{The large-\texorpdfstring{$N$}{N} Bethe Ansatz formula on the true solution}
\label{sub:analytics3}

Section~\ref{sub:seedproof} gave us a true solution of the BAEs next to the basic one,
\begin{equation}\label{eq:uhatdelta}
    \hat u=u_\text{basic}+\delta\ ,
\end{equation}
with $\delta$ nonperturbative in $\varepsilon$. We now evaluate its contribution to
the Bethe Ansatz formula \eqref{eq:index-finite},
\begin{equation}\label{eq:Iuhat}
    \mathcal{I}_{\hat u}\coloneqq\kappa_\alg\,\big|\mathcal{S}_\text{gauge}(\hat u)\big|\,
    \frac{\mathcal{Z}(\hat u)}{H(\hat u)}\ ,
\end{equation}
at large $N$ and fixed $\varepsilon$. We show two things. The first is that the term of
order $N^2$ in $\log\mathcal{I}_{\hat u}$ is the universal formula \eqref{eq:logIuniv},
with the trial central charge $a(\hat\Delta)$ of the theory. The second is that the
displacement $\delta$ does not contribute to this term: it only enters at order $N\log N$
at most, and with a coefficient nonperturbative in $\varepsilon$.

Two facts are behind this. On the basic solution, the weights of the matter fill the
interval $(-1,1)$ with a triangular density at large $N$, and the average of
$\log\tilde\Gamma$ with this density is a cubic polynomial. This is exact: the nonperturbative terms of $\log\tilde\Gamma$ oscillate, and they average to zero. It is
the continuous version of the sums over roots of unity of section~\ref{sub:seedproof}, and the reason why
the result holds at finite $\varepsilon$, with no expansion. As for the displacement, it is
smaller than the spacing between neighboring holonomies of $u_\text{basic}$ by a factor
$e^{-k_0/\varepsilon}$. It therefore changes each of the $\mathcal{O}(N^2)$ factors of
$\mathcal{Z}$ very little, and the total change stays below order $N^2$.

\subsubsection{Setting}

We keep the notation of section~\ref{sub:seedproof}, and we consider the following class of theories. The
gauge algebra is a sum of classical algebras, with all ranks proportional to $N$. \phantomsection\label{todo:fundB2}The
matter is in adjoint, bifundamental, or two-index symmetric and antisymmetric
representations, together with a number of fundamental flavors that does not grow with $N$,
which only contributes at subleading order. The chemical potentials are in the black hole region \eqref{eq:BHregion}.
Both $\mathcal{N}=4$ SYM with a classical gauge algebra and Laufer's theory are of this
kind.

We take the true solution \eqref{eq:uhatdelta} to obey
\begin{equation}\label{eq:deltabound}
    \big|\langle\rho,\delta\rangle\big|\leq c\,\frac{\varepsilon}{N}\,e^{-k_0/\varepsilon}
\end{equation}
for every weight $\rho$ of the matter and for every root, with $k_0$ the rate
\eqref{eq:k0} and $c$ independent of $N$. This is the size given by
\eqref{eq:deltaseed}, see \eqref{eq:deltalargeN}. Proposition~\ref{prop:existence} proves
it at every $N$ when $\varepsilon$ is below the threshold of its part \emph{i)}, and at any
$\varepsilon$ for $N$ large enough under assumption~\ref{ass:A}.

Finally, we use the trial R-charges of section~\ref{subsub:cardyformula},
\begin{equation}
    \hat\Delta_I=\frac{\Delta_I}{\omega-\eta/2}\ .
\end{equation}
The fermion of the chiral multiplet $I$ has trial R-charge $\hat\Delta_I-1$, and the
gaugini have R-charge one. Summing over all the fermions,
\begin{equation}\label{eq:trialtraces}
    \operatorname{Tr}\hat R^{\,n}\coloneqq\sum_I\dim\mathcal{R}_I\,\big(\hat\Delta_I-1\big)^n
    +\dim\alg\ ,\qquad
    a(\hat\Delta)=\frac{9}{32}\operatorname{Tr}\hat R^{\,3}
    -\frac{3}{32}\operatorname{Tr}\hat R\ .
\end{equation}

\subsubsection[Step 1: splitting \texorpdfstring{$\tilde{\Gamma}$}{the elliptic gamma function}]{Step 1: splitting \texorpdfstring{$\tilde{\boldsymbol{\Gamma}}$}{the elliptic gamma function}}

The elliptic gamma function splits in the same way as $\theta_0$ in
\eqref{eq:theta0exact}. For $x=a+b\,\omega$ with $a$ not an integer, let
\begin{equation}\label{eq:chidef}
    \chi(x)\coloneqq\{x\}_\omega-\omega-\frac12\ .
\end{equation}
Then
\begin{equation}\label{eq:gammaexact}
    \log\tilde\Gamma(x;\omega)\equiv-\frac{\pi i}{3\,\omega^2}
    \Big[\chi(x)^3-\frac{1+2\omega^2}{4}\,\chi(x)\Big]+R_\Gamma(x)\ .
\end{equation}
The cubic polynomial is the complete expansion of $\log\tilde\Gamma$ in the Cardy-like
limit, of which \eqref{eq:gammaexp} shows the first two terms. The identity says that the
error of this expansion is exactly $R_\Gamma(x)$. It follows from \eqref{eq:theta0exact}
and from
\begin{equation}
    \frac{\partial}{\partial x}\log\tilde\Gamma(x;\omega)
    =-\Big(\frac{\partial}{\partial x}+\frac{\partial}{\partial\omega}\Big)
    \log\theta_0(x;\omega)\ ,
\end{equation}
which one reads off the product formulae of the two functions.

We only need $R_\Gamma$ along a line $x=\Delta+\omega\,t$ with $t$ real. On such a line
$\chi(x)=\chi(\Delta)+\omega\,t$, and
\begin{equation}\label{eq:gammatail}
    R_\Gamma(\Delta+\omega\,t)=\sum_{\ell\geq1}\frac{1}{\ell\,(1-\tilde q^{\,\ell})}
    \bigg[\big(A_\ell-t\big)\,\tilde y^{\,\ell}\,e^{-2\pi i\ell\,t}
    -\big(A'_\ell+t\big)\Big(\frac{\tilde q}{\tilde y}\Big)^{\ell}e^{2\pi i\ell\,t}\bigg]\ ,
\end{equation}
where $\tilde y=e^{-2\pi i\{\Delta\}_\omega/\omega}$ as in \eqref{eq:yI}, and $A_\ell$,
$A'_\ell$ do not depend on $t$.\footnote{Explicitly,
$A_\ell=c_\ell-\big(\chi(\Delta)+\tfrac12\big)/\omega$ and
$A'_\ell=c_\ell+\big(\chi(\Delta)-\tfrac12\big)/\omega$, with
$c_\ell=\tfrac{i}{2\pi\ell}-\tfrac{\tilde q^{\,\ell}}{\omega\,(1-\tilde q^{\,\ell})}$.}
Two features of this formula matter below. Every term is nonperturbative in $\varepsilon$, by \eqref{eq:yIsize}. And every term is an exponential $e^{\pm2\pi i\ell\,t}$, with $\ell$ a
nonzero integer, times a polynomial of degree one in $t$.

\subsubsection{Step 2: \texorpdfstring{$\mathcal{Z}$}{Z} on the basic solution}

At $u_\text{basic}$ the arguments of the gamma functions in $\mathcal{Z}$ are
\begin{equation}
    \Delta_I+\omega\,t_\rho\quad\text{for the matter}\ ,\qquad
    \omega\,t_\alpha\quad\text{for the vector multiplets}\ ,
\end{equation}
with the numbers $t_\rho$ of \eqref{eq:trho}. For the theories at hand they lie in
$(-1,1)$, and at large $N$ they are distributed with a triangular density.

To see this, use the orthogonal coordinates of table~\ref{tab:basicsol}, in which
$u^i_\text{basic}=\omega\,x_i$. For $A_{N-1}$ the $x_i$ are $N$ equally spaced points in
$(-\tfrac12,\tfrac12)$, and the roots correspond to their differences. For $B_N$, $C_N$ and
$D_N$ consider the $2N$ points $\pm x_i$: they are equally spaced in $[-\tfrac12,\tfrac12]$,
and each root $\pm e_i\pm e_j$ corresponds to the difference of two of them, while the roots
$\pm e_i$ of $B_N$ and $\pm2e_i$ of $C_N$ are only $\mathcal{O}(N)$ in number. The weights of
a bifundamental correspond to the differences between the points of two nodes, whose ranks
need not be equal, and those of a two-index symmetric or antisymmetric representation are of
the same kind. Now, the difference of two points uniformly distributed on a segment of unit
length has the triangular distribution on $[-1,1]$. Hence, for a smooth function $f$,
\begin{equation}\label{eq:weightsum}
    \sum_{\rho\in\mathcal{R}_I}f(t_\rho)
    =\dim\mathcal{R}_I\int_{-1}^{1}\big(1-|t|\big)\,f(t)\,dt+\mathcal{O}(N)\ .
\end{equation}

We need the average of \eqref{eq:gammaexact} with this density. It takes four elementary
integrals. The first two are
\begin{equation}
    \int_{-1}^{1}\big(1-|t|\big)\,dt=1\ ,\qquad
    \int_{-1}^{1}\big(1-|t|\big)\,t^2\,dt=\frac16\ ,
\end{equation}
and they turn the cubic polynomial of \eqref{eq:gammaexact} into another one. The other
two are, for every nonzero integer $\ell$,
\begin{equation}\label{eq:trianglezero}
    \int_{-1}^{1}\big(1-|t|\big)\,e^{2\pi i\ell\,t}\,dt=0\ ,\qquad
    \int_{-1}^{1}\big(1-|t|\big)\,t\,e^{2\pi i\ell\,t}\,dt=0\ ,
\end{equation}
and they remove $R_\Gamma$ altogether. Hence, exactly,
\begin{equation}\label{eq:gammaaverage}
    \int_{-1}^{1}\big(1-|t|\big)\,\log\tilde\Gamma(\Delta+\omega\,t;\omega)\,dt
    =-\frac{\pi i}{3\,\omega^2}\Big[\chi(\Delta)^3-\frac14\,\chi(\Delta)\Big]\ .
\end{equation}
Since $\chi^3-\tfrac14\chi=\mathrm{B}_3(\chi+\tfrac12)$, with $\mathrm{B}_3(x)\coloneqq x (x-\tfrac{1}{2})(x-1)$ a Bernoulli
polynomial (satisfying $\mathrm{B}_3(x)=-\mathrm{B}_3(1-x)$), the right-hand side is
$-\tfrac{\pi i}{3\omega^2}\,\mathrm{B}_3\big(\{\Delta\}_\omega-\omega\big)$. This is the
large-$N$ building block of \cite{Benini:2018ywd,Benini:2020gjh}, obtained here without
reference to the gauge algebra, and with the reason why it is a polynomial.

In the black hole region the variable $\chi$ has a simple meaning. There
$\{\Delta_I\}_\omega=\Delta_I+\tfrac{1+\eta}{2}$, so that
\begin{equation}\label{eq:chiI}
    \chi(\Delta_I)=\Delta_I-\Big(\omega-\frac\eta2\Big)
    =\Big(\omega-\frac\eta2\Big)\big(\hat\Delta_I-1\big)\ ,
\end{equation}
which is $\omega-\eta/2$ times the trial R-charge of the fermion.

The vector multiplets fit the same pattern. Their arguments have $\Delta=0$, where
\eqref{eq:gammaexact} does not apply, and we use the limit of \eqref{eq:gammaaverage} as
$\Delta\to0$ from either side. There $\chi\to-\omega-\tfrac12$ from the right and
$\chi\to-\omega+\tfrac12$ from the left, and the two limits of \eqref{eq:gammaaverage} differ
by $\pi i$. Since the number of roots is even, the choice does not matter. One of the two
has $\chi=-(\omega-\eta/2)$. Since the
right-hand side of \eqref{eq:gammaaverage} is odd in $\chi$, and the vector multiplets sit
in the denominator of $\mathcal{Z}$, they contribute as chiral multiplets with
\begin{equation}
    \chi=\omega-\frac\eta2\ ,
\end{equation}
i.e., as fermions of R-charge one, the gaugini. The price is a larger error,
$\mathcal{O}(N\log N)$ in place of $\mathcal{O}(N)$, because $\log\tilde\Gamma(\omega\,t)$
has logarithmic singularities at $t=0$ and $t=-1$.

Adding up all the multiplets with \eqref{eq:weightsum}, \eqref{eq:gammaaverage} and
\eqref{eq:trialtraces},
\begin{equation}\label{eq:logZtraces}
    \log\mathcal{Z}(u_\text{basic})\equiv-\frac{\pi i}{3\,\omega^2}
    \bigg[\Big(\omega-\frac\eta2\Big)^3\operatorname{Tr}\hat R^{\,3}
    -\frac14\Big(\omega-\frac\eta2\Big)\operatorname{Tr}\hat R\,\bigg]
    +\mathcal{O}(N\log N)\ .
\end{equation}
The cubic trace is of order $N^2$. The linear one is only of order $N$. Indeed, for the
representations at hand
\begin{equation}
    \dim\mathcal{R}_I=\sum_a\frac{\dim\alg_a}{2h^\vee_a}\,\mathcal{T}_a(\mathcal{R}_I)
    +\mathcal{O}(N)\ ,
\end{equation}
which is exact for the adjoint, and for a bifundamental of ranks $N_a$ and $N_b$ reads
$N_aN_b=\tfrac12N_a\cdot N_b+\tfrac12N_b\cdot N_a$. Then
\begin{equation}\label{eq:TrRsmall}
    \operatorname{Tr}\hat R=\sum_a\frac{\dim\alg_a}{2h^\vee_a}
    \bigg[\sum_I\mathcal{T}_a(\mathcal{R}_I)\big(\hat\Delta_I-1\big)+2h^\vee_a\bigg]
    +\mathcal{O}(N)=\mathcal{O}(N)\ ,
\end{equation}
because the bracket vanishes by \eqref{eq:anomflavor} and \eqref{eq:anomR}. Thus
$a(\hat\Delta)=\tfrac{9}{32}\operatorname{Tr}\hat R^{\,3}+\mathcal{O}(N)$, and
\eqref{eq:logZtraces} becomes
\begin{equation}\label{eq:logZbasic}
    \log\mathcal{Z}(u_\text{basic})\equiv-\frac{4\pi i\,a(\hat\Delta)}{27}\,
    \frac{(2\omega-\eta)^3}{\omega^2}+\mathcal{O}(N\log N)\ .
\end{equation}

\subsubsection{Step 3: from the basic solution to the true one}

Moving from $u_\text{basic}$ to $\hat u$ shifts the argument of each gamma function by
$\langle\rho,\delta\rangle$. We bound the effect on the matter and on the vector multiplets
separately.

\begin{itemize}
\item \emph{Matter.} On the segments $\Delta_I+\omega\,t$ the derivative of $\log\tilde\Gamma$ is
bounded by a constant $M$, which depends on $\varepsilon$ and on the $\Delta_I$ but not on
$N$. Each of the $\mathcal{O}(N^2)$ factors then changes by at most
$M\,|\langle\rho,\delta\rangle|$, and by \eqref{eq:deltabound} the total change is
\begin{equation}
    \mathcal{O}(N^2)\cdot \mathcal{O}\Big(\frac{e^{-k_0/\varepsilon}}{N}\Big)
    =\mathcal{O}\big(N\,e^{-k_0/\varepsilon}\big)\ .
\end{equation}

\item \emph{Vector multiplets.} Here the derivative is not bounded: the segment $\omega\,t$ passes
through the simple pole of $\tilde\Gamma$ at $x=0$ and ends at its double pole at
$x=-\omega$. Away from the two poles the derivative is bounded as before, so that for
$-1<t<1$
\begin{equation}\label{eq:gammapoles}
    \left|\frac{\partial}{\partial x}\log\tilde\Gamma(\omega\,t;\omega)\right|
    \leq\frac1\varepsilon\left(\frac{1}{|t|}+\frac{2}{1+t}\right)+M'\ .
\end{equation}
On each node, the roots closest to the poles have $|t_\alpha|=1/h^\vee$ and
$1+t_\alpha=1/h^\vee$. Their
arguments are thus at a distance $\varepsilon/h^\vee$ from the poles, which is the spacing
between neighboring holonomies of $u_\text{basic}$. By \eqref{eq:deltabound} the
displacement is smaller than this spacing by a factor of order $e^{-k_0/\varepsilon}$,
for every $N$. No argument comes close to a pole, and each factor changes by at most
$|\langle\alpha,\delta\rangle|$ times the bound \eqref{eq:gammapoles}. With the triangular
density,
\begin{equation}
    \sum_{\alpha}\frac{1}{|t_\alpha|}=\mathcal{O}(N^2\log N)\ ,\qquad
    \sum_{\alpha}\frac{1}{1+t_\alpha}=\mathcal{O}(N^2)\ ,
\end{equation}
so that the total change is of order $N\log N\,e^{-k_0/\varepsilon}$.
\end{itemize}

Altogether,
\begin{equation}\label{eq:Zshift}
    \big|\log\mathcal{Z}(\hat u)-\log\mathcal{Z}(u_\text{basic})\big|
    \leq C\,N\log N\,e^{-k_0/\varepsilon}\ ,
\end{equation}
with $C$ independent of $N$.

\subsubsection{Step 4: the Jacobian and the prefactors}

Differentiating \eqref{eq:logQexact} as in \eqref{eq:Jseed}, but keeping the remainder,
\begin{equation}
    \frac{1}{2\pi i}\frac{\partial\log Q_i}{\partial u^j}
    =\frac{\eta}{\omega}\,\big(K_{ij}+E_{ij}\big)\ ,\qquad
    E_{ij}\coloneqq\frac{\eta\,\omega}{2\pi i}\sum_I\sum_{\rho\in\mathcal{R}_I}
    \rho_i\,\rho_j\,R'\big(\langle\rho,\hat u\rangle+\Delta_I\big)\ ,
\end{equation}
with $R'$ the derivative of \eqref{eq:theta0tail}. Therefore
\begin{equation}\label{eq:logH}
    \log H(\hat u)\equiv\rk\alg\,\log\frac{\eta}{\omega}+\log\det K
    +\log\det\big(1+K^{-1}E\big)\ .
\end{equation}
The first two terms are explicit, and of order $N$ and $N\log N$ respectively: $K$ is
$h^\vee_a$ times the matrix of $\kappa^a$ on each node.

The third term is nonperturbative in $\varepsilon$. Each $\omega R'$ is at most of order
$e^{-k_0/\varepsilon}$. By the Cauchy--Schwarz inequality and \eqref{eq:Tkappa}, $E$ is
then bounded by $K$: for all $v$ and $w$ in the Cartan subalgebra,
\begin{equation}
    \left|\sum_{i,j}E_{ij}\,v^iw^j\right|\leq C'\,e^{-k_0/\varepsilon}\,
    \left(\sum_{i,j}K_{ij}\,\bar v^iv^j\right)^{1/2}\left(\sum_{i,j}K_{ij}\,\bar w^iw^j\right)^{1/2}\ ,
\end{equation}
with $C'$ independent of $N$, since $\sum_I\mathcal{T}_a(\mathcal{R}_I)$ is of order
$h^\vee_a$. The eigenvalues of $K^{-1}E$ are then at most $C'e^{-k_0/\varepsilon}$ in
modulus. There are $\rk\alg$ of them, so that
\begin{equation}\label{eq:logdetE}
    \big|\log\det\big(1+K^{-1}E\big)\big|\leq C''\,N\,e^{-k_0/\varepsilon}\ .
\end{equation}

The two prefactors are simpler. The constant $\kappa_\alg$ is $(q;q)_\infty^{2\rk\alg}$
divided by the order of the Weyl group \cite{Fazzi:2026fao}, and the orbit of
$\hat u$ under \eqref{eq:Sgauge} has at most $|Z_\text{mat}(G)|^2\,|\mathcal{W}_\alg|$
elements. The order of the Weyl group thus drops out of their product, up to the
stabilizer of $\hat u$, and what remains is the multiplicity of section~\ref{sub:GammaZ}.
Since $\log|\mathcal{W}_\alg|$ is of order $N\log N$,
\begin{equation}\label{eq:prefactors}
    \log H(\hat u)\ ,\quad\log\kappa_\alg\ ,\quad
    \log\big|\mathcal{S}_\text{gauge}(\hat u)\big|\quad=\quad\mathcal{O}(N\log N)\ .
\end{equation}

\subsubsection{Result}

Putting \eqref{eq:logZbasic}, \eqref{eq:Zshift} and \eqref{eq:prefactors} together,
\begin{equation}\label{eq:logIuhat}
    \boxed{\ \log\mathcal{I}_{\hat u}\equiv-\frac{4\pi i\,a(\hat\Delta)}{27}\,
    \frac{(2\omega-\eta)^3}{\omega^2}+\mathcal{O}(N\log N)\ }
\end{equation}
at large $N$ and fixed $\varepsilon$. This is \eqref{eq:logIuniv}. The displacement
$\delta$ enters the error term only, through \eqref{eq:Zshift} and \eqref{eq:logdetE}. As
$\varepsilon\to0$ the right-hand side goes like $a(\hat\Delta)/\omega^2$, and its Laurent
part is the Cardy-like limit \eqref{eq:logILaurent}.

\subsubsection{At finite \texorpdfstring{$N$}{N}}

The triangular density is not needed for the polynomial part of the matter contribution,
which can be summed exactly at any rank. The cubic polynomial of \eqref{eq:gammaexact},
evaluated at $\chi(\Delta_I)+\omega\,t_\rho$ and summed over the weights, involves only the
first three power sums of the $t_\rho$. The first vanishes by \eqref{eq:anomzero}. The second
follows from \eqref{eq:Tkappa} and from the strange formula of Freudenthal and de Vries,
$\langle\rho_\mathcal{W},\rho_\mathcal{W}\rangle=\tfrac{1}{12}\,h^\vee\dim\alg$:
\begin{equation}\label{eq:strange}
    \sum_{\rho\in\mathcal{R}_I}t_\rho^{\,2}
    =\sum_a\mathcal{T}_a(\mathcal{R}_I)\,\frac{\dim\alg_a}{12\,h^\vee_a}\ .
\end{equation}
For the adjoint the right-hand side is $\tfrac16\dim\alg$, which is the finite-$N$ version
of the second integral above. The third power sum drops out of the sum over the multiplets,
by \eqref{eq:anomgauge}. Using \eqref{eq:anomflavor} and \eqref{eq:anomR} as in
\eqref{eq:TrRsmall}, but without discarding anything, the polynomial part of
$\log\mathcal{Z}(u_\text{basic})$, with the vector multiplets counted as gaugini as above, is
\begin{equation}\label{eq:finiteNtraces}
    -\frac{\pi i}{3\,\omega^2}\,\Big(\omega-\frac\eta2\Big)
    \bigg[\Big(\omega-\frac\eta2\Big)^2\operatorname{Tr}\hat R^{\,3}
    -\Big(\frac14+\frac{\omega^2}{2}\Big)\operatorname{Tr}\hat R\,\bigg]\ ,
\end{equation}
now with the exact traces \eqref{eq:trialtraces}. In terms of the trial central charges
$a=\tfrac{9}{32}\operatorname{Tr}\hat R^{\,3}-\tfrac{3}{32}\operatorname{Tr}\hat R$ and
$c=\tfrac{9}{32}\operatorname{Tr}\hat R^{\,3}-\tfrac{5}{32}\operatorname{Tr}\hat R$, this is
\begin{equation}\label{eq:finiteNac}
    -\frac{2\pi i\,(2\omega-\eta)}{27\,\omega^2}
    \Big[(2\omega-\eta)^2\,(5a-3c)-9\,(1+2\omega^2)\,(a-c)\Big]\ .
\end{equation}
Its Laurent part in $\omega$ is the Cardy-like formula \eqref{eq:ABCDcardy}, with both of its
terms; the difference is $\omega$ times a constant.

For the matter this is a proof: by \eqref{eq:gammatail}, what the matter contributes to
$\log\mathcal{Z}(u_\text{basic})$ beyond the polynomial is a combination of sums over roots of
unity with coefficients nonperturbative in $\varepsilon$. For the vector multiplets it is not, since
\eqref{eq:gammaexact} does not apply to them. Numerically, however, in the two examples of
section~\ref{sec:results} the vector multiplets, the Jacobian and $\kappa_\alg$ combine so
that
\begin{equation}\label{eq:sharp}
    \log\mathcal{I}_{\hat u}\equiv-\frac{2\pi i\,(2\omega-\eta)}{27\,\omega^2}
    \Big[(2\omega-\eta)^2\,(5a-3c)-9\,(1+2\omega^2)\,(a-c)\Big]+\log\Gamma_Z+\ldots\ ,
\end{equation}
with no term of order $N\log N$ or $N$, and dots that are nonperturbative in $\varepsilon$ and do not grow with $N$. Here $\Gamma_Z$ is the number \eqref{eq:GammaZ}. The terms of order $N\log N$ in \eqref{eq:logZtraces} and in \eqref{eq:logH} must then
cancel against each other. The Laurent part of \eqref{eq:sharp} is the Cardy-like formula \eqref{eq:ABCDcardy} of \cite{Amariti:2021ubd}, and
the term of order $\omega$ is the one of \cite{Cassani:2021fyv,ArabiArdehali:2021nsx}; here
the whole expression is the contribution of one solution of the BAEs. For $\su{N}$ SYM all of this is proven: there $\mathcal{Z}$ and $H$ have been computed
exactly on the basic solution \cite{Mamroud:2022msu}, the cancellation is explicit, and the
dots are known in closed form, \eqref{eq:mamroud}. That computation uses the fact that the
holonomies are equally spaced along a full period, and the cyclic symmetry that follows;
neither is available in general. Beyond $\su{N}$ SYM, \eqref{eq:sharp} is a conjecture. A
proof would start from the exact value of the product over the roots,
$\prod_\alpha\tilde\Gamma(\omega\,t_\alpha;\omega)^{-1}$, on the basic solution.

\subsection{Summary}
\label{sub:basicsummary}

The three results of section~\ref{sec:basic}, listed in table~\ref{tab:claims}, rest on
statements of three kinds, which we collect here.

Between two walls, the logarithm of a Bethe operator is an affine function of the
holonomies plus a convergent series of terms nonperturbative in $\varepsilon$,
\eqref{eq:logQexact}. On the black hole sheet, and in the black hole region, anomaly
cancellation makes the affine part vanish at $u_\text{basic}$, for any $\mathcal{N}=1$ gauge
theory, and what remains is the series \eqref{eq:logQseed}. Its coefficients are finite sums
over roots of unity, \eqref{eq:Ssum}, which decide the rate \eqref{eq:kappadef}. For
$\su{N}$ nodes of equal rank, with adjoint and bifundamental matter, they all vanish, and
$u_\text{basic}$ solves the BAEs exactly. The elliptic gamma function splits in the same
way, \eqref{eq:gammaexact}, and against the triangular density of the weights on
$u_\text{basic}$ its nonperturbative part averages to zero, \eqref{eq:gammaaverage}. This
gives $\mathcal{Z}$ on the basic solution at large $N$, \eqref{eq:logZbasic}, with the trial
central charge of the theory, up to terms of order $N\log N$. At finite $N$ the polynomial
part of the matter contribution can be summed exactly, and with the vector multiplets counted
as gaugini it gives \eqref{eq:finiteNac}, whose Laurent part is the Cardy-like formula
\eqref{eq:ABCDcardy}.

A true solution lies next to $u_\text{basic}$, displaced by \eqref{eq:deltaseed}.
Proposition~\ref{prop:existence} proves that it exists, by the Newton--Kantorovich theorem and
three estimates that are uniform in the rank: at every $N$ for $\varepsilon$ below a
threshold, and at any $\varepsilon$ for large $N$ under assumption~\ref{ass:A}. On this
solution the displacement, the Jacobian and the prefactors enter the Bethe Ansatz formula
only through the error term, at order $N\log N$ at most, \eqref{eq:Zshift},
\eqref{eq:logdetE} and \eqref{eq:prefactors}. Hence \eqref{eq:logIuhat}: at large $N$ the
contribution of the true solution is the entropy function. The factor $1/N$ in the
displacement, \eqref{eq:deltabound}, is what makes this hold at finite $\varepsilon$, and not
only in the Cardy-like limit. The bounds are not saturated in our examples: the change
\eqref{eq:Zshift} grows only linearly with $N$ for the $BC\!D$ series of SYM, and decreases
exponentially with $N$ for Laufer's theory (figure~\ref{fig:seedtrue}), while the left-hand
side of \eqref{eq:logdetE} does not grow with $N$ in either.

Three statements are not proved. The first is assumption~\ref{ass:A}, a bound uniform in $N$
on the inverse of one explicit matrix, needed only above the threshold of
proposition~\ref{prop:existence}. We have checked it numerically for SYM, and we find the
true solution numerically at every $\varepsilon$ that we have tried. The second is the
finite-$N$ formula \eqref{eq:sharp} beyond the matter, that is, the contribution of the
vector multiplets and of the Jacobian. It is a theorem for $\su{N}$ SYM
\cite{Mamroud:2022msu}, and it holds numerically in our two examples. The third is the
dominance of the true solution, together with its images under $\mathcal{S}_\text{gauge}$, in
the sum \eqref{eq:index-finite}. This is the assumption of section~\ref{sec:basic}, and
nothing in this appendix bears on it.

\section{Contributions of solutions and of saddles}
\label{app:contributions}

This appendix compares, in the Cardy-like limit, the contribution of a solution of the BAEs
to the Bethe Ansatz formula \eqref{eq:index-finite} with that of its image under the
Bethe--Cardy map to the steepest-descent evaluation \eqref{eq:cardysum}. The solution and the
saddle lie off the walls, and the Hessian $\mathcal{H}^{(0)}$ is invertible
(section~\ref{sub:walls}). We use the notation of sections~\ref{sub:cardyexp}
and~\ref{sub:finitediff}, and we include the constant $\kappa_\alg$ in the effective action,
as in \eqref{eq:matrixmodel}.

Throughout, $\simeq$ is at leading order in $\varepsilon$: two
contributions related by it have a ratio that tends to one as $\varepsilon\to0$, so that
in the action, which sits in an exponent, it drops only terms that vanish in that limit.

\subsection{Contribution of a BAE solution}
\label{subsub:bethecontrib}

The contribution of an isolated solution to \eqref{eq:index-finite} is $\mathcal{Z}/H$, up to
the size of its orbit. By \eqref{eq:logQ}, the Jacobian $H$ is controlled at leading order
by the Hessian \eqref{eq:hessian}: $\partial_j\log Q_i\simeq-\mathcal{H}^{(0)}_{ij}/\omega$, so
that
\begin{equation}\label{eq:Jacleading}
    \frac{1}{H}\simeq\frac{(-2\pi i\,\omega)^{\rk\alg}}{\det\mathcal{H}^{(0)}}\ .
\end{equation}
It affects only the power-like prefactor, not the exponential. For the action, we
substitute \eqref{eq:uexp} into \eqref{eq:Sexp}. The leading condition \eqref{eq:cardyLO}
removes $u^{(1)}$ from the terms of order $\omega^{-2}$ and $\omega^{-1}$, and $u^{(2)}$ from
the term of order $\omega^0$, so that
\begin{equation}\label{eq:Sbethe}
    S(\hat u;\omega)\simeq
    \frac{S_{-2}(u^{(0)})}{\omega^2}
    +\frac{S_{-1}(u^{(0)})}{\omega}+S_0(u^{(0)})
    +\sum_iu^{(1)}_i\,\partial_iS_{-1}(u^{(0)})
    +\tfrac12\sum_{i,j}u^{(1)}_iu^{(1)}_j\,\mathcal{H}^{(0)}_{ij}\ .
\end{equation}
Inserting \eqref{eq:BAEOrd1},
\begin{equation}\label{eq:BAEIndexExpansion}
    \frac{\mathcal{Z}(\hat u)}{H(\hat u)}\simeq
    \frac{(-2\pi i\,\omega)^{\rk\alg}}{\det\mathcal{H}^{(0)}}\,
    \exp\left[\frac{S_{-2}(u^{(0)})}{\omega^2}
    +\frac{S_{-1}(u^{(0)})}{\omega}+S_0(u^{(0)})
    +\tfrac12\sum_{i,j}(\mathcal{H}^{(0)})^{-1}_{ij}\,V^-_iV^+_j\right]\ ,
\end{equation}
with
\begin{equation}
    V^\pm_i\coloneqq2\pi i\,w_i\pm\partial_iS_{-1}(u^{(0)})+\tfrac12\,\partial_i^2S_{-2}(u^{(0)})\ .
\end{equation}

\subsection{Contribution of a Cardy saddle}
\label{subsub:cardycontrib}

Steepest descent gives, for each saddle $\hat u$,
\begin{equation}\label{eq:steepest}
    \mathcal{I}_{\mathrm{Cardy}}(\hat u)\simeq
    \sqrt{\frac{(2\pi)^{\rk\alg}}{\det\big(-\mathcal{H}(\hat u)\big)}}\;
    e^{S(\hat u;\,\omega)}\ ,
\end{equation}
with $\mathcal{H}_{ij}=\partial_i\partial_jS$ the full Hessian. In the action, the leading
condition again removes $u^{(1)}$ from the terms of order $\omega^{-2}$ and $\omega^{-1}$, and
$u^{(2)}$ from the term of order $\omega^0$. Using \eqref{eq:CardyOrd1}, the linear and
quadratic corrections combine into a single term,
\begin{equation}\label{eq:Scardy}
    S(\hat u;\omega)\simeq\frac{S_{-2}(u^{(0)})}{\omega^2}
    +\frac{S_{-1}(u^{(0)})}{\omega}+S_0(u^{(0)})
    -\tfrac12\sum_{i,j}\partial_iS_{-1}(u^{(0)})\,
      (\mathcal{H}^{(0)})^{-1}_{ij}\,\partial_jS_{-1}(u^{(0)})\ .
\end{equation}
The Hessian at the saddle is $\mathcal{H}\simeq\mathcal{H}^{(0)}/\omega^2$, so that
\begin{equation}\label{eq:CardyIndexExpansion}
\begin{split}
    \mathcal{I}_{\mathrm{Cardy}}(\hat{u})\simeq{}&
    \omega^{\rk\alg}
    \sqrt{\frac{(2\pi)^{\rk\alg}}{\det(-\mathcal{H}^{(0)})}}\,
    \exp\bigg[\frac{S_{-2}(u^{(0)})}{\omega^2}
    +\frac{S_{-1}(u^{(0)})}{\omega}+S_0(u^{(0)})\ +\\
    &-\frac12\sum_{i,j}\partial_iS_{-1}(u^{(0)})\,
      (\mathcal{H}^{(0)})^{-1}_{ij}\,\partial_jS_{-1}(u^{(0)})\bigg]\ .
\end{split}
\end{equation}

\subsection{Comparison}

A solution and its image under the Bethe--Cardy map agree in the exponential factor \eqref{eq:samegrowth} and in the
power $\varepsilon^{\rk\alg}$. They differ in the terms of order one in the exponent, through
the branch integers and the finite-difference correction $\tfrac12\partial_i^2S_{-2}$, and in
the prefactor, which is $1/\det\mathcal{H}^{(0)}$ for the solution and its square root for the
saddle.

Both evaluations compute the same index, so that their asymptotic expansions in
$\varepsilon$ agree. This constrains the dominant terms only: the contributions of the other
saddles and solutions are exponentially smaller, beyond all orders of that expansion. Nor
does it require the two to agree contribution by contribution. Since all the solutions in the
fiber over a saddle share its exponential factor, the natural unit of comparison is the
fiber. Its sum over the branch integers $w_i$ is a Gaussian sum, which a Poisson resummation
turns into a Gaussian integral, as in \eqref{eq:CardyIndexExpansion}. We have not carried
this out. A complete comparison would also have to include the solutions of
section~\ref{sub:walls}, whose counterparts on the Cardy side are residues at poles crossed
by the contour.

\section{Cardy saddles of SYM}
\label{app:cardysaddlesSYM}
\label{sub:generalized}

This appendix collects the saddles of the Cardy-like limit of $\mathcal{N}=4$ SYM with
$\alg$ of classical type that are known in the literature (section~\ref{sub:knownsaddles}),
follows to that limit all the solutions of the BAEs at rank two
(section~\ref{sub:cardyrank2}), and every class of solutions at ranks up to four, and for $A_5$ and $D_5$
(section~\ref{sub:higherranks}). The main text only uses the saddle at the origin. Along the
way we meet the solutions on a wall and the degenerate saddles of section~\ref{sub:walls} and ordinary saddles whose position depends on $\Delta_I$.

We use the orthogonal basis, in which the weights of the vector representation are
$\pm e_i$ (and $e_i$ for $\alg=\su{N}$, with $\sum_iu^i=0$). It is a basis of $L$ for
$G=\SU(N)$, $\SO(2N+1)$, $\USp(2N)$ and $\SO(2N)$, respectively. All matter being adjoint,
$Z_\text{mat}(G)$ is the center of $G$, and its factor $Z_\text{mat}(G)_1$ in
\eqref{eq:Sgauge} acts by a common shift of the holonomies,
\begin{equation}\label{eq:centershifts}
    u^i\mapsto u^i+\tfrac1N\quad(A_{N-1})\ ,\qquad
    u^i\mapsto u^i+\tfrac12\quad(C_N,\,D_N)\ ,
\end{equation}
and trivially for $B_N$.
Of the factors of $\mathcal{S}_\text{gauge}$, only $Z_\text{mat}(G)_1$ and the Weyl group
survive the Cardy-like limit (appendix~\ref{sub:BAformula}). Saddles related by them are a
single orbit, counted once, with its multiplicity (section~\ref{sub:GammaZ}).

We write $\mathcal{N}=4$ SYM as an $\mathcal{N}=1$ theory with three adjoint chirals
$X_I$, $I=1,2,3$, and superpotential $W=\operatorname{Tr}X_1[X_2,X_3]$. The effective action of
\eqref{eq:matrixmodel} is then
\begin{equation}\label{eq:Seff}
\begin{split}
    S(u;\Delta_I,\omega)={}&\sum_{I=1}^3\bigg[\sum_{\alpha\in\Phi}
      \log\tilde\Gamma\big(\langle\alpha,u\rangle+\Delta_I;\omega\big)
      +\rk\alg\,\log\tilde\Gamma(\Delta_I;\omega)\bigg]+\\
    &+\sum_{\alpha\in\Phi}\log\theta_0\big(\langle\alpha,u\rangle;\omega\big)
      +2\rk\alg\,\log(q;q)_\infty\ ,
\end{split}
\end{equation}
and the Cardy equations \eqref{eq:cardy} read
\begin{equation}\label{eq:cardygen}
    \partial_iS=\sum_{\alpha\in\Phi}\alpha_i\left[
      \sum_{I=1}^3\tilde\Gamma'\big(\langle\alpha,u\rangle+\Delta_I;\omega\big)
      +\theta_0'\big(\langle\alpha,u\rangle;\omega\big)\right]=0\ ,
\end{equation}
with $f'(x)\coloneqq\partial_x\log f(x;\omega)$.

The Cardy literature solves \eqref{eq:cardygen} with the asymptotic expansions
\begin{subequations}\label{eq:gammaexp}
\begin{align}
    \log\tilde\Gamma(x;\omega) &= -\frac{i\pi}{3\omega^2}\,\mathrm{B}_3\big(\{x\}_\omega\big)
      + \frac{i\pi}{\omega}\,\mathrm{B}_2\big(\{x\}_\omega\big) + \mathcal{O}(1)\ , \\
    \log\theta_0(x;\omega) &= -\frac{i\pi}{\omega}\,\mathrm{B}_2\big(\{x\}_\omega\big)
      + i\pi\,\mathrm{B}_1\big(\{x\}_\omega\big) + \mathcal{O}(\varepsilon)\ ,
\end{align}
\end{subequations}
with $\mathrm{B}_n$ the Bernoulli polynomials and, for $x=a+b\,\omega$ with $a,b$ real,
$\{x\}_\omega\coloneqq a-\lfloor a\rfloor+b\,\omega$. Their derivatives,
\begin{subequations}\label{eq:gammaexpder}
\begin{align}
    \tilde\Gamma'(x;\omega) &= -\frac{i\pi}{\omega^2}\,\mathrm{B}_2\big(\{x\}_\omega\big)
      + \frac{2i\pi}{\omega}\,\mathrm{B}_1\big(\{x\}_\omega\big) + \mathcal{O}(1)\ , \\
    \theta_0'(x;\omega) &= -\frac{2i\pi}{\omega}\,\mathrm{B}_1\big(\{x\}_\omega\big)
      + i\pi + \mathcal{O}(\varepsilon)\ ,
\end{align}
\end{subequations}
turn \eqref{eq:cardygen} into polynomial equations. These expansions hold as long as the
coordinate $a$ of the argument stays away from the integers. For the matter, this is the
condition of being off the walls of section~\ref{sub:walls}.\footnote{A configuration at a
distance of order $\varepsilon$ from a wall appears for $A_1$ in
\cite[App.~C.2.1, case~2]{ArabiArdehali:2019orz}, as a solution of the BAEs truncated to their
leading terms. It is not the limit of one of the solutions of Hong and Liu, none of which
ends on a wall. \phantomsection\label{todo:nonreduced}It may be the limit of a solution in a nonreduced presentation
(footnote~\ref{fn:nonreduced}). A different failure of the standard expansion, at rational values of the
angular chemical potentials rather than at lattice values of the argument, is analyzed in
\cite{Jejjala:2021hlt}.} For the vector multiplet, the condition fails wherever a root
vanishes at $u^{(0)}$, e.g., at the origin, for every $\alg$. There $\theta_0$ has an
expansion of a different form,\footnote{For $0<b<1$,
$\log\theta_0(b\,\omega;\omega)=-\frac{i\pi}{6\omega}+\log(2\sin\pi b)+\mathcal{O}(\varepsilon)$
\cite{Felder:1999vf}.}
which leaves the Cardy equations of order $\varepsilon^{-2}$ unchanged and modifies those of
order $\varepsilon^{-1}$. The BAEs are not affected: in the Bethe operators
\eqref{eq:BAopstheta} the vector multiplet contributes a sign, and the BAEs involve only the
arguments $\langle\alpha,u\rangle+\Delta_I$ of the matter.

This is independent of a second feature of rank two, on the Bethe Ansatz side. For $A_2$
and $D_2$ the saddle at the origin, dual to the black hole, is the image of a rational
solution of the BAEs, the basic one. For $B_2\cong C_2$ it is the image of a single
solution, row~11, which is not rational, although its first-order data
$\big(\tfrac{\omega}{2},-\tfrac{\omega}{6}\big)$ have rational coefficients. This is the
solution $\hat u=u_\text{basic}+\delta$ of section~\ref{sub:SYMbasic}. For $B_2$,
$\rho_\mathcal{W}/h^\vee=\big(\tfrac12,\tfrac16\big)$ in the orthogonal basis, which gives
the pair above up to the Weyl group. What makes the solution irrational is the displacement
\eqref{eq:deltaBCD}, which is nonperturbative in $\varepsilon$: it is invisible at every order of the expansion \eqref{eq:uexp}. The same holds at any rank
(section~\ref{sec:results}).

Away from the walls, at order $\varepsilon^{-2}$ only the elliptic gamma functions of the
matter contribute, and the BAEs and the Cardy equations agree: this is the order at which
the Bethe--Cardy map is defined. They first differ at order $\varepsilon^{-1}$, through the
branch integers and the finite-difference correction in \eqref{eq:BAEOrd1}, and the two
contributions are compared in appendix~\ref{app:contributions}. Below we work at leading
order.

\subsection{Known saddles}
\label{sub:knownsaddles}

When $\alg=A_{N-1} =\mathfrak{su}(N)$, the saddles are the so-called $C$-center configurations
\cite{ArabiArdehali:2019orz,Cabo-Bizet:2019osg,GonzalezLezcano:2020yeb}, here labeled by a
divisor $m\mid N$:
\begin{equation}\label{eq:Ccenter}
    u^i=\frac{1}{m}\Big(\Big\lfloor\frac{i-1}{N/m}\Big\rfloor-\frac{m-1}{2}\Big)\ ,
    \quad i=1,\ldots,N\ ,
\end{equation}
i.e., $m$ equally spaced points of the real period, each with $N/m$ coincident
holonomies, up to the shifts \eqref{eq:centershifts}. The saddle labeled by $m$ is the image
under the Bethe--Cardy map \eqref{eq:cardymap} of the Hong--Liu solution \cite{Hong:2018viz}
with $\{m,n,r\}=\{m,N/m,0\}$, and of every other one, $\{m',n',r\}$, with
$\gcd(n',r)=N/m$. At $m=1$ all holonomies coincide, $u^i=0$: this is the image of the
basic solution \eqref{eq:basic}, the saddle dual to the black hole, dominant for large
enough charges \cite{Choi:2018hmj,Benini:2018ywd,Honda:2019cio}. At $m=N$ the holonomies
are maximally spread, $u^i=i/N$ up to a common shift: this is the confining configuration,
the image of $\{N,1,0\}$. The intermediate divisors give the partially deconfined
configurations of \cite{ArabiArdehali:2019orz}.

In the other simply laced classical case, $\alg=D_N=\mathfrak{so}(2N)$, the saddles
identified in \cite[Sec.~4.2]{Amariti:2020jyx} have all $N$ holonomies at $u^i=0$ or all at
$u^i=\tfrac12$, the two being exchanged by \eqref{eq:centershifts}. That reference does not
claim the list to be exhaustive, and other saddles, subdominant or dominant in other regions
of the $\Delta_I$, are expected to exist; rank two already has some
(section~\ref{subsub:cardyD2}).

Finally, for $\alg=B_N=\mathfrak{so}(2N+1)$ the saddles have $\ell$ holonomies at $u^i=0$
and $N-\ell$ at $u^i=\tfrac12$, with $\ell=0,\ldots,N$ \cite{Amariti:2023rci}. Since the
center acts trivially, they are all distinct. For the Langlands dual algebra $\alg^\vee=C_N=\mathfrak{usp}(2N)$
the dominant saddle depends on the $\Delta_I$. The saddles found in
\cite{Amariti:2020jyx,Amariti:2021ubd,Amariti:2023rci} are:
\begin{enumerate}
    \item[\emph{i)}] $\ell$ holonomies at $u^i=0$ and $N-\ell$ at $u^i=\tfrac12$, the
    \emph{first family} of \cite[Sec.~2]{Amariti:2023rci}. The shift
    \eqref{eq:centershifts} exchanges $\ell\leftrightarrow N-\ell$, so that
    $\ell=0,\ldots,\lfloor(N-1)/2\rfloor$;
    \item[\emph{ii)}] $\ell$ at $u^i=0$, $\ell$ at $u^i=\tfrac12$, and $N-2\ell$ at
    $u^i=\tfrac14$, equivalently $\tfrac34$ by \eqref{eq:centershifts}, the \emph{second
    family}, again with $\ell=0,\ldots,\lfloor(N-1)/2\rfloor$;
    \item[\emph{iii)}] two special cases: for even $N$, the \emph{self-paired} saddle, with
    $N/2$ holonomies at $u^i=0$ and $N/2$ at $u^i=\tfrac12$, a limiting case of both
    families; and $\ell=0$ in \emph{ii)}, with all $N$ holonomies at $u^i=\tfrac14$.
\end{enumerate}

In the region of the $\Delta_I$ relevant to the black hole the dominant saddle is the
origin in all four series, together with its images under \eqref{eq:centershifts}
\cite{Honda:2019cio,ArabiArdehali:2019tdm,Amariti:2020jyx}; for $C_N$ the other saddles of
the list take over in other regions. The saddle at the origin is the image under the
Bethe--Cardy map of the solution next to $u_\text{basic}$ (section~\ref{sec:results}).

All these saddles sit at points that do not depend on the $\Delta_I$, because they were found under the assumption of real coefficients. In particular, for generic
$\Delta_I$, they are off the walls of section~\ref{sub:walls}. Saddles on a wall are not in these
lists; at rank two they appear in section~\ref{subsub:cardyB2}.

\subsection{The Bethe--Cardy map at rank two}
\label{sub:cardyrank2}

We now follow to the Cardy-like limit the solutions of the BAEs found at rank two in
\cite{Fazzi:2026fao}, and compare their limits with the saddles of
section~\ref{sub:knownsaddles}.

\subsubsection{\texorpdfstring{$A_2$}{A2}}
\label{subsub:cardyA2}

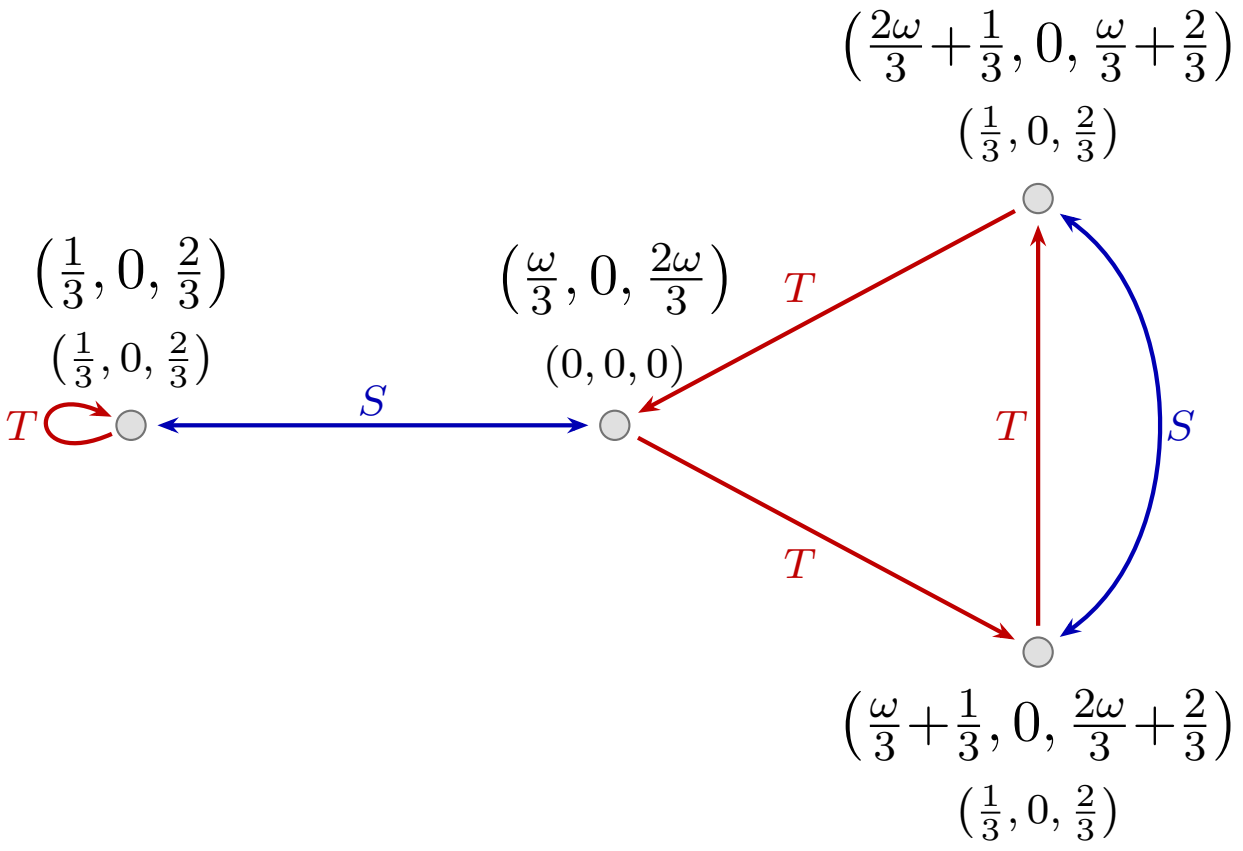
\begin{figure}[htb!]
\centering
\begin{tikzpicture}[lbl/.style={sollbl,align=center,label distance=2pt}]
  \node[sol, label={[lbl]90:
    $\left(\tfrac13,0,\tfrac23\right)$\\[2pt]
    {\scriptsize$\left(\tfrac13,0,\tfrac23\right)$}}]                      (n1) at (0,0) {};
  \node[sol, label={[lbl]90:
    $\left(\tfrac{\omega}{3},0,\tfrac{2\omega}{3}\right)$\\[2pt]
    {\scriptsize$\left(0,0,0\right)$}}]                                    (n2) at (3.2,0) {};
  \node[sol, label={[lbl]90:
    $\left(\tfrac{2\omega}{3}{+}\tfrac13,0,\tfrac{\omega}{3}{+}\tfrac23\right)$\\[2pt]
    {\scriptsize$\left(\tfrac13,0,\tfrac23\right)$}}]                      (n3) at (6.0,1.5) {};
  \node[sol, label={[lbl]270:
    $\left(\tfrac{\omega}{3}{+}\tfrac13,0,\tfrac{2\omega}{3}{+}\tfrac23\right)$\\[2pt]
    {\scriptsize$\left(\tfrac13,0,\tfrac23\right)$}}]                      (n4) at (6.0,-1.5) {};

  \draw[Sedge] (n1) -- node[edgelbl, above]{$S$} (n2);
  \draw[Tloop] (n1) to[out=180+24,in=180-24,looseness=20]
               node[edgelbl, left]{$T$} (n1);
  \draw[Tdir]  (n2) -- node[edgelbl, below left]{$T$} (n4);
  \draw[Tdir]  (n4) -- node[edgelbl, left]{$T$} (n3);
  \draw[Tdir]  (n3) -- node[edgelbl, above left]{$T$} (n2);
  \draw[Sedge] (n3) to[bend left=55] node[edgelbl, right]{$S$} (n4);
\end{tikzpicture}
\caption{The single $\mathrm{PSL}(2,\zz)$ orbit of the four Hong--Liu solutions of $A_2$,
one representative per orbit of the Weyl group and of the center (upper label), with its
image under the Bethe--Cardy map below it. Blue edges denote $S$, red edges $T$; the latter
acts as a three-cycle on the solutions that depend on $\omega$, and fixes the one that does
not. Holonomies are written in the orthogonal basis, with $\sum_iu^i=0$ modulo the periods,
and $G=\SU(3)$.}
\label{fig:A2Cardy}
\end{figure}

Since $N=3$ is prime, only $m=1$ and $m=3$ occur in \eqref{eq:Ccenter}, and both are
realized. The basic solution maps to the saddle at the origin, and the remaining three
Hong--Liu solutions to the maximally spread one. The four solutions form a single
$\mathrm{PSL}(2,\zz)$ orbit, displayed with their images in figure~\ref{fig:A2Cardy}.

\subsubsection{\texorpdfstring{$D_2$}{D2}}
\label{subsub:cardyD2}

\begin{figure}[htb!]
\centering
\begin{tikzpicture}[lbl/.style={sollbl,align=center,label distance=2pt}]
  \def\R{3.1}
  \node[sol, label={[lbl]120:
    $\left(\tfrac{\omega}{2}{+}\tfrac14,\ \tfrac14\right)$\\[2pt]
    {\scriptsize$\left(\tfrac14,\tfrac14\right)$}}]                        (n1) at (120:\R) {};
  \node[sol, label={[lbl]60:
    $\left(\tfrac{\omega}{4}{+}\tfrac12,\ \tfrac{\omega}{4}\right)$\\[2pt]
    {\scriptsize$\left(\tfrac12,0\right)$}}]                               (n2) at (60:\R) {};
  \node[sol, label={[lbl]0:
    $\left(\tfrac{\omega}{4}{+}\tfrac14,\ \tfrac{\omega}{4}{+}\tfrac34\right)$\\[2pt]
    {\scriptsize$\left(\tfrac14,\tfrac34\right)$}}]                        (n3) at (0:\R) {};
  \node[sol, label={[lbl]-60:
    $\left(\tfrac{\omega}{4}{+}\tfrac14,\ \tfrac{3\omega}{4}{+}\tfrac14\right)$\\[2pt]
    {\scriptsize$\left(\tfrac14,\tfrac14\right)$}}]                        (n4) at (-60:\R) {};
  \node[sol, label={[lbl]240:
    $\left(\tfrac{\omega}{4}{+}\tfrac12,\ \tfrac{3\omega}{4}\right)$\\[2pt]
    {\scriptsize$\left(\tfrac12,0\right)$}}]                               (n5) at (240:\R) {};
  \node[sol, label={[lbl]180:
    $\left(\tfrac{\omega}{2}{+}\tfrac14,\ \tfrac34\right)$\\[2pt]
    {\scriptsize$\left(\tfrac14,\tfrac34\right)$}}]                        (n6) at (180:\R) {};

  \draw[Sedge] (n1) -- node[edgelbl, above]      {$S$} (n2);
  \draw[Tedge] (n2) -- node[edgelbl, above right]{$T$} (n3);
  \draw[Sedge] (n3) -- node[edgelbl, below right]{$S$} (n4);
  \draw[Tedge] (n4) -- node[edgelbl, below]      {$T$} (n5);
  \draw[Sedge] (n5) -- node[edgelbl, below left] {$S$} (n6);
  \draw[Tedge] (n6) -- node[edgelbl, above left] {$T$} (n1);

  \begin{scope}[yshift=-6.4cm]
    \node[sol, label={[lbl]90:
      $\left(\tfrac{\omega}{2}{+}\tfrac12,\ 0\right)$\\[2pt]
      {\scriptsize$\left(\tfrac12,0\right)$}}]                             (m1) at (-2.8,0) {};
    \node[sol, label={[lbl]90:
      $\left(\tfrac{\omega}{2},\ 0\right)$\\[2pt]
      {\scriptsize$\left(0,0\right)$}}]                                    (m2) at (0,0) {};
    \node[sol, label={[lbl]90:
      $\left(\tfrac12,\ 0\right)$\\[2pt]
      {\scriptsize$\left(\tfrac12,0\right)$}}]                             (m3) at (2.8,0) {};

    \draw[Tedge] (m1) -- node[edgelbl, below]{$T$} (m2);
    \draw[Sedge] (m2) -- node[edgelbl, below]{$S$} (m3);
    \draw[Sloop] (m1) to[out=180+24,in=180-24,looseness=50]
                 node[edgelbl, left] {$S$} (m1);
    \draw[Tloop] (m3) to[out=-24,in=24,looseness=50]
                 node[edgelbl, right]{$T$} (m3);
  \end{scope}
\end{tikzpicture}
\caption{The two $\mathrm{PSL}(2,\zz)$ orbits of the rational $D_2$ solutions of
\cite{Fazzi:2026fao}, a sextuplet (top) and a triplet (bottom), one representative per
orbit of the Weyl group and of the center (upper label), with its image under the
Bethe--Cardy map below it. Blue edges denote $S$, red edges $T$. Holonomies are written in
the orthogonal basis, and $G=\SO(4)$.}
\label{fig:D2Cardy}
\end{figure}
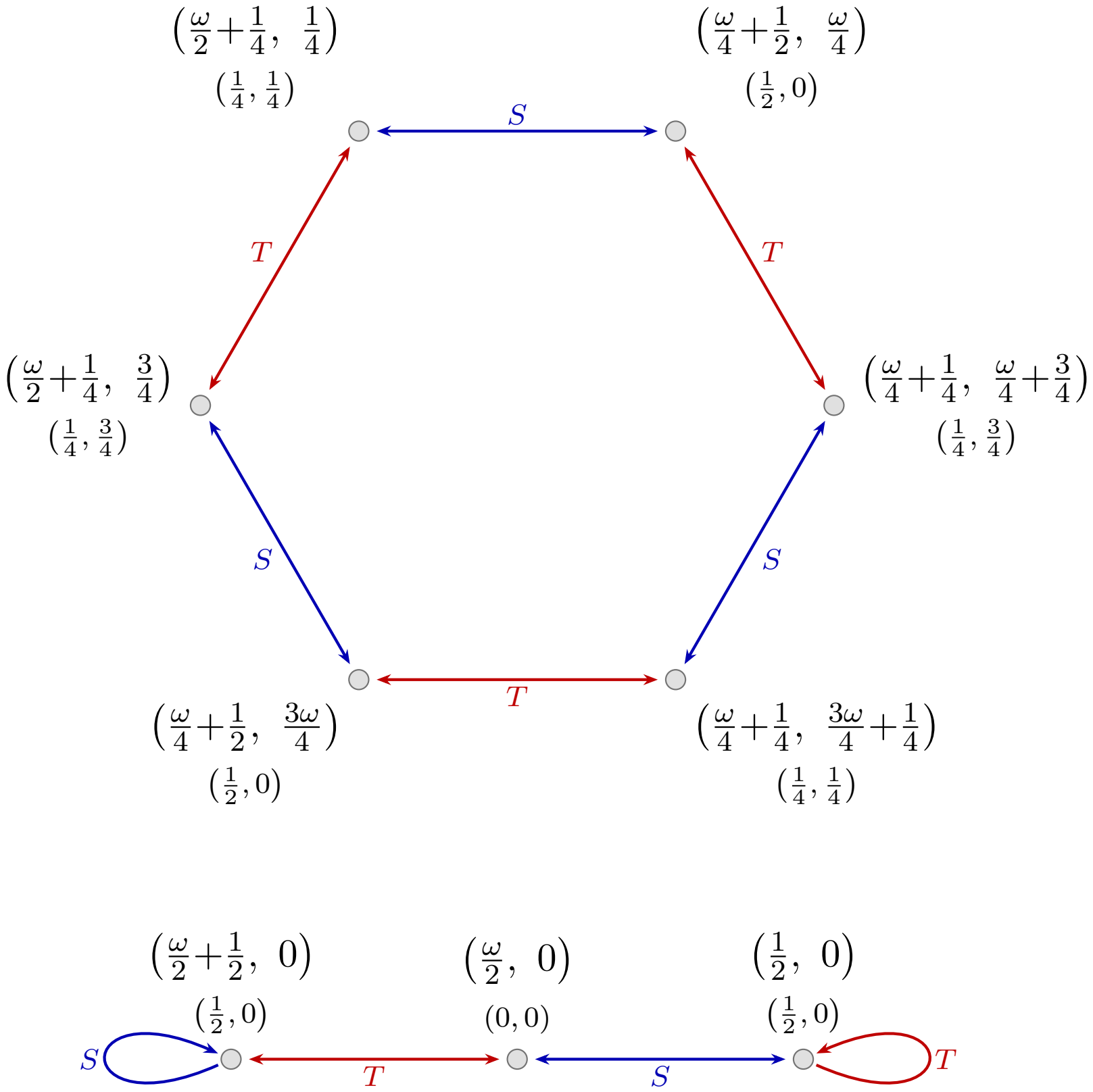

The solutions of $D_2$ found in \cite{Fazzi:2026fao} are all rational, and they have four
images: $(0,0)$, $(\tfrac12,0)$, $(\tfrac14,\tfrac14)$ and $(\tfrac14,\tfrac34)$
(figure~\ref{fig:D2Cardy}). Only the first is in the list of
section~\ref{sub:knownsaddles}, and the others are not related to it by the center, which
shifts both holonomies by $\tfrac12$. They are easily understood. Since
$D_2\cong A_1\oplus A_1$, with $\tfrac12(u^1\pm u^2)$ the holonomies of the two summands,
the limit factorizes, and the four images are the products of the two saddles
\eqref{eq:Ccenter} of each $\su{2}$, $m=1$ and $m=2$. The list of
section~\ref{sub:knownsaddles}, in which all the holonomies sit at the same point, only
contains the product with $m=1$ on both summands. Already the simplest case thus has
saddles beyond those catalogued.

\subsubsection{\texorpdfstring{$B_2\cong C_2$ and S-duality of saddles}{B2 = C2 and S-duality of saddles}}
\label{subsub:cardyB2}

\begin{figure}[htb!]
    \centering
    \includegraphics[width=\linewidth]{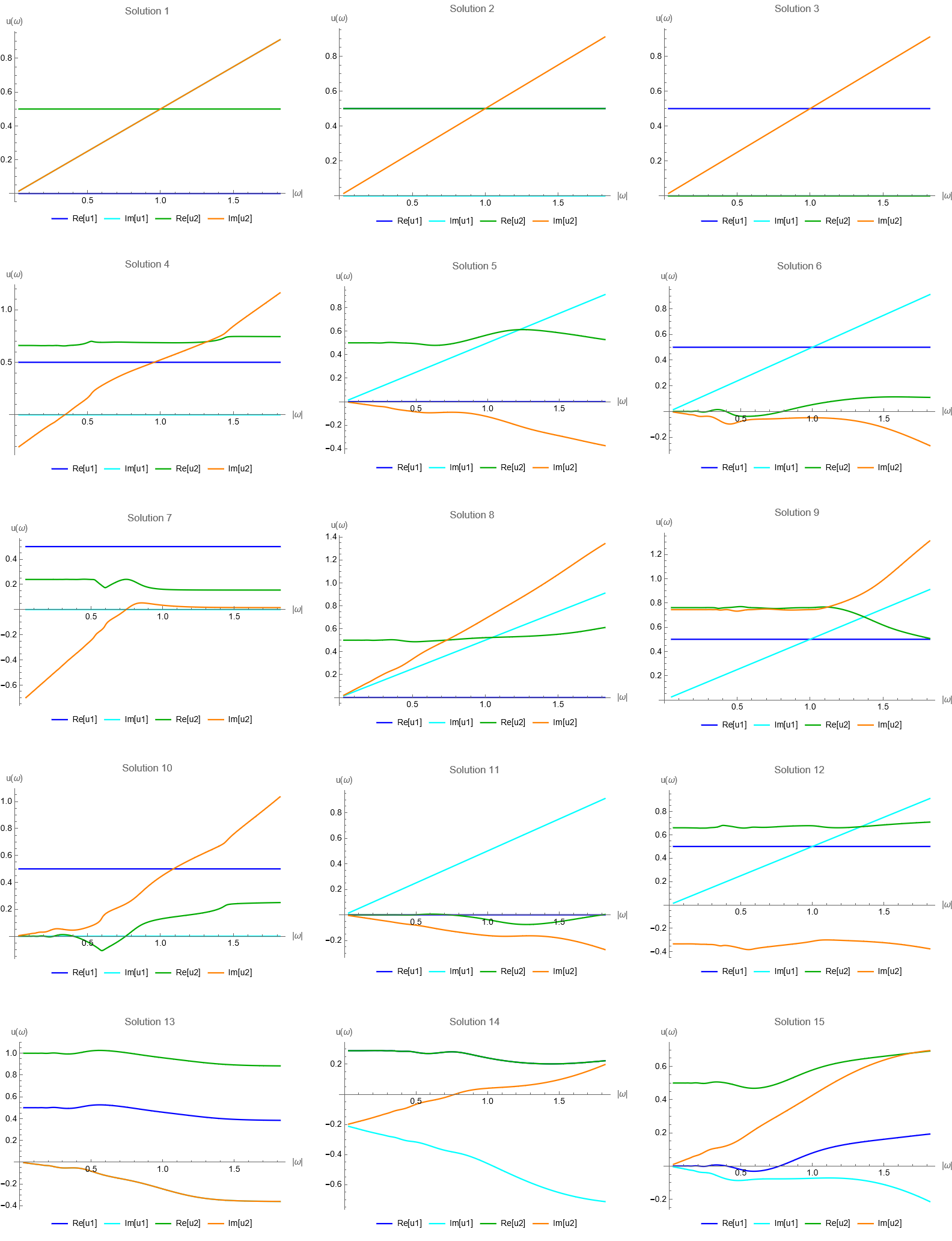}
    \caption{Numerical tracking of the $B_2$ solutions of \cite{Fazzi:2026fao} along
    $\varepsilon\to0$ (horizontal axis), with $\omega=i\varepsilon$, at
    $\Delta_1=0.421+0.411\,i$ and $\Delta_2=0.34+\tfrac13\,i$.}
    \label{fig:B2Cardy}
\end{figure}

This is the most interesting case. The orthogonal basis corresponds to $G=\SO(5)$, and
the limits may be read either in $\mathfrak{so}(5)$ or in $\mathfrak{usp}(4)$, the two algebras exchanged by S-duality in the $B_N$ and $C_N$ series, and compared with the corresponding lists of section~\ref{sub:knownsaddles} at $N=2$. We
follow the fifteen solutions of \cite{Fazzi:2026fao} to small $\varepsilon$ along
$\omega=i\varepsilon$, at fixed $\Delta_1$ and $\Delta_2$ (figure~\ref{fig:B2Cardy}). Each
of them approaches a straight line, $u^{(0)}+\omega\,u^{(1)}$, which we can write in closed
form (table~\ref{tab:b2_cardy_solutions}).

\begin{table}[hbt!]
    \centering
    \renewcommand{\arraystretch}{1.6}
    \begin{tabular}{clll}
    \toprule
    & $u^{(0)}+\omega\,u^{(1)}$ & limit $u^{(0)}$ & saddle \\
    \midrule
    1 & $\big(\frac{\omega}{2},\ \frac{1}{2} + \frac{\omega}{2}\big)$ & $(0,\tfrac12)$ & ordinary \\
    2 & $\big(\frac{1}{2},\ \frac{1}{2} + \frac{\omega}{2}\big)$ & $(\tfrac12,\tfrac12)$ & degenerate \\
    3 & $\big(\frac{1}{2},\ \frac{\omega}{2}\big)$ & $(\tfrac12,0)$ & ordinary \\
    4 & $\big(\frac{1}{2},\ 1 - \Delta_2 + \omega\big)$ & $(\tfrac12,1-\Delta_2)$ & on a wall, degenerate \\
    5 & $\big(\frac{\omega}{2},\ \frac{1}{2} - \frac{\omega}{6}\big)$ & $(0,\tfrac12)$ & ordinary \\
    6 & $\big(\frac{1}{2} + \frac{\omega}{2},\ -\frac{\omega}{6}\big)$ & $(\tfrac12,0)$ & ordinary \\
    7 & $\big(\frac{1}{2},\ \Delta_3 - \omega\big)$ & $(\tfrac12,\Delta_3)$ & on a wall \\
    8 & $\big(\frac{\omega}{2},\ \frac{1}{2} + \frac{2\omega}{3}\big)$ & $(0,\tfrac12)$ & ordinary \\
    9 & $\big(\frac{1}{2} + \frac{\omega}{2},\ \Delta_1 + \Delta_2\big)$ & $(\tfrac12,\Delta_1+\Delta_2)$ & on a wall \\
    10 & $\big(\frac{1}{2},\ \frac{\omega}{6}\big)$ & $(\tfrac12,0)$ & ordinary \\
    11 & $\big(\frac{\omega}{2},\ -\frac{\omega}{6}\big)$ & $(0,0)$ & ordinary \\
    12 & $\big(\frac{1}{2} + \frac{\omega}{2},\ 1 - \Delta_2\big)$ & $(\tfrac12,1-\Delta_2)$ & on a wall, degenerate \\
    13 & $\big(\frac{1}{2} - \frac{\omega}{6},\ 1 - \frac{\omega}{6}\big)$ & $(\tfrac12,1)$ & ordinary \\
    14 & $\big(\frac{1-\Delta_1}{2} - \frac{\omega}{4},\ \frac{1-\Delta_1}{2} + \frac{\omega}{4}\big)$ & $(\tfrac{1-\Delta_1}{2},\tfrac{1-\Delta_1}{2})$ & on a wall \\
    15 & $\big(-\frac{\omega}{6},\ \frac{1}{2} + \frac{\omega}{3}\big)$ & $(0,\tfrac12)$ & ordinary \\
    \bottomrule
    \end{tabular}
    \caption{The Cardy-like limit of the $B_2$ solutions of \cite{Fazzi:2026fao}: in closed
    form to first order in $\omega$, which reproduces the numerical tracking of
    figure~\ref{fig:B2Cardy}, the limit $u^{(0)}$, and the kind of saddle that it is
    (section~\ref{sub:walls}). Here $\Delta_3=1+2\omega-\Delta_1-\Delta_2$, and in the limits
    the $\Delta_I$ stand for their values at $\omega=0$. The limit of row~13, $(\tfrac12,1)$,
    is $(\tfrac12,0)$ up to a period.}
    \label{tab:b2_cardy_solutions}
\end{table}

Ten of the fifteen limits are saddles at rational points, and they are the three saddles of
section~\ref{sub:knownsaddles}: the origin for row~11, $(\tfrac12,\tfrac12)$ for row~2, and
$(0,\tfrac12)$, which the Weyl group identifies with $(\tfrac12,0)$, for the other eight.
The saddle $(\tfrac12,\tfrac12)$ is degenerate, since $S_{-2}$ is constant around it, and
row~2 is a solution of the kind described in section~\ref{subsub:smallJacobian}. It sits at a
point that the reflection $u\mapsto-u$ fixes up to the periods, and its Jacobian is
nonperturbative in $\varepsilon$, at a rate set by the distance from $(\tfrac12,\tfrac12)$ to
the nearest walls.

The other five limits depend on the $\Delta_I$, and they are saddles on a wall
(section~\ref{sub:walls}). Rows~4 and~12 end on a wall of the multiplet with $\Delta_2$;
rows~7 and~9, which the Weyl group relates, on walls of the multiplet with $\Delta_3$; and
row~14 on a wall of the multiplet with $\Delta_1$. At each of them the gradient of $S_{-2}$
is orthogonal to the wall, as in \eqref{eq:wallsaddle}, and the solution ends next to a point
of the lattice $\zz+\omega\,\zz$ on the wall, at a distance nonperturbative in $\varepsilon$.
The rate is set by the Lagrange multiplier of \eqref{eq:wallsaddle}, and for
$\omega=i\varepsilon$ and $\Delta_I$ close to those of figure~\ref{fig:B2Cardy} it is
\begin{equation}\label{eq:pinnedrates}
    \operatorname{Re}\frac{\lambda}{\omega}=\frac{2\pi}{\varepsilon}\operatorname{Re}(\Delta_1-\Delta_2)
    \quad\text{(rows 4, 12, 14)}\ ,\qquad
    \operatorname{Re}\frac{\lambda}{\omega}=\frac{2\pi}{\varepsilon}\operatorname{Re}\Delta_3
    \quad\text{(rows 7, 9)}\ .
\end{equation}
For rows~7, 9 and~14 the numerics bear out the whole picture of
section~\ref{subsub:solwall}: the first-order data along the wall are given by
\eqref{eq:BAEOrd1} with the Hessian restricted to the wall, the distance to the lattice point
by \eqref{eq:wallBAE}, and the contribution by the residue \eqref{eq:wallZH}. Rows~4 and~12
are degenerate as well: $S_{-2}$ is constant along the wall near their limit, and only
nonperturbative terms hold the two solutions in place. None of the five limits is of the
form common in the literature, in which each $u^i$ is a real combination of $1$ and
$\omega$, since the $\Delta_I$ are complex.

Passing to the orthogonal basis of $\mathfrak{usp}(4)$,
\begin{equation}\label{eq:so5tousp4}
    \begin{pmatrix}u^1\\u^2\end{pmatrix}_{\mathfrak{usp}(4)}
    =\begin{pmatrix}\tfrac12&\tfrac12\\[2pt]\tfrac12&-\tfrac12\end{pmatrix}
     \begin{pmatrix}u^1\\u^2\end{pmatrix}_{\mathfrak{so}(5)}\ ,
\end{equation}
gives the same fifteen limits for $\mathfrak{usp}(4)$, up to the center
(table~\ref{tab:usp4_so5_saddles}). The three saddles of $\mathfrak{so}(5)$ become
$(0,0)$, $(\tfrac12,0)$ and $(\tfrac14,\tfrac14)$, which are in the $C_N$ list of
section~\ref{sub:knownsaddles} at $N=2$: the origin, the self-paired saddle, and the saddle
with both holonomies at $\tfrac14$.

\begin{table}[hbt!]
    \centering
    \renewcommand{\arraystretch}{1.6}
    \begin{tabular}{cll}
    \toprule
    & $\mathfrak{so}(5)$ & $\mathfrak{usp}(4)$ \\
    \midrule
    1 & $\big(0,\ \frac{1}{2}\big)$ & $\big(\frac{1}{4},\ -\frac{1}{4}\big)$ \\
    2 & $\big(\frac{1}{2},\ \frac{1}{2}\big)$ & $\big(\frac{1}{2},\ 0\big)$ \\
    3 & $\big(\frac{1}{2},\ 0\big)$ & $\big(\frac{1}{4},\ \frac{1}{4}\big)$ \\
    4 & $\big(\frac{1}{2},\ 1 - \Delta_2\big)$ & $\big(\frac{3}{4} - \frac{\Delta_2}{2},\ -\frac{1}{4} + \frac{\Delta_2}{2}\big)$ \\
    5 & $\big(0,\ \frac{1}{2}\big)$ & $\big(\frac{1}{4},\ -\frac{1}{4}\big)$ \\
    6 & $\big(\frac{1}{2},\ 0\big)$ & $\big(\frac{1}{4},\ \frac{1}{4}\big)$ \\
    7 & $\big(\frac{1}{2},\ \Delta_3\big)$ & $\big(\frac{1}{4} + \frac{\Delta_3}{2},\ \frac{1}{4} - \frac{\Delta_3}{2}\big)$ \\
    8 & $\big(0,\ \frac{1}{2}\big)$ & $\big(\frac{1}{4},\ -\frac{1}{4}\big)$ \\
    9 & $\big(\frac{1}{2},\ \Delta_1 + \Delta_2\big)$ & $\big(\frac{1}{4} + \frac{\Delta_1 + \Delta_2}{2},\ \frac{1}{4} - \frac{\Delta_1 + \Delta_2}{2}\big)$ \\
    10 & $\big(\frac{1}{2},\ 0\big)$ & $\big(\frac{1}{4},\ \frac{1}{4}\big)$ \\
    11 & $\big(0,\ 0\big)$ & $\big(0,\ 0\big)$ \\
    12 & $\big(\frac{1}{2},\ 1 - \Delta_2\big)$ & $\big(\frac{3}{4} - \frac{\Delta_2}{2},\ -\frac{1}{4} + \frac{\Delta_2}{2}\big)$ \\
    13 & $\big(\frac{1}{2},\ 0\big)$ & $\big(\frac{3}{4},\ -\frac{1}{4}\big)$ \\
    14 & $\big(\frac{1-\Delta_1}{2},\ \frac{1-\Delta_1}{2}\big)$ & $\big(\frac{1-\Delta_1}{2},\ 0\big)$ \\
    15 & $\big(0,\ \frac{1}{2}\big)$ & $\big(\frac{1}{4},\ -\frac{1}{4}\big)$ \\
    \bottomrule
    \end{tabular}
    \caption{The limits of table~\ref{tab:b2_cardy_solutions} in the orthogonal bases of
    $\mathfrak{so}(5)$ and $\mathfrak{usp}(4)$, related by \eqref{eq:so5tousp4}, up to the
    center.}
    \label{tab:usp4_so5_saddles}
\end{table}

Two observations close this discussion. First, the saddle at the origin is the image of a single solution, row~11, and
that solution is not rational. Going beyond rational solutions is therefore not optional,
already at rank two. Second, which of the fifteen solutions matters depends on the chemical
potentials (including $\varepsilon$). At $\varepsilon$ of order one their contributions are comparable, and the complex
ones pair up so that their imaginary parts cancel \cite{Fazzi:2026fao}. In
the black hole region \cite{Amariti:2020jyx}, row~11 alone dominates the index (section~\ref{sub:SYMnumerics}), \phantomsection\label{todo:wallsub}and the
saddles on a wall are subleading already at order $\varepsilon^{-2}$: for the chemical
potentials of that section, on the single walls that we have scanned, the real part of the
leading action at those allowed by the inequality in \eqref{eq:wallsaddle} is at most a
tenth of its value at the origin.
 Elsewhere the opposite can
happen, and the path of figure~\ref{fig:B2Cardy} is an example. Along it the real part of the
leading action is negative at all fifteen limits, and least so at the limit of rows~7
and~9, not at the origin. These two solutions are then the largest terms of the Bethe Ansatz
formula at small $\varepsilon$, by many orders of magnitude. On this path
$\operatorname{Im}\Delta_3$ turns negative at small $\varepsilon$, so that the index is the
continuation of the integral over real holonomies past values at which poles of the
multiplet with $\Delta_3$ cross the contour. The two solutions lie on walls of that
multiplet, and their contributions \eqref{eq:wallZH} are residues. Solutions on a wall cannot
be dropped in general.

\subsection{Higher ranks}
\label{sub:higherranks}

Beyond rank two we have not determined the limit of each solution in closed form. We have,
however, followed every class of solutions of \cite{Eghrari:2026hhq} to the Cardy-like
limit, for all the classical algebras of rank two to four and for $A_5$ and $D_5$, along
$\omega=i\varepsilon$ and at the chemical potentials of figure~\ref{fig:B2Cardy}.

The picture of rank two persists (table~\ref{tab:originclasses}), with one complication. A
class either approaches a saddle off the walls, ordinary or degenerate, like the ten
solutions of $B_2$ that flow to saddles at rational points, or it ends on a wall, at a point
that depends on the $\Delta_I$, like the other five. At higher rank, however, ordinary
saddles off the walls can also depend on the $\Delta_I$; we discuss a $B_3$ example below.
Solutions on a wall are absent for the $A$ series, and for $D_2\cong A_1\oplus A_1$ and
$D_3\cong A_3$, while for $B_N$ and $C_N$ at ranks three and four they are the most numerous
kind. As at rank two, we find saddles that were not known in the literature, ordinary
rational saddles among them, besides the exotic ones of section~\ref{sub:walls}. A few
classes could not be followed to the limit, because of numerical instabilities, and are
listed as undetermined. Some of the saddles of section~\ref{sub:knownsaddles}, on the other
hand, are reached by no class at all, and for a reason that we now explain.

\subsubsection{Non-contributing saddles}
\label{todo:rationallimits}

As discussed in~\cite{Amariti:2023rci}, once the
contribution of a Cardy saddle is recast as a Chern--Simons partition function, some saddles
turn out not to contribute to the index. These saddles are reached by applying the
Bethe--Cardy map to non-contributing solutions of the BAEs. For $A_{N-1}$ every $C$-center
configuration contributes, and for $D_N$ the origin does, but for $B_3$ the saddle with all
holonomies at $\tfrac12$ does not, nor do those with $\ell=0,1,3$ for $B_4$, nor the first
family with $\ell=1$ for $C_3$ and $C_4$ and, for $C_4$, the self-paired saddle. On the other
hand, extending what we saw for $D_2$, for $D_4$ and $D_5$ several rational limits, such as
$(\tfrac14,\tfrac14,\tfrac14,\tfrac14)$, are not in the list of~\cite{Amariti:2020jyx}. That
list is therefore not exhaustive, even for ordinary saddles.

\subsubsection{\texorpdfstring{$\Delta$}{Delta}-dependent ordinary saddles}

The solutions at higher rank also reveal
ordinary saddles, off the walls, whose position depends on the $\Delta_I$, and which are
therefore not rational. To our knowledge such saddles have not been considered in the
literature, where saddles are sought at real combinations of $1$ and $\omega$
\cite{ArabiArdehali:2019orz,Cabo-Bizet:2019osg,Amariti:2020jyx,Amariti:2023rci,Amariti:2021ubd}. The closest are the extended
loci of minima found in~\cite{Ardehali:2021irq}, whose size depends on the flavor chemical
potentials; they are flat directions of real holonomies, however, not isolated saddles. We
now show analytically that $B_3$ has such a saddle.

We fix a chamber of chemical potentials for concreteness. Write $\Delta_I=a_I+b_I\,\omega$
with $a_I,b_I$ real (for $\omega\in i\mathbb R_+$, $a_I=\operatorname{Re}\Delta_I$), with
$a_I\in(0,1)$ and $a_1+a_2+a_3=1$, the case $\eta=-1$ of footnote~\ref{fn:BHregionSYM}
(only the $\Delta_I$ modulo $1$ matter), and take
\begin{equation}\label{eq:B3chamber}
  \tfrac25<a_1<\tfrac12\,,\qquad \tfrac32-3a_1<a_2<2a_1-\tfrac12\,.
\end{equation}
Then $u^{(0)}=(\tfrac12,0,\pm2\Delta_1)$ solves the leading Cardy equation
\eqref{eq:cardyLO} of $B_3$, away from the walls. The components $\partial_1S_{-2}$ and
$\partial_2S_{-2}$ vanish at any point $(\tfrac12,0,t)$, since the reflections
$u^1\mapsto1-u^1$ and $u^2\mapsto-u^2$ fix it. Pairing each root $\rho$ with $-\rho$, and using
the periodicity of $F_I(a):=\mathrm{B}_2(\{a+\Delta_I\}_\omega)-\mathrm{B}_2(\{-a+\Delta_I\}_\omega)$ and
$F_I(-a)=-F_I(a)$, the remaining component is
\begin{equation}\label{eq:B3d3S}
  \partial_3S_{-2}\ \propto\ \sum_{I=1}^3\big[\,3F_I(t)+2F_I(t+\tfrac12)\,\big]\,.
\end{equation}
In the chamber \eqref{eq:B3chamber} the integer parts of all the arguments at $t=2\Delta_1$
are fixed, and $\mathrm{B}_2(x)\coloneqq x^2-x+\tfrac16$ gives $\sum_I F_I(2\Delta_1)=-(4\Delta_1-2)$ and
$\sum_I F_I(2\Delta_1+\tfrac12)=3(2\Delta_1-1)$, using $\sum_I\Delta_I=1$. Hence
$\partial_3S_{-2}=0$ at $t=2\Delta_1$, identically in $\Delta_1$ and $\Delta_2$. The point lies
off the walls in the interior of the chamber, and its position is not a rational combination
of $1$ and $\omega$. The boundaries $a_2=2a_1-\tfrac12$ and $a_2=\tfrac32-3a_1$ of the chamber
are walls of the multiplets with $\Delta_2$ and $\Delta_3$ (weights $e_1\mp e_3$). Across them
the saddle continues, at a point that is again affine in the $\Delta_I$, with different
rational coefficients. The chemical potentials of figure~\ref{fig:B2Cardy} lie in the chamber,
but only $0.002$ away from the first boundary. At the values of $\varepsilon$ that we can reach,
the nonperturbative terms that would distinguish this saddle from a saddle on that wall are
then of order one, and classes that end at it may appear in table~\ref{tab:originclasses} as
on a wall or undetermined.

\subsubsection{The saddle at the origin}
\label{todo:onlyone}

\begin{figure}[htb!]
\centering
\includegraphics[width=\linewidth]{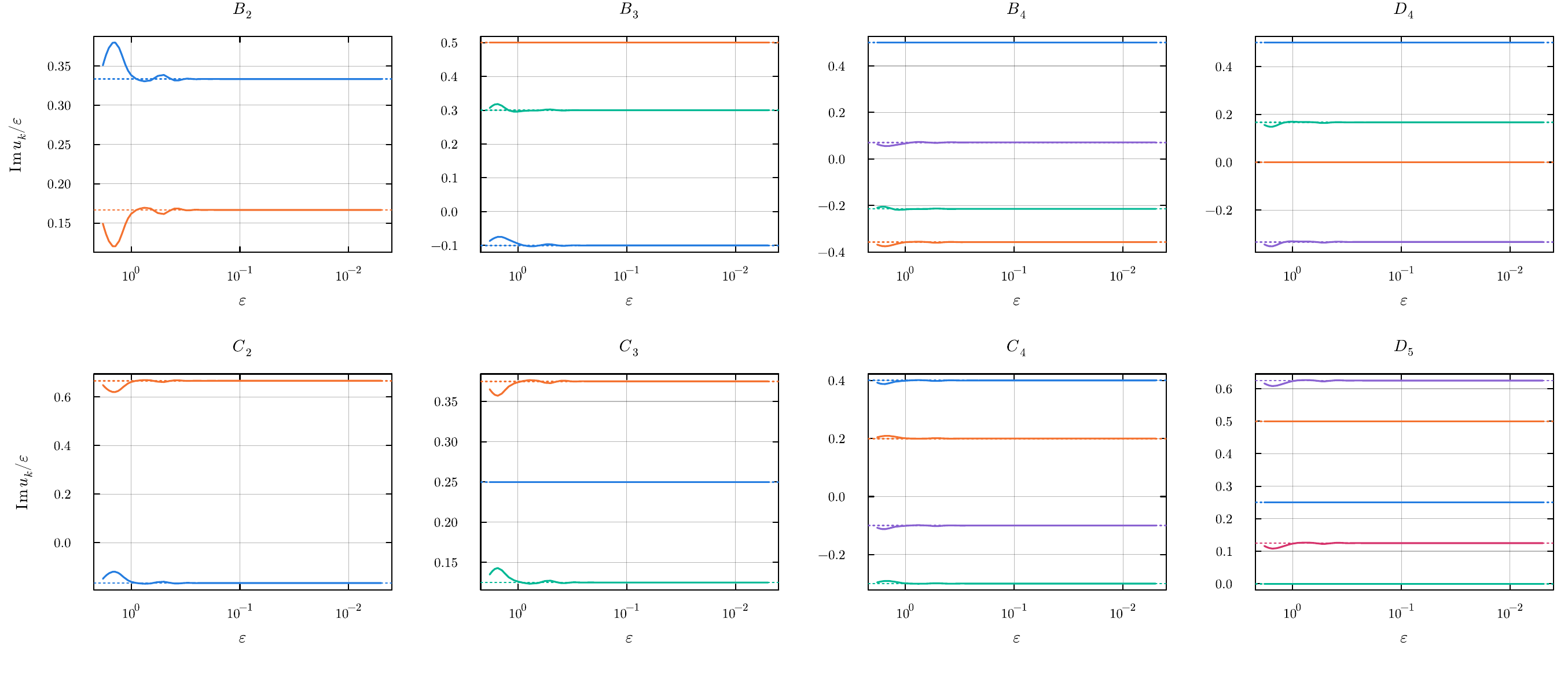}
\caption{The class of solutions that ends at the origin, followed along
$\omega=i\varepsilon$ from $\varepsilon=1.82$ to $0.005$. Plotted are the
$\operatorname{Im}u^i/\varepsilon$ in the orthogonal basis, while $\operatorname{Re}u^i\to0$. The dotted lines are the
limits of table~\ref{tab:originlimits}. For $A_{N-1}$, $D_2$ and $D_3$ the class is
$u_\text{basic}$ at every $\varepsilon$, and is not shown.}
\label{fig:originclass}
\end{figure}

\begin{figure}[htb!]
\centering
\includegraphics[width=\linewidth]{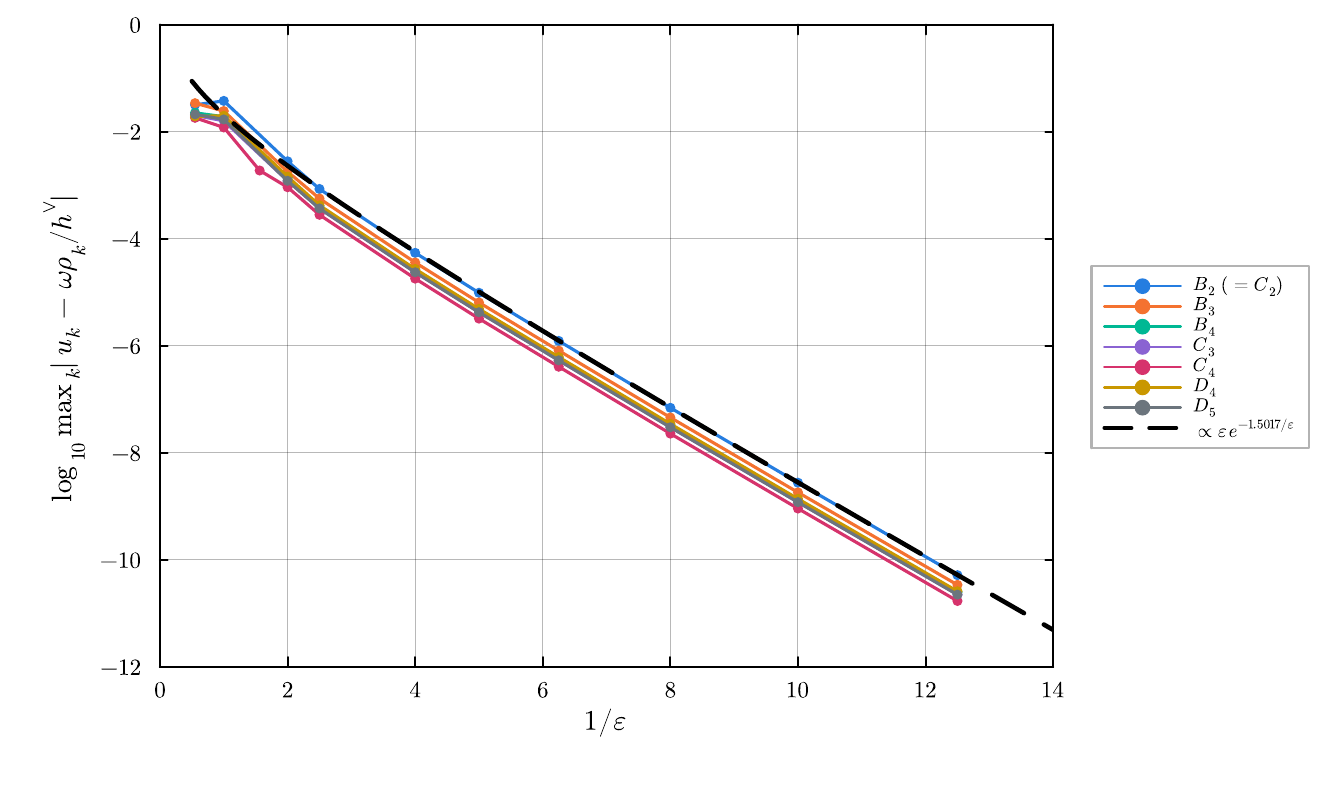}
\caption{The displacement $\|\delta\|$ of the class of figure~\ref{fig:originclass} from
$u_\text{basic}$, i.e., the largest of the $|\delta^i|$, as a function of $1/\varepsilon$, at
the points where the solution is refined by Newton's method. The dashed line is
$\varepsilon\,e^{-k/\varepsilon}$, with the rate $k$ of \eqref{eq:kappaBCD}. At the smallest
$\varepsilon$ the displacement falls below the accuracy of the computation. $C_2$ coincides
with $B_2$.}
\label{fig:origindist}
\end{figure}

Among the classes whose limit we
determined, exactly one ends at the origin, for every algebra (table~\ref{tab:originlimits}
and figure~\ref{fig:originclass}). It is the solution $\hat u=u_\text{basic}+\delta$ of this
paper. Its first-order data are those of $u_\text{basic}$, up to the Weyl group, and all
along the path its displacement from $u_\text{basic}$ is nonperturbative in $\varepsilon$:
it decays as $\varepsilon\,e^{-k/\varepsilon}$, with the rate \eqref{eq:kappaBCD}, the same
for every algebra, and with a prefactor that decreases with the rank, as in
\eqref{eq:deltaBCD} (figure~\ref{fig:origindist}). For $A_{N-1}$, $D_2$ and $D_3$ the class
is $u_\text{basic}$ itself, at every $\varepsilon$, as it must be
(appendix~\ref{sub:seedproof}).

\begin{table}[hbt!]
\centering
\renewcommand{\arraystretch}{1.3}
\begin{tabular}{ccccccc}
\toprule
$\alg$ & classes & \begin{tabular}{@{}c@{}}ordinary\\rational\end{tabular} & \begin{tabular}{@{}c@{}}ordinary\\$\Delta$-dependent\end{tabular} & on a wall & degenerate & undetermined \\
\midrule
$A_2$ & 4 & 1 & 0 & 0 & 3 & 0 \\
$A_3$ & 7 & 3 & 0 & 0 & 4 & 0 \\
$A_4$ & 6 & 6 & 0 & 0 & 0 & 0 \\
$A_5$ & 12 & 3 & 0 & 0 & 9 & 0 \\
$B_2$ & 15 & 9 & 0 & 5 & 1 & 0 \\
$B_3$ & 46 & 13 & 3 & 30 & 0 & 0 \\
$B_4$ & 151 & 31 & 18 & 71 & 0 & 31 \\
$C_2$ & 15 & 9 & 0 & 5 & 1 & 0 \\
$C_3$ & 47 & 15 & 0 & 29 & 3 & 0 \\
$C_4$ & 160 & 34 & 22 & 79 & 15 & 10 \\
$D_2$ & 9 & 9 & 0 & 0 & 0 & 0 \\
$D_3$ & 7 & 3 & 0 & 0 & 4 & 0 \\
$D_4$ & 38 & 18 & 0 & 13 & 2 & 5 \\
$D_5$ & 60 & 16 & 0 & 19 & 12 & 13 \\
\bottomrule
\end{tabular}
\caption{Where the classes of solutions of \cite{Eghrari:2026hhq} end as $\varepsilon\to0$,
along $\omega=i\varepsilon$, at the chemical potentials of figure~\ref{fig:B2Cardy}. \emph{Ordinary}: an
off-wall saddle at which the Hessian of $S_{-2}$ is nondegenerate, at a rational point (with
coordinates rational combinations of $1$ and $\omega$) or at a point that depends on the
$\Delta_I$. \emph{On a wall}: a saddle on a wall (section~\ref{subsub:solwall}), degenerate or
not. \emph{Degenerate}: an off-wall saddle at which the Hessian of $S_{-2}$ is singular.
\emph{Undetermined}: the limit could not be determined numerically (the track stalled, or
the saddle could not be resolved). For $B_2\cong C_2$ the classification is that of
section~\ref{subsub:cardyB2}. For $C_N$ and $D_N$ only the classes that solve the BAEs
in the simple-root basis are counted; the orthogonal basis has further, center-odd classes
($29$ for $C_3$, $110$ for $C_4$, $12$ for $D_4$, $34$ for $D_5$), whose contributions cancel
over the center. For $C_4$, $D_4$ and $D_5$ the counts include the classes that
\cite{Eghrari:2026hhq} finds at the poles of $\mathrm{sn}$ (and, for $C_4$, at singular
endpoints); the five such classes of $D_4$ were not followed to the limit and are listed as
undetermined.}
\label{tab:originclasses}
\end{table}

\begin{table}[hbt!]
\centering
\renewcommand{\arraystretch}{1.4}
\begin{tabular}{ccc}
\toprule
$\alg$ & $h^\vee$ & $\lim_{\varepsilon\to0}u/\omega$ \\
\midrule
$A_2$ & 3 & $\big(\tfrac13,0,-\tfrac13\big)$ \\
$A_3$ & 4 & $\big(\tfrac38,\tfrac18,-\tfrac18,-\tfrac38\big)$ \\
$A_4$ & 5 & $\big(\tfrac25,\tfrac15,0,-\tfrac15,-\tfrac25\big)$ \\
$A_5$ & 6 & $\big(\tfrac5{12},\tfrac14,\tfrac1{12},-\tfrac1{12},-\tfrac14,-\tfrac5{12}\big)$ \\
$B_2$ & 3 & $\big(\tfrac12,\tfrac16\big)$ \\
$B_3$ & 5 & $\big(\tfrac12,\tfrac3{10},\tfrac1{10}\big)$ \\
$B_4$ & 7 & $\big(\tfrac12,\tfrac5{14},\tfrac3{14},\tfrac1{14}\big)$ \\
$C_2$ & 3 & $\big(\tfrac13,\tfrac16\big)$ \\
$C_3$ & 4 & $\big(\tfrac38,\tfrac14,\tfrac18\big)$ \\
$C_4$ & 5 & $\big(\tfrac25,\tfrac3{10},\tfrac15,\tfrac1{10}\big)$ \\
$D_2$ & 2 & $\big(\tfrac12,0\big)$ \\
$D_3$ & 4 & $\big(\tfrac12,\tfrac14,0\big)$ \\
$D_4$ & 6 & $\big(\tfrac12,\tfrac13,\tfrac16,0\big)$ \\
$D_5$ & 8 & $\big(\tfrac12,\tfrac38,\tfrac14,\tfrac18,0\big)$ \\
\bottomrule
\end{tabular}
\caption{The class that ends at the origin: the limit of $u/\omega$ in the orthogonal basis,
up to the Weyl group (for $D_5$ the solution that we follow has, in addition, one component
shifted by $\omega$). In every case it agrees with $u_\text{basic}/\omega$, i.e., with the
$x_i$ of table~\ref{tab:basicsol}; for $C_N$ these are the components of
$\rho_\mathcal{W}/(2h^\vee)$.}
\label{tab:originlimits}
\end{table}

\clearpage

\section{Laufer's theory}
\label{sec:laufer}

Laufer's theory \cite{aspinwall-morrison} is a two-node quiver with
$\alg=\su{N}\oplus\su{2N}$, two adjoint chirals $\Phi$, $\Psi$ of $\su{2N}$, and two
bifundamentals $A\in(\bar{\mathbf{N}},\mathbf{2N})$ and
$B\in(\mathbf{N},\overline{\mathbf{2N}})$, with superpotential
\begin{equation}\label{eq:laufer-W}
    W=BA\Phi^2-\tfrac14\Phi^4+\Phi\Psi^2-\tfrac12(BA)^2\ .
\end{equation}
It is not toric, and so falls outside the classes treated in
\cite{GonzalezLezcano:2019nca,Lanir:2019abx,Benini:2020gjh,Amariti:2025vjd}. Marginality
of the four terms fixes the R-charges $r_\Phi=\tfrac12$, $r_\Psi=\tfrac34$ and
$r_A+r_B=1$. The only flavor symmetry is the baryonic $\U(1)_B$, under which $A$ and $B$
have charges $\pm1$. It does not mix with the R-symmetry \cite{Amariti:2021ubd}, so that
$r_A=r_B=\tfrac12$. The matter content is collected in table~\ref{tab:laufer-charges}.

\begin{table}[ht]
\centering
\renewcommand{\arraystretch}{1.25}
\begin{tabular}{@{}cccccc@{}}
\toprule
field & $\su{N}$ & $\su{2N}$ & $r_I$ & $\U(1)_B$ & $\Delta_I$ \\
\midrule
$\Phi$ & $\mathbf{1}$ & $\mathrm{adj}$ & $\tfrac12$ & $0$ & $\tfrac12(\omega-\tfrac\eta2)$ \\
$\Psi$ & $\mathbf{1}$ & $\mathrm{adj}$ & $\tfrac34$ & $0$ & $\tfrac34(\omega-\tfrac\eta2)$ \\
$A$ & $\bar{\mathbf{N}}$ & $\mathbf{2N}$ & $\tfrac12$ & $+1$ & $\tfrac12(\omega-\tfrac\eta2)+\xi_B$ \\
$B$ & $\mathbf{N}$ & $\overline{\mathbf{2N}}$ & $\tfrac12$ & $-1$ & $\tfrac12(\omega-\tfrac\eta2)-\xi_B$ \\
\bottomrule
\end{tabular}
\caption{Matter content of Laufer's theory, with R-charges, baryonic charges, and the
chemical potentials \eqref{eq:DeltaI} on the sheet $\eta$.}
\label{tab:laufer-charges}
\end{table}
In string theory, Laufer's theory is engineered by $N$ D3-branes probing the nontoric Calabi--Yau
singularity $x^2+y^3+wz^2+w^3y=0$ in $\cc^4$
\cite{aspinwall-morrison,collinucci-fazzi-valandro,Fazzi:2019gvt}, with gauge group
$\U(N)\times\U(2N)$. Both abelian factors are anomaly-free, since $A$ and $B$ carry
opposite charges under each. The diagonal one has no charged matter and decouples. The
relative one is infrared free, and survives as the baryonic symmetry $\U(1)_B$, dual to the
gauge field obtained by reducing the RR four-form on a three-cycle of the internal space
\cite{Witten:1998xy,Klebanov:1998hh}. At large $N$ the theory is dual to
AdS$_5\times\mathrm{SE}_5$, with $\mathrm{SE}_5$ the link of the singularity \cite{Fazzi:2019gvt}.
Its metric is not known explicitly, but its volume is: from
$a=\pi^3N^2/\big(4\,\mathrm{Vol}(\mathrm{SE}_5)\big)$ (which holds at large $N$ \cite{Gubser:1998vd}) and the central
charges \eqref{eq:acLaufer},
$\mathrm{Vol}(\mathrm{SE}_5)=\tfrac{128}{567}\pi^3$.

Two features set Laufer's theory apart. Its two sheets are related by no flavor rotation
(section~\ref{sub:sheets}), so that its BAEs on the black hole sheet ($\eta=\pm1$) are not those of the
canonical sheet ($\eta=0$) at any value of $\xi_B$. And on the canonical sheet its BAEs have no
isolated solutions. We write the BAEs on both sheets in
section~\ref{sub:laufereqs}. On the black hole sheet we do not classify their solutions. We
describe a class of them that reduces the BAEs to a single equation, the strings, and among
these the one we use, the basic solution (section~\ref{sub:isolauf}); its image under the
Bethe--Cardy map is \phantomsection\label{todo:lauferintro}the saddle at the origin, dual to the black hole
(section~\ref{sub:Cardymaplaufer}). What we know of the other solutions is collected in
section~\ref{sub:contlauf}. The entropy, and the contribution of the basic solution at
large $N$, are in section~\ref{sub:largeNlaufer}.

\subsection{The BAEs on the canonical and black hole sheets}
\label{sub:laufereqs}

\subsubsection{Bethe operators}
\label{subsub:lauferQ}

We take $G=(\SU(N)\times\SU(2N))/\zz_N$, with $\zz_N\ni \zeta\mapsto(\zeta,2\zeta)$ the center
elements that act trivially on the matter. Then $Z_\text{mat}(G)$ is trivial, so that
$\mathcal{S}_\text{gauge}$ is the Weyl group, and $L$ is generated by the coroots and by
$g\coloneqq(\omega^\vee_1,\omega^\vee_2)$, with $\omega^\vee_k$ the $k$-th fundamental
coweight of each node. On the sheet $\eta$, the
Bethe operators \eqref{eq:BAopstheta} take the form of \cite{Eghrari:2026hhq},
\begin{equation}\label{eq:lauferP}
    Q_i=(-1)^{s_i}\prod_I\prod_{\rho\in\mathcal{R}_I}
    P\big(\langle\rho,u\rangle+\Delta_I\big)^{\rho_i}\ ,\quad
    P(x)\coloneqq\frac{e^{-\pi ix^2/(\omega-\eta/2)+\pi ix}}{\theta_0(x;\omega)}\ ,
\end{equation}
with $\omega-\eta/2$ in place of $\omega$ in the exponent. In a basis of $L$ made of $g$
and of simple coroots, $(-1)^{s_i}=1$ along the coroots on both sheets, while along $g$
\begin{equation}\label{eq:laufersign}
    s_g=\tfrac12\sum_\rho\langle\rho,g\rangle^2=12(N-1)\quad(\eta\text{ even})\ ,\quad
    s_g=\langle2\rho_\mathcal{W},g\rangle=5(N-1)\quad(\eta\text{ odd})\ .
\end{equation}

Since $P(\omega-\tfrac\eta2-x)=P(x)\,\theta_0(x;\omega)/\theta_0(x+\tfrac\eta2;\omega)$
and $\Delta_A+\Delta_B=2\Delta_\Phi=\omega-\tfrac\eta2$, the factors of a weight $\rho$ of
$A$ and of the weight $-\rho$ of $B$ combine into $\mathcal{F}(\langle\rho,u\rangle+\Delta_A)^{\rho_i}$,
and those of opposite roots in $\Phi$ into $\mathcal{F}(\langle\alpha,u\rangle+\Delta_\Phi)^{\alpha_i}$,
with
\begin{equation}\label{eq:lauferF}
    \mathcal{F}(x)\coloneqq\frac{P(x)}{P(\omega-\tfrac\eta2-x)}
    =\frac{\theta_0(x+\tfrac\eta2;\omega)}{\theta_0(x;\omega)}\ .
\end{equation}
Those of opposite roots in $\Psi$ combine into $\mathcal{G}(\langle\alpha,u\rangle)^{\alpha_i}$,
with 
\begin{equation}
\mathcal{G}(x)\coloneqq \frac{P(x+\Delta_\Psi)}{P(-x+\Delta_\Psi)}    \ .
\end{equation}
Hence
\begin{equation}\label{eq:lauferQ}
    Q_i=(-1)^{s_i}\prod_{\alpha>0}\Big[\mathcal{F}\big(\langle\alpha,u\rangle+\Delta_\Phi\big)\,
    \mathcal{G}\big(\langle\alpha,u\rangle\big)\Big]^{\alpha_i}
    \prod_{\rho\in\mathcal{R}_A}\mathcal{F}\big(\langle\rho,u\rangle+\Delta_A\big)^{\rho_i}\ ,
\end{equation}
the first product running over the positive roots of $\su{2N}$.

Let $a^i$ and $b^k$, with $\sum_ia^i=\sum_kb^k=0$, be the eigenvalues of the $\su{N}$
and $\su{2N}$ holonomies in the fundamental representation, $b^{kl}\coloneqq b^k-b^l$,
and
\begin{subequations}\label{eq:lauferQtilde}
\begin{align}
    \tilde Q_k &\coloneqq\prod_{l\neq k}\mathcal{F}\big(b^{kl}+\Delta_\Phi\big)\,\mathcal{G}\big(b^{kl}\big)
    \prod_{i=1}^N \mathcal{F}\big(b^k-a^i+\Delta_A\big)\ ,\\
    \tilde R_i &\coloneqq\prod_{k=1}^{2N}\mathcal{F}\big(b^k-a^i+\Delta_A\big)^{-1}\ .
\end{align}
\end{subequations}
The Bethe operators along the coroots $e_k-e_l$ of $\su{2N}$ and $e_i-e_j$ of $\su{N}$
are $\tilde Q_k/\tilde Q_l$ and $\tilde R_i/\tilde R_j$, and along $g$
$(-1)^{s_g}\tilde R_1\tilde Q_1\tilde Q_2$. The BAEs are therefore
\begin{equation}\label{eq:lauferBAE}
    \tilde Q_k=\lambda\ ,\quad \tilde R_i=(-1)^{s_g}\lambda^{-2}\ ,\quad
    k=1,\ldots,2N\ ,\quad i=1,\ldots,N\ ,
\end{equation}
for some $\lambda\in\cc^\times$.

\subsubsection{Canonical sheet}
\label{subsub:lauferBAEcan}

At $\eta=0$, $\mathcal{F}=1$ identically: the factors of $A$, $B$ and $\Phi$ drop out, and those
of $\Psi$ give
\begin{equation}\label{eq:laufer-G}
    \mathcal{G}(x)=-i\,\frac{\theta_1(x+\tfrac{\omega}{4};\omega)}{\theta_4(x+\tfrac{\omega}{4};\omega)}\ ,
\end{equation}
with the Jacobi theta functions in the conventions of \cite{Eghrari:2026hhq}. Then
$\tilde R_i=1$, and the BAEs \eqref{eq:lauferBAE} reduce to
\begin{equation}\label{eq:lauferBAEcan}
    \prod_{l\neq k}\mathcal{G}\big(b^{kl}\big)=\lambda\ , \quad \lambda^2=1\ , \quad k=1,\ldots,2N\ .
\end{equation}
The left-hand side is $\tilde Q_k$, and $\lambda$ is the common value that the BAEs along
the coroots of $\su{2N}$ impose on all of those Bethe operators. Since $\mathcal{G}(-x)=\mathcal{G}(x)^{-1}$,
the product of the $\tilde Q_k$ is one, so that $\lambda^{2N}=1$. All these values are
allowed in the simply connected form; the equation along $g$ keeps only $\lambda=\pm1$.
Neither $\xi_B$ nor the $\su{N}$ holonomies appear, so that the latter are free.

\begin{figure}[ht!]
\centering
\begin{tikzpicture}[x={(4cm,0cm)},y={(1.1cm,3.2cm)},
  torus/.style={draw=black!70,thick,fill=black!3},
  dot/.style={circle,fill,inner sep=1.6pt},
  ctr/.style={cross out,draw,thick,inner sep=1.6pt},
  pair/.style={very thick,line cap=round}]
\begin{scope}
  \path[torus] (0,0)--(1,0)--(1,1)--(0,1)--cycle;
  \node[below left] at (0,0) {\small $0$};
  \node[below] at (1,0) {\small $1$};
  \node[left] at (0,1) {\small $\omega$};
  \draw[pair,blue!25] (0.40,0.20)--(0.40,0.70);
  \node[dot,blue!25] at (0.40,0.20) {}; \node[dot,blue!25] at (0.40,0.70) {};
  \draw[->,blue!50,thick,shorten >=3pt,shorten <=3pt] (0.20,0.33)--(0.40,0.45);
  \draw[pair,blue!70!black] (0.20,0.08)--(0.20,0.58);
  \node[dot,blue!70!black] at (0.20,0.08) {}; \node[dot,blue!70!black] at (0.20,0.58) {};
  \node[ctr,blue!70!black] at (0.20,0.33) {};
  \node[left,blue!70!black] at (0.20,0.33) {\small $\beta_1$};
  \draw[pair,red!70!black] (0.66,0.28)--(0.66,0.78);
  \node[dot,red!70!black] at (0.66,0.28) {}; \node[dot,red!70!black] at (0.66,0.78) {};
  \node[ctr,red!70!black] at (0.66,0.53) {};
  \node[right,red!70!black] at (0.66,0.53) {\small $\beta_2$};
  \node[left,red!70!black] at (0.66,0.68) {\small $\omega/2$};
  \draw[pair,green!50!black] (0.88,0.74)--(0.88,1);
  \draw[pair,green!50!black] (0.88,0)--(0.88,0.24);
  \node[dot,green!50!black] at (0.88,0.74) {}; \node[dot,green!50!black] at (0.88,0.24) {};
  \node[ctr,green!50!black] at (0.88,0.99) {};
  \node[above,green!50!black] at (0.88,1) {\small $\beta_3$};
  \node at (0.5,-0.25) {\small (a) $\mathfrak{su}(2N)$ eigenvalues};
\end{scope}
\begin{scope}[xshift=7.4cm]
  \path[torus] (0,0)--(1,0)--(1,1)--(0,1)--cycle;
  \node[below left] at (0,0) {\small $0$};
  \node[below] at (1,0) {\small $1$};
  \node[left] at (0,1) {\small $\omega$};
  \node[dot] at (0.22,0.70) {}; \node[dot] at (0.55,0.25) {}; \node[dot] at (0.80,0.62) {};
  \node at (0.5,-0.25) {\small (b) $\mathfrak{su}(N)$ eigenvalues};
\end{scope}
\end{tikzpicture}
\caption{The continuous family \eqref{eq:lauferfamily} on the canonical sheet, pictured for $N=3$.
The eigenvalues of the two holonomies are drawn as points on the torus $E$, the
parallelogram with opposite sides identified. (a) The eigenvalues of the $\su{2N}$
holonomy come in $N$ pairs, two points a half-period $\omega/2$ apart; the third pair
wraps around $E$. Each pair can be moved rigidly, as the first one shows, as long as the
centers $\beta_k$ of the pairs sum to zero. (b) The eigenvalues of the $\su{N}$ holonomy
are free.}
\label{fig:lauferfamily}
\end{figure}
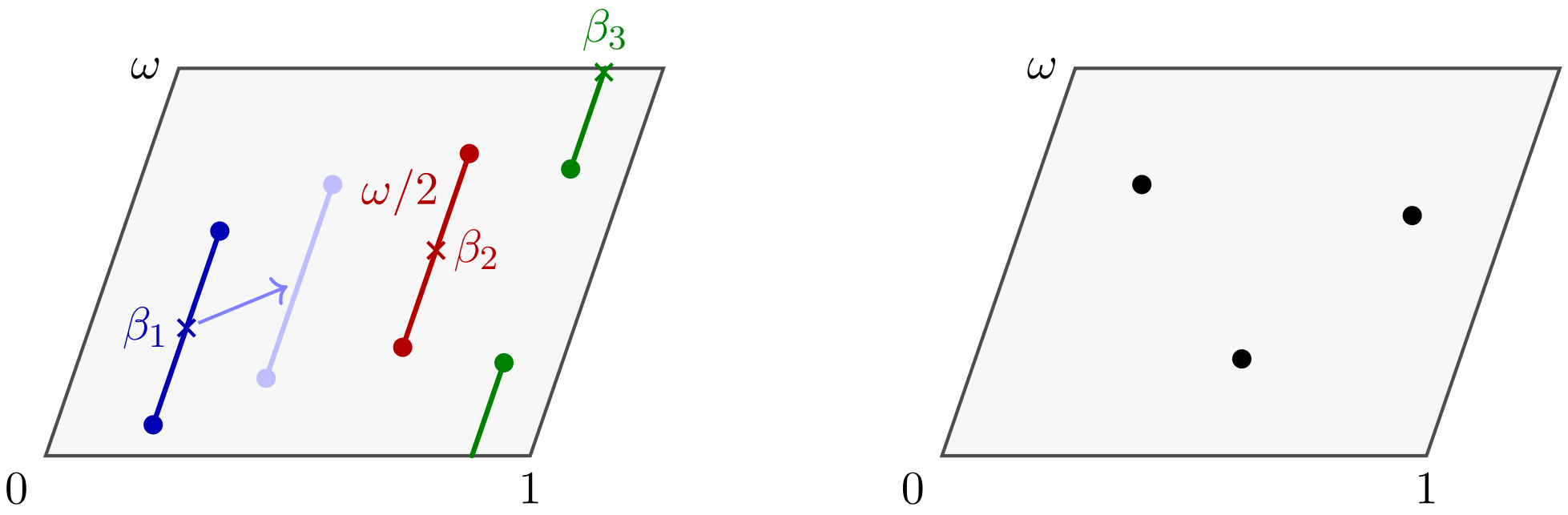

These equations can be solved exactly.\footnote{To prove this, consider the function $    \Pi(z)\coloneqq\prod_{l=1}^{2N}\mathcal{G}\big(z-b^l\big)$. Since $\mathcal{G}$ is invariant under a shift of its argument by $\omega$, and changes sign
under a shift by one, $\Pi$ is elliptic. Since $\mathcal{G}(0)=1$, its value at $b^k$ is
$\tilde Q_k$: the BAEs state that $\Pi$ takes the value $\lambda$ at every $b^k$. Finally,
$\mathcal{G}(x)\,\mathcal{G}(x+\tfrac\omega2)=-1$ gives $\Pi(z+\tfrac\omega2)=1/\Pi(z)$, so
that $\Pi$ also takes the value $1/\lambda=\lambda$ at every $b^k+\tfrac\omega2$.

Take the $b^k$ distinct, and away from the zeros and poles of $\mathcal{G}$. If $\Pi$ is
not constant, it takes each value as many times as it has poles, and it has at most $2N$
of them. It then takes the value $\lambda$ at the $2N$ points $b^k$ and nowhere else, so
that the points $b^k+\tfrac\omega2$ are again the $b^k$. This makes the zeros of $\Pi$, at
the $b^l-\tfrac\omega4$, coincide with its poles, at the $b^l+\tfrac\omega4$, and $\Pi$ is
constant after all. Hence $\Pi$ is constant, which happens exactly when its zeros and poles
cancel, i.e., for the configurations \eqref{eq:lauferfamily}. Note that, in the simply
connected form, the values $\lambda^2\neq1$ are allowed too. Then $\Pi$ cannot be constant,
and Abel's theorem requires the zeros of $\Pi-\lambda$, at the $b^k$, and its poles, at the
$b^l+\tfrac\omega4$, to have the same sum up to periods. This holds only for even $N$. At
$N=2$ such solutions exist, with $\lambda^2=-1$, and form a one-dimensional family.} The eigenvalues of the
$\su{2N}$ holonomy must come in $N$ pairs, the two members of each pair being a
half-period apart:
\begin{equation}\label{eq:lauferfamily}
    b=\big(\beta_1-\tfrac\omega4,\,\beta_1+\tfrac\omega4,\,\beta_2-\tfrac\omega4,\,\beta_2+\tfrac\omega4\, ,\ldots,\,
    \beta_N-\tfrac\omega4,\,\beta_N+\tfrac\omega4\big)\ ,\qquad
    \sum_k\beta_k=0\ ,
\end{equation}
up to the Weyl group and to shifts in $L+\omega L$. Each pair can be moved rigidly on $E$
(figure~\ref{fig:lauferfamily}): a solution amounts to a choice of the centers $\beta_k$
of the pairs, subject only to their vanishing sum, together with a choice of the
$\su{N}$ holonomy, which is free. The family is thus a copy of $E^{2(N-1)}$, parameterized by the centers $\beta_k$ and by the
$\su{N}$ holonomy $a$.

The Bethe Ansatz formula \eqref{eq:index-finite} does not apply to it, for two reasons.
The solutions are not isolated, and $\mathcal{Z}$ is singular along them: in each pair,
the factor $\tilde\Gamma(b^{2k-1}-b^{2k}+\Delta_\Phi;\omega)=\tilde\Gamma(0;\omega)$ of $\Phi$
has a pole, so that $\mathcal{Z}$ has a simple pole in each of the $N$ directions
transverse to the family.

\subsubsection{Black hole sheet}
\label{subsub:lauferBAEbh}

At $\eta=\pm1$, all four chirals enter the equations, through
\begin{equation}\label{eq:lauferFGbh}
    \mathcal{F}(x)=i\,\frac{\theta_2(x;\omega)}{\theta_1(x;\omega)}\ ,\quad
    \mathcal{G}(x)=e^{-\pi i\eta/8}\,
    \frac{\theta_2(x+\tfrac{\omega}{4}-\tfrac{\eta}{8};\omega)}
         {\theta_4(x+\tfrac{\omega}{4}-\tfrac{3\eta}{8};\omega)}\ ,
\end{equation}
and the BAEs are \eqref{eq:lauferBAE} with $(-1)^{s_g}=(-1)^{N-1}$. They involve $\xi_B$
and the $\su{N}$ holonomies, and are not the canonical ones at any value of $\xi_B$
(section~\ref{sub:sheets}).

\subsection{Strings and the basic solution}
\label{sub:isolauf}

The BAEs on the black hole sheet cannot be solved in closed form, and we do not classify
their solutions. (The full set of solutions can be obtained with the methods of \cite{Eghrari:2026hhq}.) The black hole requires one of them, and it belongs to a class that reduces
the BAEs to a single equation.

\subsubsection{Strings}
\label{subsub:lauferstrings}

\begin{figure}[ht]
\centering
\begin{tikzpicture}[x={(4cm,0cm)},y={(1.1cm,3.2cm)},
  torus/.style={draw=black!70,thick,fill=black!3},
  dot/.style={circle,fill,inner sep=1.6pt},
  str/.style={thick,densely dotted},
  sarrow/.style={->,thick,shorten >=3pt,shorten <=3pt}]
\begin{scope}
  \path[torus] (0,0)--(1,0)--(1,1)--(0,1)--cycle;
  \node[below left] at (0,0) {\small $0$};
  \node[below] at (1,0) {\small $1$};
  \node[left] at (0,1) {\small $\omega$};
  \draw[sarrow,blue!70!black] (0.08,0.12)--(0.413,0.453);
  \node[above left,blue!70!black] at (0.25,0.29) {\small $s$};
  \draw[str,blue!70!black] (0.413,0.453)--(0.747,0.787);
  \foreach \p in {(0.08,0.12),(0.413,0.453),(0.747,0.787)} \node[dot,blue!70!black] at \p {};
  \draw[str,red!70!black] (0.42,0.02)--(0.753,0.353)--(1,0.6);
  \draw[str,red!70!black] (0,0.6)--(0.087,0.687);
  \foreach \p in {(0.42,0.02),(0.753,0.353),(0.087,0.687)} \node[dot,red!70!black] at \p {};
  \draw[<->,thick,black!60,dashed,shorten >=4pt,shorten <=4pt] (0.08,0.12)--(0.42,0.02);
  \node at (0.5,-0.25) {\small (a) $\mathfrak{su}(2N)$ eigenvalues};
\end{scope}
\begin{scope}[xshift=7.4cm]
  \path[torus] (0,0)--(1,0)--(1,1)--(0,1)--cycle;
  \node[below left] at (0,0) {\small $0$};
  \node[below] at (1,0) {\small $1$};
  \node[left] at (0,1) {\small $\omega$};
  \draw[sarrow] (0.22,0.5)--(0.553,0.833);
  \node[above left] at (0.39,0.67) {\small $s$};
  \draw[str] (0.553,0.833)--(0.72,1);
  \draw[str] (0.72,0)--(0.887,0.167);
  \foreach \p in {(0.22,0.5),(0.553,0.833),(0.887,0.167)} \node[dot] at \p {};
  \node at (0.5,-0.25) {\small (b) $\mathfrak{su}(N)$ eigenvalues};
\end{scope}
\end{tikzpicture}
\caption{A string solution on the black hole sheet, pictured for $N=3$ and $s=\tfrac{1+\omega}{3}$,
with the eigenvalues drawn as points on the torus $E$. (a) The eigenvalues of the
$\su{2N}$ holonomy form two strings of $N$ points spaced by $s$; the second one wraps
around $E$. Their relative position (dashed) is fixed by the one remaining equation.
(b) The eigenvalues of the $\su{N}$ holonomy form a single string, which also wraps
around $E$.}
\label{fig:lauferstrings}
\end{figure}
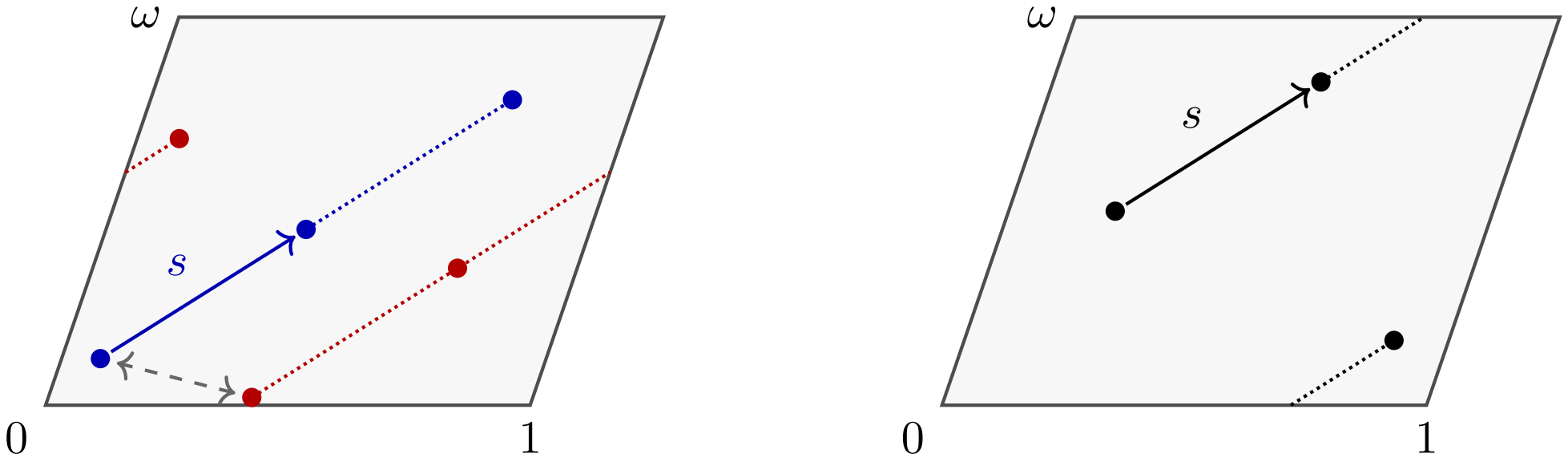

Let $s$ be a point of order $N$ on $E$. The eigenvalues of the $\su{N}$ holonomy form a
string, $N$ points spaced by $s$, and those of the $\su{2N}$ holonomy form two such strings
(figure~\ref{fig:lauferstrings}). A shift of all eigenvalues by $s$ is the action of the
center $\zz_N$, which acts trivially on the matter, and it maps each string to itself up to
a permutation. The strings are thus fixed by a symmetry of the BAEs, all but one of which
reduce to discrete conditions. Tracelessness leaves one continuous parameter, the relative
position of the two strings of $\su{2N}$ eigenvalues, and the last equation fixes it. These
solutions are the analogue of those of Hong and Liu for $\mathcal{N}=4$ SYM
\cite{Hong:2018viz}, whose eigenvalues form a single string.

\subsubsection{The basic solution and the true one}
\label{subsub:lauferbasicapp}

The basic solution \eqref{eq:lauferbasic} is a configuration of this kind, with
$s=\omega/N$. The $a^i$ form a string, and the $b^l$ form two, one for odd and one for even
$l$, at a distance $\omega/(2N)$ from each other. It is not a solution: the last equation fixes
that distance to a value which is not exactly $\omega/(2N)$. For $\mathcal{N}=4$ SYM with
gauge algebra $\su{N}$ there is a single string and no such equation, and the basic solution
is exact \cite{Hong:2018viz}.

The true solution $\hat u$ next to it (section~\ref{subsub:lauferbasic}) is again a string.
Indeed the shift of all eigenvalues by $\omega/N$, followed by the permutation that undoes
it on $u_\text{basic}$, is a symmetry of the BAEs that fixes $u_\text{basic}$. It maps
$\hat u$ to a solution at the same distance from $u_\text{basic}$, which is $\hat u$ itself,
the solution next to $u_\text{basic}$ being unique (appendix~\ref{sub:seedproof}). Hence
\begin{equation}\label{eq:laufertrue}
    \hat a^i=a^i\ ,\qquad \hat b^l=b^l+(-1)^l\,\frac d2\ ,
\end{equation}
with $a^i$ and $b^l$ as in \eqref{eq:lauferbasic}. The eigenvalues of the $\su{N}$ holonomy
do not move, and the displacement $\delta$ of section~\ref{subsub:lauferbasic} is a single
number $d$, the correction to the distance between the two strings. It is nonperturbative in $\varepsilon$ and exponentially small in $N$, with the rate \eqref{eq:kappaLaufer}; at $\xi_B=0$ we find
\begin{equation}\label{eq:lauferd}
    |d|\simeq\frac{\varepsilon}{\pi N}\,|\tilde q|^{N/4}\ ,\qquad
    \tilde q=e^{-2\pi i/\omega}\ .
\end{equation}
This is the solution whose contribution we evaluate in section~\ref{sub:lauferlargeN}.

On the canonical sheet, \eqref{eq:lauferbasic} is a point of the family
\eqref{eq:lauferfamily}, since $b^{l+N}-b^l=\omega/2$.

\subsection{The Bethe--Cardy map of the basic solution}
\label{sub:Cardymaplaufer}

The Cardy-like limit of Laufer's theory was studied in \cite{Amariti:2021ubd}. Its dominant
saddles are the origin, at which the holonomies of both nodes vanish, and its images under
$Z_\text{mat}(\widetilde G)$, at which they sit at a common point $m/N$: $N$ points in all,
which give $\Gamma_Z=N$ in \eqref{eq:ABCDcardy}. At each of them the first-order correction,
$u^{(1)}$ in \eqref{eq:uexp}, is free up to tracelessness on each node
\cite[Eq.~(4.52)]{Amariti:2021ubd}. A second saddle, with the $\su{2N}$ holonomy shifted by
$\tfrac12$ with respect to the $\su{N}$ one, is subleading \phantomsection\label{todo:amaritisecond}in the region of chemical
potentials considered there \cite[Eq.~(4.55)]{Amariti:2021ubd}, but not everywhere
(section~\ref{sub:laufernumerics}).

The true solution \eqref{eq:laufertrue} lands on the origin: up to $d$, all its eigenvalues
are proportional to $\omega=\varepsilon\,\varpi$. Hence
\begin{equation}\label{eq:lauferbasicCardy}
    \hat u^{(0)}=0\ ,\qquad
    \hat u^{(1)}=\left(\frac{2i-1-N}{2N}\,,\ \frac{2l-1-2N}{4N}\right)\ ,
\end{equation}
and all higher orders vanish, the remainder $d$ being nonperturbative in $\varepsilon$. Of the first-order data, over which the Cardy-like analysis integrates, the
BAEs select one point: on each node, the Weyl vector divided by the dual
Coxeter number. The true solution is thus the Bethe preimage of the black hole, as the basic
solution of Hong and Liu is for $\mathcal{N}=4$ SYM.

\subsection{Other solutions}
\label{sub:contlauf}

We have not classified the solutions of the BAEs on the black hole sheet. Our results rely
on them only through the assumption that the solution above dominates
(section~\ref{sec:basic}). The other strings are found by solving one equation for each
$s$, and the solutions that are not strings, isolated or not, can be looked for at small
$N$, with the polynomial method of \cite{Eghrari:2026hhq} or by a Newton search.

We have done so at $N=2$, by a Newton search on both sheets, at the sample values
$\omega=0.13+0.9\,i$ and $\xi_B=0.071+0.013\,i$. Three facts emerge. First, every isolated
solution at which $\mathcal{Z}$ does not vanish is a string. On each sheet there are 28 of
them up to the Weyl group, equally divided between $s=\tfrac\omega2$ and
$s=\tfrac{1+\omega}{2}$, and none has $s=\tfrac12$. Second, \phantomsection\label{todo:contlauf}among the strings that we could follow to
$\varepsilon\to0$ (section~\ref{sub:laufernumerics}), only one reaches the origin: the true
solution \eqref{eq:laufertrue}. Those with $s=\tfrac\omega2$ also send the $\su{2}$ eigenvalues to zero, but not those of $\su{4}$,
which end at another common point or split between two; those with $s=\tfrac{1+\omega}{2}$
spread the eigenvalues of both nodes along the real period. Third, there are also
one-dimensional families of solutions, which are not strings, along which $H$ vanishes
while $\mathcal{Z}$ is generically finite. They cannot be neglected: the isolated solutions
alone give a result several orders of magnitude larger than the index, computed from
\eqref{eq:int_formula}, on both sheets. At $N=3$ a partial search finds strings for every
class of $s$, but also isolated solutions that are not strings, and again continuous
families.

On the black hole sheet as on the canonical one (section~\ref{subsub:lauferBAEcan}), the
Bethe Ansatz formula must therefore be amended at small $N$ to include the families, by a
prescription that is not known in general. Whether they still matter at large $N$ is not
known either; that they do not, at leading order, is part of our assumption.

\clearpage
\small
\bibliography{baes}

\providecommand{\href}[2]{#2}\begin{thebibliography}{100}

\bibitem{Strominger:1996sh}
A.~Strominger and C.~Vafa, ``{Microscopic origin of the Bekenstein-Hawking entropy},'' {\em Phys. Lett. B} {\bf 379} (1996) 99--104, \href{http://arXiv.org/abs/hep-th/9601029}{{\tt hep-th/9601029}}.

\bibitem{Bekenstein:1973ur}
J.~D. Bekenstein, ``{Black holes and entropy},'' {\em Phys. Rev. D} {\bf 7} (1973) 2333--2346.

\bibitem{Hawking:1975vcx}
S.~W. Hawking, ``{Particle Creation by Black Holes},'' {\em Commun. Math. Phys.} {\bf 43} (1975) 199--220.

\bibitem{Gutowski:2004ez}
J.~B. Gutowski and H.~S. Reall, ``{Supersymmetric AdS$_5$ black holes},'' {\em JHEP} {\bf 02} (2004) 006, \href{http://arXiv.org/abs/hep-th/0401042}{{\tt hep-th/0401042}}.

\bibitem{Gutowski:2004yv}
J.~B. Gutowski and H.~S. Reall, ``{General supersymmetric AdS$_5$ black holes},'' {\em JHEP} {\bf 04} (2004) 048, \href{http://arXiv.org/abs/hep-th/0401129}{{\tt hep-th/0401129}}.

\bibitem{Chong:2005da}
Z.~W. Chong, M.~Cvetic, H.~Lu, and C.~N. Pope, ``{Five-dimensional gauged supergravity black holes with independent rotation parameters},'' {\em Phys. Rev. D} {\bf 72} (2005) 041901, \href{http://arXiv.org/abs/hep-th/0505112}{{\tt hep-th/0505112}}.

\bibitem{Chong:2005hr}
Z.-W. Chong, M.~Cvetic, H.~Lu, and C.~Pope, ``{General non-extremal rotating black holes in minimal five-dimensional gauged supergravity},'' {\em Phys. Rev. Lett.} {\bf 95} (2005) 161301, \href{http://arXiv.org/abs/hep-th/0506029}{{\tt hep-th/0506029}}.

\bibitem{Kunduri:2006ek}
H.~K. Kunduri, J.~Lucietti, and H.~S. Reall, ``{Supersymmetric multi-charge AdS$_5$ black holes},'' {\em JHEP} {\bf 04} (2006) 036, \href{http://arXiv.org/abs/hep-th/0601156}{{\tt hep-th/0601156}}.

\bibitem{Kinney:2005ej}
J.~Kinney, J.~M. Maldacena, S.~Minwalla, and S.~Raju, ``{An Index for 4 dimensional super conformal theories},'' {\em Commun. Math. Phys.} {\bf 275} (2007) 209--254, \href{http://arXiv.org/abs/hep-th/0510251}{{\tt hep-th/0510251}}.

\bibitem{Romelsberger:2005eg}
C.~Romelsberger, ``{Counting chiral primaries in N=1, d=4 superconformal field theories},'' {\em Nucl. Phys. B} {\bf 747} (2006) 329--353, \href{http://arXiv.org/abs/hep-th/0510060}{{\tt hep-th/0510060}}.

\bibitem{Dolan:2008qi}
F.~A. Dolan and H.~Osborn, ``{Applications of the Superconformal Index for Protected Operators and q-Hypergeometric Identities to N=1 Dual Theories},'' {\em Nucl. Phys. B} {\bf 818} (2009) 137--178, \href{http://arXiv.org/abs/0801.4947}{{\tt 0801.4947}}.

\bibitem{Benini:2015eyy}
F.~Benini, K.~Hristov, and A.~Zaffaroni, ``{Black hole microstates in AdS$_4$ from supersymmetric localization},'' {\em JHEP} {\bf 05} (2016) 054, \href{http://arXiv.org/abs/1511.04085}{{\tt 1511.04085}}.

\bibitem{Benini:2016rke}
F.~Benini, K.~Hristov, and A.~Zaffaroni, ``{Exact microstate counting for dyonic black holes in AdS$_4$},'' {\em Phys. Lett. B} {\bf 771} (2017) 462--466, \href{http://arXiv.org/abs/1608.07294}{{\tt 1608.07294}}.

\bibitem{Cabo-Bizet:2018ehj}
A.~Cabo-Bizet, D.~Cassani, D.~Martelli, and S.~Murthy, ``{Microscopic origin of the Bekenstein-Hawking entropy of supersymmetric AdS$_5$ black holes},'' {\em JHEP} {\bf 10} (2019) 062, \href{http://arXiv.org/abs/1810.11442}{{\tt 1810.11442}}.

\bibitem{Choi:2018hmj}
S.~Choi, J.~Kim, S.~Kim, and J.~Nahmgoong, ``{Large AdS black holes from QFT},'' \href{http://arXiv.org/abs/1810.12067}{{\tt 1810.12067}}.

\bibitem{Benini:2018ywd}
F.~Benini and E.~Milan, ``{Black Holes in 4D $\mathcal{N}$=4 Super-Yang-Mills Field Theory},'' {\em Phys. Rev. X} {\bf 10} (2020), no.~2, 021037, \href{http://arXiv.org/abs/1812.09613}{{\tt 1812.09613}}.

\bibitem{Witten:1998xy}
E.~Witten, ``{Baryons and branes in anti-de Sitter space},'' {\em JHEP} {\bf 07} (1998) 006, \href{http://arXiv.org/abs/hep-th/9805112}{{\tt hep-th/9805112}}.

\bibitem{Aharony:1999ti}
O.~Aharony, S.~S. Gubser, J.~M. Maldacena, H.~Ooguri, and Y.~Oz, ``{Large N field theories, string theory and gravity},'' {\em Phys. Rept.} {\bf 323} (2000) 183--386, \href{http://arXiv.org/abs/hep-th/9905111}{{\tt hep-th/9905111}}.

\bibitem{Cabo-Bizet:2019eaf}
A.~Cabo-Bizet and S.~Murthy, ``{Supersymmetric phases of 4d $\mathcal{N}=4$ SYM at large $N$},'' {\em JHEP} {\bf 09} (2020) 184, \href{http://arXiv.org/abs/1909.09597}{{\tt 1909.09597}}.

\bibitem{Cabo-Bizet:2020ewf}
A.~Cabo-Bizet, ``{From multi-gravitons to Black holes: The role of complex saddles},'' \href{http://arXiv.org/abs/2012.04815}{{\tt 2012.04815}}.

\bibitem{Cabo-Bizet:2020nkr}
A.~Cabo-Bizet, D.~Cassani, D.~Martelli, and S.~Murthy, ``{The large-$N$ limit of the 4d $\mathcal{N}=1$ superconformal index},'' {\em JHEP} {\bf 11} (2020) 150, \href{http://arXiv.org/abs/2005.10654}{{\tt 2005.10654}}.

\bibitem{Goldstein:2020yvj}
K.~Goldstein, V.~Jejjala, Y.~Lei, S.~van Leuven, and W.~Li, ``{Residues, modularity, and the Cardy limit of the 4d $ \mathcal{N} $ = 4 superconformal index},'' {\em JHEP} {\bf 04} (2021) 216, \href{http://arXiv.org/abs/2011.06605}{{\tt 2011.06605}}.

\bibitem{Jejjala:2021hlt}
V.~Jejjala, Y.~Lei, S.~van Leuven, and W.~Li, ``{SL(3, {\ensuremath{\mathbb{Z}}}) Modularity and New Cardy limits of the $ \mathcal{N} $ = 4 superconformal index},'' {\em JHEP} {\bf 11} (2021) 047, \href{http://arXiv.org/abs/2104.07030}{{\tt 2104.07030}}.

\bibitem{Imamura:2021ytr}
Y.~Imamura, ``{Finite-$N$ superconformal index via the AdS/CFT correspondence},'' {\em PTEP} {\bf 2021} (2021), no.~12, 123B05, \href{http://arXiv.org/abs/2108.12090}{{\tt 2108.12090}}.

\bibitem{Gaiotto:2021xce}
D.~Gaiotto and J.~H. Lee, ``{The giant graviton expansion},'' {\em JHEP} {\bf 08} (2024) 025, \href{http://arXiv.org/abs/2109.02545}{{\tt 2109.02545}}.

\bibitem{Murthy:2022ien}
S.~Murthy, ``{Unitary matrix models, free fermions, and the giant graviton expansion},'' {\em Pure Appl. Math. Quart.} {\bf 19} (2023), no.~1, 299--340, \href{http://arXiv.org/abs/2202.06897}{{\tt 2202.06897}}.

\bibitem{Lee:2022vig}
J.~H. Lee, ``{Exact stringy microstates from gauge theories},'' {\em JHEP} {\bf 11} (2022) 137, \href{http://arXiv.org/abs/2204.09286}{{\tt 2204.09286}}.

\bibitem{Arai:2019aou}
R.~Arai, S.~Fujiwara, Y.~Imamura, and T.~Mori, ``{Finite $N$ corrections to the superconformal index of toric quiver gauge theories},'' {\em PTEP} {\bf 2020} (2020), no.~4, 043B09, \href{http://arXiv.org/abs/1911.10794}{{\tt 1911.10794}}.

\bibitem{Arai:2019wgv}
R.~Arai, S.~Fujiwara, Y.~Imamura, and T.~Mori, ``{Finite $N$ corrections to the superconformal index of orbifold quiver gauge theories},'' {\em JHEP} {\bf 10} (2019) 243, \href{http://arXiv.org/abs/1907.05660}{{\tt 1907.05660}}.

\bibitem{Arai:2019xmp}
R.~Arai and Y.~Imamura, ``{Finite $N$ Corrections to the Superconformal Index of S-fold Theories},'' {\em PTEP} {\bf 2019} (2019), no.~8, 083B04, \href{http://arXiv.org/abs/1904.09776}{{\tt 1904.09776}}.

\bibitem{Arai:2020uwd}
R.~Arai, S.~Fujiwara, Y.~Imamura, T.~Mori, and D.~Yokoyama, ``{Finite-$N$ corrections to the M-brane indices},'' {\em JHEP} {\bf 11} (2020) 093, \href{http://arXiv.org/abs/2007.05213}{{\tt 2007.05213}}.

\bibitem{GonzalezLezcano:2026wje}
A.~Gonz{\'a}lez~Lezcano, L.~A. Pando~Zayas, and A.~Ray, ``{The giant graviton expansion in AdS$_5\times$SE$_5$},'' \href{http://arXiv.org/abs/2607.02658}{{\tt 2607.02658}}.

\bibitem{Deddo:2025lfm}
E.~Deddo, S.~Jayaprakash, J.~T. Liu, and L.~A. Pando~Zayas, ``{Quantized giant gravitons as the periodic table of supersymmetric states: D3, M2 and M5},'' {\em JHEP} {\bf 05} (2026) 065, \href{http://arXiv.org/abs/2509.18252}{{\tt 2509.18252}}.

\bibitem{Beccaria:2023hip}
M.~Beccaria and A.~Cabo-Bizet, ``{Large black hole entropy from the giant brane expansion},'' \href{http://arXiv.org/abs/2308.05191}{{\tt 2308.05191}}.

\bibitem{Fujiwara:2023bdc}
S.~Fujiwara, Y.~Imamura, T.~Mori, S.~Murayama, and D.~Yokoyama, ``{Simple-Sum Giant Graviton Expansions for Orbifolds and Orientifolds},'' {\em PTEP} {\bf 2024} (2024), no.~2, 023B02, \href{http://arXiv.org/abs/2310.03332}{{\tt 2310.03332}}.

\bibitem{Closset:2017bse}
C.~Closset, H.~Kim, and B.~Willett, ``{$\mathcal{N}=1$ supersymmetric indices and the four-dimensional A-model},'' {\em JHEP} {\bf 08} (2017) 090, \href{http://arXiv.org/abs/1707.05774}{{\tt 1707.05774}}.

\bibitem{Benini:2018mlo}
F.~Benini and E.~Milan, ``{A Bethe Ansatz type formula for the superconformal index},'' {\em Commun. Math. Phys.} {\bf 376} (2020), no.~2, 1413--1440, \href{http://arXiv.org/abs/1811.04107}{{\tt 1811.04107}}.

\bibitem{Hosseini:2016cyf}
S.~M. Hosseini, A.~Nedelin, and A.~Zaffaroni, ``{The Cardy limit of the topologically twisted index and black strings in AdS$_5$},'' {\em JHEP} {\bf 04} (2017) 014, \href{http://arXiv.org/abs/1611.09374}{{\tt 1611.09374}}.

\bibitem{Hong:2018viz}
J.~Hong and J.~T. Liu, ``{The topologically twisted index of $\mathcal{N}=4$ super-Yang-Mills on $T^2 \times S^2$ and the elliptic genus},'' {\em JHEP} {\bf 07} (2018) 018, \href{http://arXiv.org/abs/1804.04592}{{\tt 1804.04592}}.

\bibitem{Benini:2021ano}
F.~Benini and G.~Rizi, ``{Superconformal index of low-rank gauge theories via the Bethe Ansatz},'' {\em JHEP} {\bf 05} (2021) 061, \href{http://arXiv.org/abs/2102.03638}{{\tt 2102.03638}}.

\bibitem{GonzalezLezcano:2021nzk}
A.~Gonz\'alez~Lezcano, J.~Hong, J.~T. Liu, and L.~A. Pando~Zayas, ``{The Bethe-Ansatz approach to the $\mathcal{N}=4$ superconformal index at finite rank},'' {\em JHEP} {\bf 06} (2021) 126, \href{http://arXiv.org/abs/2101.12233}{{\tt 2101.12233}}.

\bibitem{Lanir:2019abx}
A.~Lanir, A.~Nedelin, and O.~Sela, ``{Black hole entropy function for toric theories via Bethe Ansatz},'' {\em JHEP} {\bf 04} (2020) 091, \href{http://arXiv.org/abs/1908.01737}{{\tt 1908.01737}}.

\bibitem{GonzalezLezcano:2019nca}
A.~Gonz{\'a}lez~Lezcano and L.~A. Pando~Zayas, ``{Microstate counting via Bethe Ans{\"a}tze in the 4d $ \mathcal{N} $ = 1 superconformal index},'' {\em JHEP} {\bf 03} (2020) 088, \href{http://arXiv.org/abs/1907.12841}{{\tt 1907.12841}}.

\bibitem{Benini:2020gjh}
F.~Benini, E.~Colombo, S.~Soltani, A.~Zaffaroni, and Z.~Zhang, ``{Superconformal indices at large $N$ and the entropy of AdS$_5\times$SE$_5$ black holes},'' {\em Class. Quant. Grav.} {\bf 37} (2020), no.~21, 215021, \href{http://arXiv.org/abs/2005.12308}{{\tt 2005.12308}}.

\bibitem{Fazzi:2026fao}
M.~Fazzi and K.~Krawczyk, ``{The $\mathcal{N}=4$ Bethe Ansatz beyond $\mathrm{SU}(N)$},'' \href{http://arXiv.org/abs/2608.18209}{{\tt 2608.18209}}.

\bibitem{Eghrari:2026hhq}
A.~Eghrari, M.~Fazzi, and K.~Krawczyk, ``{A polynomial method for solving the Bethe Ansatz equations},'' \href{http://arXiv.org/abs/2612.11902}{{\tt 2612.11902}}.

\bibitem{Aharony:2021zkr}
O.~Aharony, F.~Benini, O.~Mamroud, and E.~Milan, ``{A gravity interpretation for the Bethe Ansatz expansion of the $\mathcal{N}=4$ SYM index},'' {\em Phys. Rev. D} {\bf 104} (2021) 086026, \href{http://arXiv.org/abs/2104.13932}{{\tt 2104.13932}}.

\bibitem{Aharony:2024ntg}
O.~Aharony, O.~Mamroud, S.~Nowik, and M.~Weissman, ``{Bethe Ansatz for the superconformal index with unequal angular momenta},'' {\em Phys. Rev. D} {\bf 109} (2024), no.~8, 085015, \href{http://arXiv.org/abs/2402.03977}{{\tt 2402.03977}}.

\bibitem{GonzalezLezcano:2020yeb}
A.~Gonz\'alez~Lezcano, J.~Hong, J.~T. Liu, and L.~A. Pando~Zayas, ``{Sub-leading structures in superconformal indices: subdominant saddles and logarithmic contributions},'' {\em JHEP} {\bf 01} (2021) 001, \href{http://arXiv.org/abs/2007.12604}{{\tt 2007.12604}}.

\bibitem{Mamroud:2022msu}
O.~Mamroud, ``{The SUSY index beyond the Cardy limit},'' {\em JHEP} {\bf 01} (2024) 111, \href{http://arXiv.org/abs/2212.11925}{{\tt 2212.11925}}.

\bibitem{ArabiArdehali:2019orz}
A.~Arabi~Ardehali, J.~Hong, and J.~T. Liu, ``{Asymptotic growth of the 4d $ \mathcal{N} $ = 4 index and partially deconfined phases},'' {\em JHEP} {\bf 07} (2020) 073, \href{http://arXiv.org/abs/1912.04169}{{\tt 1912.04169}}.

\bibitem{Cabo-Bizet:2024kfe}
A.~Cabo-Bizet and W.~Li, ``{Generalized Bethe expansions of superconformal indices},'' \href{http://arXiv.org/abs/2411.12018}{{\tt 2411.12018}}.

\bibitem{DeMarco:2026wud}
M.~De~Marco, M.~Graffeo, and A.~Zanetti, ``{Integrable Systems, the Geometry of Bethe Equations, and the Superconformal Index},'' \href{http://arXiv.org/abs/2612.14135}{{\tt 2612.14135}}.

\bibitem{Kim:2019yrz}
J.~Kim, S.~Kim, and J.~Song, ``{A 4d $\mathcal{N}=1$ Cardy Formula},'' {\em JHEP} {\bf 01} (2021) 025, \href{http://arXiv.org/abs/1904.03455}{{\tt 1904.03455}}.

\bibitem{Cabo-Bizet:2019osg}
A.~Cabo-Bizet, D.~Cassani, D.~Martelli, and S.~Murthy, ``{The asymptotic growth of states of the 4d $\mathcal{N}=1$ superconformal index},'' {\em JHEP} {\bf 08} (2019) 120, \href{http://arXiv.org/abs/1904.05865}{{\tt 1904.05865}}.

\bibitem{Kim:2023sig}
S.~Kim, S.~Kundu, E.~Lee, J.~Lee, S.~Minwalla, and C.~Patel, ``{`Grey Galaxies' as an endpoint of the Kerr-AdS superradiant instability},'' {\em JHEP} {\bf 11} (2023) 024, \href{http://arXiv.org/abs/2305.08922}{{\tt 2305.08922}}.

\bibitem{Bajaj:2024utv}
K.~Bajaj, V.~Kumar, S.~Minwalla, J.~Mukherjee, and A.~Rahaman, ``{Grey galaxies in $AdS_5$},'' {\em SciPost Phys.} {\bf 20} (2026) 178, \href{http://arXiv.org/abs/2412.06904}{{\tt 2412.06904}}.

\bibitem{Choi:2024xnv}
S.~Choi, D.~Jain, S.~Kim, V.~Krishna, E.~Lee, S.~Minwalla, and C.~Patel, ``{Dual dressed black holes as the end point of the charged superradiant instability in $\mathcal{N}=4$ Yang Mills},'' {\em SciPost Phys.} {\bf 18} (2025) 137, \href{http://arXiv.org/abs/2409.18178}{{\tt 2409.18178}}.

\bibitem{Choi:2025lck}
S.~Choi, D.~Jain, S.~Kim, V.~Krishna, G.~Kwon, E.~Lee, S.~Minwalla, and C.~Patel, ``{Supersymmetric grey galaxies, dual dressed black holes and the superconformal index},'' {\em SciPost Phys.} {\bf 19} (2025) 072, \href{http://arXiv.org/abs/2501.17217}{{\tt 2501.17217}}.

\bibitem{Krishna:2026rma}
V.~Krishna and F.~Larsen, ``{Allowable complex black holes in the Euclidean gravitational path integral},'' {\em JHEP} {\bf 06} (2026) 026, \href{http://arXiv.org/abs/2602.05979}{{\tt 2602.05979}}.

\bibitem{Chang:2024zqi}
C.-M. Chang and Y.-H. Lin, ``{Holographic covering and the fortuity of black holes},'' \href{http://arXiv.org/abs/2402.10129}{{\tt 2402.10129}}.

\bibitem{Choi:2023vdm}
J.~Choi, S.~Choi, S.~Kim, J.~Lee, and S.~Lee, ``{Finite $N$ black hole cohomologies},'' {\em JHEP} {\bf 12} (2024) 029, \href{http://arXiv.org/abs/2312.16443}{{\tt 2312.16443}}.

\bibitem{deMelloKoch:2024pcs}
R.~de~Mello~Koch, M.~Kim, S.~Kim, J.~Lee, and S.~Lee, ``{Brane-fused black hole operators},'' {\em JHEP} {\bf 07} (2025) 216, \href{http://arXiv.org/abs/2412.08695}{{\tt 2412.08695}}.

\bibitem{Amariti:2026grey}
A.~Amariti, R.~Salto, and C.~Toldo, ``{On Grey Galaxies and D3-branes on the Conifold},'' \href{http://arXiv.org/abs/2609.38064}{{\tt 2609.38064}}.

\bibitem{Honda:2019cio}
M.~Honda, ``{Quantum Black Hole Entropy from 4d Supersymmetric Cardy Formula},'' {\em Phys. Rev. D} {\bf 100} (2019), no.~2, 026008, \href{http://arXiv.org/abs/1901.08091}{{\tt 1901.08091}}.

\bibitem{ArabiArdehali:2019tdm}
A.~Arabi~Ardehali, ``{Cardy-like asymptotics of the 4d $\mathcal{N}=4$ index and AdS$_5$ blackholes},'' {\em JHEP} {\bf 06} (2019) 134, \href{http://arXiv.org/abs/1902.06619}{{\tt 1902.06619}}.

\bibitem{Amariti:2019mgp}
A.~Amariti, I.~Garozzo, and G.~Lo~Monaco, ``{Entropy function from toric geometry},'' {\em Nucl. Phys. B} {\bf 973} (2021) 115571, \href{http://arXiv.org/abs/1904.10009}{{\tt 1904.10009}}.

\bibitem{Amariti:2020jyx}
A.~Amariti, M.~Fazzi, and A.~Segati, ``{The superconformal index of $\mathcal{N}=4$ $USp(2N_c)$ and $SO(N_c)$ SYM as a matrix integral},'' {\em JHEP} {\bf 06} (2021) 132, \href{http://arXiv.org/abs/2012.15208}{{\tt 2012.15208}}.

\bibitem{Amariti:2021ubd}
A.~Amariti, M.~Fazzi, and A.~Segati, ``{Expanding on the Cardy-like limit of the SCI of 4d $ \mathcal{N} $ = 1 ABCD SCFTs},'' {\em JHEP} {\bf 07} (2021) 141, \href{http://arXiv.org/abs/2103.15853}{{\tt 2103.15853}}.

\bibitem{Cassani:2021fyv}
D.~Cassani and Z.~Komargodski, ``{EFT and the SUSY Index on the 2nd Sheet},'' {\em SciPost Phys.} {\bf 11} (2021), no.~1, 004, \href{http://arXiv.org/abs/2104.01464}{{\tt 2104.01464}}.

\bibitem{ArabiArdehali:2021nsx}
A.~Arabi~Ardehali and J.~Hong, ``{Decomposition of BPS moduli spaces and asymptotics of supersymmetric partition functions},'' {\em JHEP} {\bf 01} (2022) 062, \href{http://arXiv.org/abs/2110.01538}{{\tt 2110.01538}}.

\bibitem{Bergman:2022otk}
O.~Bergman and S.~Hirano, ``{The holography of duality in ${\cal N}=4$ Super-Yang-Mills theory},'' {\em JHEP} {\bf 11} (2022) 069, \href{http://arXiv.org/abs/2208.09396}{{\tt 2208.09396}}.

\bibitem{Aharony:2013hda}
O.~Aharony, N.~Seiberg, and Y.~Tachikawa, ``{Reading between the lines of four-dimensional gauge theories},'' {\em JHEP} {\bf 08} (2013) 115, \href{http://arXiv.org/abs/1305.0318}{{\tt 1305.0318}}.

\bibitem{aspinwall-morrison}
P.~S. Aspinwall and D.~R. Morrison, ``Quivers from matrix factorizations,'' {\em Communications in Mathematical Physics} {\bf 313} (2012), no.~3, 607--633.

\bibitem{Amariti:2019pky}
A.~Amariti, M.~Fazzi, N.~Mekareeya, and A.~Nedelin, ``{New 3d $\mathcal{N}=2$ SCFT's with $N^{3/2}$ scaling},'' {\em JHEP} {\bf 12} (2019) 111, \href{http://arXiv.org/abs/1903.02586}{{\tt 1903.02586}}.

\bibitem{Fazzi:2019gvt}
M.~Fazzi and A.~Tomasiello, ``{Holography, Matrix Factorizations and K-stability},'' {\em JHEP} {\bf 05} (2020) 119, \href{http://arXiv.org/abs/1906.08272}{{\tt 1906.08272}}.

\bibitem{Belin:2025hsg}
A.~Belin, P.~Singh, R.~Vadal{\`a}, and A.~Zaffaroni, ``{Fortuity in ABJM},'' {\em JHEP} {\bf 08} (2026) 028, \href{http://arXiv.org/abs/2512.04146}{{\tt 2512.04146}}.

\bibitem{Chryssanthacopoulos:2026mni}
J.~Chryssanthacopoulos and D.~Vegh, ``{Fortuity and fragility in supersymmetric SYK},'' \href{http://arXiv.org/abs/2608.12160}{{\tt 2608.12160}}.

\bibitem{Buchel:2006gb}
A.~Buchel and J.~T. Liu, ``{Gauged supergravity from type IIB string theory on $Y^{p,q}$ manifolds},'' {\em Nucl. Phys. B} {\bf 771} (2007) 93, \href{http://arXiv.org/abs/hep-th/0608002}{{\tt hep-th/0608002}}.

\bibitem{Gauntlett:2007ma}
J.~P. Gauntlett and O.~Varela, ``{Consistent Kaluza-Klein reductions for general supersymmetric AdS solutions},'' {\em Phys. Rev. D} {\bf 76} (2007) 126007, \href{http://arXiv.org/abs/0707.2315}{{\tt 0707.2315}}.

\bibitem{Hosseini:2017mds}
S.~M. Hosseini, K.~Hristov, and A.~Zaffaroni, ``{An extremization principle for the entropy of rotating BPS black holes in AdS$_{5}$},'' {\em JHEP} {\bf 07} (2017) 106, \href{http://arXiv.org/abs/1705.05383}{{\tt 1705.05383}}.

\bibitem{Intriligator:2003jj}
K.~A. Intriligator and B.~Wecht, ``{The Exact superconformal R symmetry maximizes a},'' {\em Nucl. Phys. B} {\bf 667} (2003) 183--200, \href{http://arXiv.org/abs/hep-th/0304128}{{\tt hep-th/0304128}}.

\bibitem{Kim:2006he}
S.~Kim and K.-M. Lee, ``{1/16-BPS Black Holes and Giant Gravitons in the AdS(5) X S**5 Space},'' {\em JHEP} {\bf 12} (2006) 077, \href{http://arXiv.org/abs/hep-th/0607085}{{\tt hep-th/0607085}}.

\bibitem{Amariti:2024bsr}
A.~Amariti, P.~Glorioso, D.~Morgante, and A.~Zanetti, ``{Cardy matches Bethe on the surface: A tale of a brane and a black hole},'' {\em Nucl. Phys. B} {\bf 1010} (2025) 116773, \href{http://arXiv.org/abs/2403.17190}{{\tt 2403.17190}}.

\bibitem{ArabiArdehali:2026kvt}
A.~Arabi~Ardehali and D.~J. Resnick, ``{Perturbative Coulomb branches on $\mathbb{R}^3\times S^1$: the global D-term potential},'' \href{http://arXiv.org/abs/2604.27066}{{\tt 2604.27066}}.

\bibitem{Assel:2014paa}
B.~Assel, D.~Cassani, and D.~Martelli, ``{Localization on Hopf surfaces},'' {\em JHEP} {\bf 08} (2014) 123, \href{http://arXiv.org/abs/1405.5144}{{\tt 1405.5144}}.

\bibitem{DiPietro:2014bca}
L.~Di~Pietro and Z.~Komargodski, ``{Cardy formulae for SUSY theories in $d=4$ and $d=6$},'' {\em JHEP} {\bf 12} (2014) 031, \href{http://arXiv.org/abs/1407.6061}{{\tt 1407.6061}}.

\bibitem{ArabiArdehali:2015ybk}
A.~Arabi~Ardehali, J.~T. Liu, and P.~Szepietowski, ``{High-Temperature Expansion of Supersymmetric Partition Functions},'' {\em JHEP} {\bf 07} (2015) 113, \href{http://arXiv.org/abs/1502.07737}{{\tt 1502.07737}}.

\bibitem{ArabiArdehali:2016vpb}
A.~Arabi~Ardehali, ``{High-temperature asymptotics of supersymmetric partition functions},'' {\em JHEP} {\bf 07} (2016) 025, \href{http://arXiv.org/abs/1512.03376}{{\tt 1512.03376}}.

\bibitem{DiPietro:2016ond}
L.~Di~Pietro and M.~Honda, ``{Cardy Formula for 4d SUSY Theories and Localization},'' {\em JHEP} {\bf 04} (2017) 055, \href{http://arXiv.org/abs/1611.00380}{{\tt 1611.00380}}.

\bibitem{Ohmori:2021sqg}
K.~Ohmori and L.~Tizzano, ``{Anomaly matching across dimensions and supersymmetric Cardy formulae},'' {\em JHEP} {\bf 12} (2022) 027, \href{http://arXiv.org/abs/2112.13445}{{\tt 2112.13445}}.

\bibitem{Ardehali:2021irq}
A.~Arabi~Ardehali and J.~Hong, ``{Decomposition of BPS moduli spaces and asymptotics of supersymmetric partition functions},'' {\em JHEP} {\bf 01} (2022) 062, \href{http://arXiv.org/abs/2110.01538}{{\tt 2110.01538}}.

\bibitem{Amariti:2023rci}
A.~Amariti and A.~Zanetti, ``{S-duality in the Cardy-like limit of the superconformal index},'' {\em JHEP} {\bf 02} (2024) 218, \href{http://arXiv.org/abs/2307.08391}{{\tt 2307.08391}}.

\bibitem{ArabiArdehali:2021sfg}
A.~Arabi~Ardehali and S.~Murthy, ``{The 4d superconformal index near roots of unity and 3d Chern-Simons theory},'' {\em JHEP} {\bf 10} (2021) 207, \href{http://arXiv.org/abs/2104.02051}{{\tt 2104.02051}}.

\bibitem{Cvetic:2000nc}
M.~Cvetic, H.~Lu, C.~N. Pope, A.~Sadrzadeh, and T.~A. Tran, ``{Consistent SO(6) reduction of type IIB supergravity on S**5},'' {\em Nucl. Phys. B} {\bf 586} (2000) 275--286, \href{http://arXiv.org/abs/hep-th/0003103}{{\tt hep-th/0003103}}.

\bibitem{Garcia-Etxebarria:2015wns}
I.~n. Garc\'\i{}a-Etxebarria and D.~Regalado, ``{$ \mathcal{N}=3 $ four dimensional field theories},'' {\em JHEP} {\bf 03} (2016) 083, \href{http://arXiv.org/abs/1512.06434}{{\tt 1512.06434}}.

\bibitem{Aharony:2016kai}
O.~Aharony and Y.~Tachikawa, ``{S-folds and 4d N=3 superconformal field theories},'' {\em JHEP} {\bf 06} (2016) 044, \href{http://arXiv.org/abs/1602.08638}{{\tt 1602.08638}}.

\bibitem{Cvetic:1999xp}
M.~Cvetic, M.~J. Duff, P.~Hoxha, J.~T. Liu, H.~Lu, J.~X. Lu, R.~Martinez-Acosta, C.~N. Pope, H.~Sati, and T.~A. Tran, ``{Embedding AdS black holes in ten-dimensions and eleven-dimensions},'' {\em Nucl. Phys. B} {\bf 558} (1999) 96--126, \href{http://arXiv.org/abs/hep-th/9903214}{{\tt hep-th/9903214}}.

\bibitem{Kakushadze:1998tr}
Z.~Kakushadze, ``{Gauge theories from orientifolds and large N limit},'' {\em Nucl. Phys. B} {\bf 529} (1998) 157--179, \href{http://arXiv.org/abs/hep-th/9803214}{{\tt hep-th/9803214}}.

\bibitem{Bershadsky:1998mb}
M.~Bershadsky, Z.~Kakushadze, and C.~Vafa, ``{String expansion as large N expansion of gauge theories},'' {\em Nucl. Phys. B} {\bf 523} (1998) 59--72, \href{http://arXiv.org/abs/hep-th/9803076}{{\tt hep-th/9803076}}.

\bibitem{Gauntlett:2010vu}
J.~P. Gauntlett and O.~Varela, ``{Universal Kaluza-Klein reductions of type IIB to N=4 supergravity in five dimensions},'' {\em JHEP} {\bf 06} (2010) 081, \href{http://arXiv.org/abs/1003.5642}{{\tt 1003.5642}}.

\bibitem{Cassani:2010na}
D.~Cassani and A.~F. Faedo, ``{A Supersymmetric consistent truncation for conifold solutions},'' {\em Nucl. Phys. B} {\bf 843} (2011) 455--484, \href{http://arXiv.org/abs/1008.0883}{{\tt 1008.0883}}.

\bibitem{Amariti:2016mnz}
A.~Amariti and C.~Toldo, ``{Betti multiplets, flows across dimensions and c-extremization},'' {\em JHEP} {\bf 07} (2017) 040, \href{http://arXiv.org/abs/1610.08858}{{\tt 1610.08858}}.

\bibitem{Colombo:2025ihp}
E.~Colombo, V.~Dimitrov, D.~Martelli, and A.~Zaffaroni, ``{Equivariant localization in supergravity in odd dimensions},'' \href{http://arXiv.org/abs/2502.15624}{{\tt 2502.15624}}.

\bibitem{Colombo:2025yqy}
E.~Colombo, V.~Dimitrov, D.~Martelli, and A.~Zaffaroni, ``{Patch-wise localization with Chern-Simons forms in five dimensional supergravity},'' \href{http://arXiv.org/abs/2511.13824}{{\tt 2511.13824}}.

\bibitem{BenettiGenolini:2025icr}
P.~Benetti~Genolini, J.~P. Gauntlett, Y.~Jiao, J.~Park, and J.~Sparks, ``{Equivariant localization for D = 5 gauged supergravity},'' {\em JHEP} {\bf 03} (2026) 080, \href{http://arXiv.org/abs/2508.08207}{{\tt 2508.08207}}.

\bibitem{BenettiGenolini:2026cdw}
P.~Benetti~Genolini, F.~Gaar, J.~P. Gauntlett, J.~Park, and J.~Sparks, ``{Odd-dimensional localization in supergravity},'' {\em Phys. Rev. D} {\bf 114} (2026), no.~10, 106029, \href{http://arXiv.org/abs/2607.07621}{{\tt 2607.07621}}.

\bibitem{Apruzzi:2020pmv}
F.~Apruzzi, S.~Giacomelli, and S.~Sch\"afer-Nameki, ``{4d $\mathcal{N}=2$ S-folds},'' {\em Phys. Rev. D} {\bf 101} (2020) 106008, \href{http://arXiv.org/abs/2001.00533}{{\tt 2001.00533}}.

\bibitem{Giacomelli:2020jel}
S.~Giacomelli, C.~Meneghelli, and W.~Peelaers, ``{New $\mathcal{N}=2$ superconformal field theories from $\mathcal{S}$-folds},'' {\em JHEP} {\bf 01} (2021) 022, \href{http://arXiv.org/abs/2007.00647}{{\tt 2007.00647}}.

\bibitem{Heckman:2020svr}
J.~J. Heckman, C.~Lawrie, T.~B. Rochais, H.~Y. Zhang, and G.~Zoccarato, ``{S-folds, string junctions, and $\mathcal{N}=2$ SCFTs},'' {\em Phys. Rev. D} {\bf 103} (2021) 086013, \href{http://arXiv.org/abs/2009.10090}{{\tt 2009.10090}}.

\bibitem{Imamura:2016abe}
Y.~Imamura and S.~Yokoyama, ``{Superconformal index of $\mathcal{N}=3$ orientifold theories},'' {\em J. Phys. A} {\bf 49} (2016) 435401, \href{http://arXiv.org/abs/1603.00851}{{\tt 1603.00851}}.

\bibitem{Butti:2005vn}
A.~Butti and A.~Zaffaroni, ``{R-charges from toric diagrams and the equivalence of a-maximization and Z-minimization},'' {\em JHEP} {\bf 11} (2005) 019, \href{http://arXiv.org/abs/hep-th/0506232}{{\tt hep-th/0506232}}.

\bibitem{Felder:1999vf}
G.~Felder and A.~Varchenko, ``{The elliptic gamma function and $SL(3,\mathbb{Z})\ltimes\mathbb{Z}^3$},'' {\em Adv. Math.} {\bf 156} (2000) 44--76, \href{http://arXiv.org/abs/math/9907061}{{\tt math/9907061}}.

\bibitem{Kantorovich:1948}
L.~V. Kantorovich, ``{On Newton's method for functional equations},'' {\em Dokl. Akad. Nauk SSSR} {\bf 59} (1948) 1237--1240. In Russian.

\bibitem{Deuflhard:1979}
P.~Deuflhard and G.~Heindl, ``{Affine invariant convergence theorems for Newton's method and extensions to related methods},'' {\em SIAM J. Numer. Anal.} {\bf 16} (1979) 1--10.

\bibitem{Amariti:2025vjd}
A.~Amariti and P.~Glorioso, ``{Exact results on the Bethe Ansatz evaluation of the SCI},'' {\em Nucl. Phys. B} {\bf 1022} (2026) 117215, \href{http://arXiv.org/abs/2506.15296}{{\tt 2506.15296}}.

\bibitem{collinucci-fazzi-valandro}
A.~Collinucci, M.~Fazzi, and R.~Valandro, ``{Geometric engineering on flops of length two},'' {\em JHEP} {\bf 04} (2018) 090,
\href{http://arXiv.org/abs/1802.00813}{{\tt 1802.00813}}.

\bibitem{Klebanov:1998hh}
I.~R. Klebanov and E.~Witten, ``{Superconformal field theory on three-branes at a Calabi-Yau singularity},'' {\em Nucl. Phys. B} {\bf 536} (1998) 199--218, \href{http://arXiv.org/abs/hep-th/9807080}{{\tt hep-th/9807080}}.

\bibitem{Gubser:1998vd}
S.~S. Gubser, ``{Einstein manifolds and conformal field theories},'' {\em Phys. Rev. D} {\bf 59} (1999) 025006, \href{http://arXiv.org/abs/hep-th/9807164}{{\tt hep-th/9807164}}.

\end{thebibliography}
\bibliographystyle{at}

\end{document}